%% file: main.tex
\documentclass[twocolumn]{aastex702}
\input{preamble}
\begin{document}
\hypersetup{hidelinks}

\title{Bias-Controlled Difference Imaging for Undersampled Space-Based Observations}

\author[0000-0001-7201-1938]{Lei Hu}
\affiliation{Department of Physics and Astronomy, University of Pennsylvania, Philadelphia, PA 19104, USA}
\affiliation{McWilliams Center for Cosmology and Astrophysics, Department of Physics, Carnegie Mellon University, 5000 Forbes Avenue, Pittsburgh, PA 15213, USA}
\email[show]{leihu@sas.upenn.edu}
\correspondingauthor{Lei Hu}

\author[0000-0003-2880-5102]{Xiangchong Li}
\affiliation{Brookhaven National Laboratory, Upton, 11973, NY, USA}
\email{xli6@bnl.gov}

\author[0000-0003-2764-7093]{Masao Sako}
\affiliation{Department of Physics and Astronomy, University of Pennsylvania, Philadelphia, PA 19104, USA}
\affiliation{Kavli IPMU (WPI), UTIAS, The University of Tokyo, Kashiwa, Chiba 277-8583, Japan}
\email{masao@sas.upenn.edu}

\author[0000-0001-7113-1233,sname="Wood-Vasey"]{W.~M.~Wood-Vasey}
\affiliation{
    Pittsburgh Particle Physics, Astrophysics, and Cosmology Center (PITT PACC),
    Physics and Astronomy Department, University of Pittsburgh,
    Pittsburgh, PA 15260, USA
}
\email{wmwv@pitt.edu}

\author[0000-0003-0183-451X]{Lauren Aldoroty}
\affiliation{University of Maryland Baltimore County, 1000 Hilltop Cir, Baltimore, MD 21250, USA}
\affiliation{NASA GSFC, 8800 Greenbelt Rd, Greenbelt, MD 20771, USA}
\email{laldoroty@umbc.edu}

\author[0000-0002-4934-5849]{Daniel Scolnic}
\affiliation{Department of Physics, Duke University, Durham, NC 27708, USA}
\email{daniel.scolnic@duke.edu}

\author[0000-0002-5596-198X]{Tianqing Zhang}
\affiliation{Kavli Institute for Particle Astrophysics and Cosmology (KIPAC), Stanford University, Stanford, CA 94305, USA}
\affiliation{SLAC National Accelerator Laboratory, 2575 Sand Hill Road, Menlo Park, CA 94025, USA}
\affiliation{Department of Physics and Astronomy and PITT PACC, University of Pittsburgh, Pittsburgh, PA 15260, USA}
\email{tqzhang@stanford.edu}

\author[0000-0002-9090-4155]{Alan Junzhe Zhou}
\affiliation{Department of Physics, University of Chicago, Chicago, IL 60637, USA}
\affiliation{Kavli Institute for Cosmological Physics, University of Chicago, Chicago, IL 60637, USA}
\email{ajzhou@uchicago.edu}

\author[0000-0002-6920-1498]{Cole Meldorf}
\affiliation{Department of Physics and Astronomy, University of Pennsylvania, Philadelphia, PA 19104, USA}
\email{none@none.edu}

\author[0000-0001-7092-9374]{Lifan Wang}
\affiliation{George P. and Cynthia Woods Mitchell Institute for Fundamental Physics \& Astronomy, \\
Texas A\&M University, Department of Physics and Astronomy, 4242 TAMU, College Station, TX 77843, USA}
\email{lifan@tamu.edu}

\author[0000-0001-5105-2837]{Ming-Yang Zhuang}
\affiliation{Department of Astronomy, University of Illinois Urbana-Champaign, Urbana, IL 61801, USA}
\email{mingyang@illinois.edu}

\author{NASA Roman Supernova Project Infrastructure Team}
\affiliation{NASA}
\email{}

\begin{abstract}\leavevmode
Bias-controlled difference imaging for high-precision transient photometry, as required by supernova cosmology, is challenging in undersampled space-based observations. In this regime, subpixel-phase effects and aliasing break the assumptions of conventional difference-image analysis using convolutional point-spread-function (PSF) matching and image resampling, introducing systematic photometric biases. We develop a scene-blind linear framework for bias-controlled difference imaging on native detector pixels without resampling. A latent static scene is represented in a finite Fourier basis on a shared plane, fitted across exposures, and rendered onto the science exposure for subtraction. The formulation accommodates arbitrary pointings, roll angles, field distortion, spatially and temporally varying effective PSFs, and transient-position uncertainty. The framework fits the static scene through either a reference-only construction from transient-free exposures, enabling detection and photometry without a prior position, or a joint construction incorporating science exposures by projecting out the transient at a given position. It produces whitened difference images and transient flux measurements via covariance-aware linear photometry, all computed through an efficient matrix-free formulation. We implement the framework in the open-source package \textsc{UNDULA} and test it on a challenging supernova--host case in simulated, severely undersampled Roman WFI F106 observations. Both the reference-only construction with multiple references and the joint construction with one reference achieve flux biases within $0.1\%$ with little signal-to-noise loss, whereas PSF-matched drizzle baselines show several-percent biases. We further apply it to real, severely undersampled JWST/NIRCam F090W observations, demonstrating clean native-pixel subtraction together with transient photometry. Our framework offers a practical route to precision transient photometry with Roman and JWST.\par
\end{abstract}


\section{Introduction}\label{sec:intro}
The Nancy Grace Roman Space Telescope offers unique opportunities for time-domain science from space. As a primary goal of its High-Latitude Time-Domain Survey (HLTDS) monitoring deep fields with the Wide Field Instrument (WFI; \citealt{Hounsell2018,Rose2021,ROTAC2025}), precision Type~Ia supernova (SN Ia) cosmology demands transient photometry with flux systematics controlled at the millimagnitude level.

Unbiased photometry of SN Ia is essential for precision measurements of the expansion history of the Universe. Photometric calibration and measurement uncertainties have historically been among the leading sources of systematic uncertainty in SN Ia cosmology \citep{Conley2011,Brout2022,Vincenzi2024}, and recent efforts to combine independent SN Ia samples have further highlighted the importance of consistent photometry of both the supernovae and their host galaxies \citep{Camilleri2026,Lee2026}. A systematic flux bias of just 1\% between low- and high-redshift SN Ia can translate into a bias of $2$--$3$\% in the dark energy equation-of-state parameter $w$. Such a bias is comparable to the current precision on $w$ achieved by combining SN Ia distances with other cosmological probes \citep{Brout2022,DESSN2024,Rubin2025,Abbott2026,Camilleri2026}.

Serving as a standard routine for transient detection and photometry, conventional difference-image analysis (DIA) registers exposures onto a common grid via image resampling and matches their point-spread functions (PSFs) by convolution, either in the pixel domain \citep{AlardLupton1998,Bramich2008} or in Fourier space \citep{ZOGY2016,Hu2022,Hu2024}. In the well-sampled regime typical of seeing-limited ground-based observations, this framework can cleanly subtract the static scene to enable optimal point-source detection and flux measurement in the background-dominated limit \citep{ZOGY2016}.

In space-based observations, however, sharper PSFs often fall below Nyquist sampling on the detector pixel grid. In particular, Roman's WFI undersamples the PSF at its native pixel scale \citep{Rubin2021}, undermining the mathematical basis of both convolutional PSF matching and image resampling. Even when exposures with different effective PSFs (ePSFs; \citealt{AndersonKing2000}) share an aligned pixel grid without resampling, aliasing makes the discrete kernel that in general matches a compact source depend on its subpixel centroid and profile. This source-by-source variation goes beyond smooth polynomial models of spatial kernel variation across the detector \citep{Alard2000,Miller2008,Bramich2013,Hu2022}. More importantly, forcing such a fit onto undersampled data breaks the desired decoupling of the matching kernel from the observed sky and renders the resulting kernel scene-dependent. Image resampling under rotations and field distortions compounds this difficulty by turning a locally constant native ePSF into a resampled ePSF that varies rapidly from pixel to pixel. Pixel-space differencing of undersampled exposures thus leaves systematic residuals around compact host structure and introduces photometric biases well above the $0.1\%$ level. This sampling challenge extends beyond Roman, as JWST/NIRCam is also undersampled at short wavelengths \citep{Nardiello2022} and increasingly supports deep-field time-domain and supernova observations \citep{Pierel2024,DeCoursey2025,Yan2026,Zhuang2026}.

Previous work has developed several approaches to address undersampling in image reconstruction and time-domain analysis. Drizzle combines dithered exposures onto an output grid via geometric pixel projection \citep{FruchterHook2002}, Fourier reconstruction exploits translational dither diversity to disentangle aliased modes \citep{Lauer1999}, and IMCOM and its fast extensions linearly weight input pixels to produce images with a prescribed target PSF \citep{RoweIMCOM2011,Hirata2024,Cao2026a,Cao2026b}. For time-domain applications, Dazzle builds an oversampled reference for difference imaging in crowded Roman fields \citep{Albrow2025}, and \citet{Schlanger2026} recently formulated optimal coaddition and subtraction statistics directly from undersampled exposures with relative translations. Alternatively, forward-modeling frameworks model sky components across observations, including Scarlet for multi-band source separation \citep{Melchior2018} and scene-modeling photometry for jointly fitting a static host and epoch-dependent point-source fluxes at a given transient position directly to native exposures \citep{Holtzman2008,Brout2019,Rubin2021}.

In this work, we develop a scene-blind linear framework for bias-controlled difference imaging directly on native detector pixels without image resampling, targeting the low-bias regime required for supernova cosmology. We represent the latent static scene in a finite Fourier basis on a shared plane, modeling each native pixel directly through its transformed linear response on that plane. This forward model naturally accommodates arbitrary pointings, roll angles, nonlinear field distortion, pixel masks, and spatially and temporally varying ePSFs. The framework linearly fits the static scene across exposures, renders the fitted scene onto the native pixels of each science exposure, and subtracts it. Because the resulting differencing operator relies only on the pixel responses and noise models, subtraction remains decoupled from the unknown sky and is thus scene blind.

Depending on whether science exposures enter the static-scene fit, the framework provides two constructions. The reference-only construction fits the static scene solely from transient-free exposures without a prior transient position, supporting both detection and photometry. The joint construction further incorporates science exposures by projecting out the transient signal around an adopted position, including first-order spatial derivatives to absorb small centering offsets. Within this linear formulation, exact null-space conditions characterize when static-scene bias vanishes in the unregularized limit, while ridge regularization with iterative refinement controls noise from weakly constrained modes in practice. Using the propagated background covariance, the framework transforms the native difference into a locally whitened difference image with uncorrelated background noise \citep[as in][]{ZOGY2016,Hu2024}. Transient fluxes are then measured with covariance-aware linear photometry, accounting for the full difference-image covariance. Finally, the framework admits a computationally efficient matrix-free formulation using nonuniform fast Fourier transforms and conjugate-gradient solves, and we implement it in our open-source Undersampled Native-pixel Differencing Using a Linear Algorithm (\textsc{UNDULA})\footnote{\url{https://github.com/thomasvrussell/undula}} software package.

We validate \textsc{UNDULA} primarily through controlled simulations of severely undersampled Roman WFI F106 observations featuring a Type~Ia supernova near the core of a compact host galaxy. Spanning both multi-reference and single-reference regimes, these tests quantify photometric bias and S/N loss across regularization settings against a PSF-matched drizzle baseline using \texttt{HOTPANTS} \citep{AlardLupton1998,Becker2015}. We further illustrate native-pixel subtraction and photometry in practice on real, severely undersampled JADES JWST/NIRCam F090W exposures \citep{Eisenstein2023}.

The remainder of this paper is organized as follows. Section~\ref{sec:model} defines the forward data model, Sections~\ref{sec:estimator} and \ref{sec:noref} develop the reference-only and joint constructions, and Sections~\ref{sec:computation} and \ref{sec:quality-control} present the matrix-free computation and quality-control diagnostics. Sections~\ref{sec:roman} and \ref{sec:jwst} present the Roman validation and the JWST/NIRCam application, followed by a discussion of computational performance, practical usage, and limitations in Section~\ref{sec:discussion}. We summarize our work in Section~\ref{sec:summary}.

\section{The Data Model}
\label{sec:model}

We consider calibrated individual reference and science exposures indexed by disjoint sets \(\mathcal A\) and \(\mathcal B\) of sizes \(E_R\) and \(E_S\), respectively. Each exposure has a detector-to-sky world coordinate system (WCS) and a spatially varying effective point-spread function (ePSF; \citealt{AndersonKing2000}), both taken as exactly known. The observing geometry is unrestricted: pointings and roll angles are arbitrary, and the native pixel grids may be distorted, so no particular relation, such as a pure shift or rotation, is imposed between the sampling grids on the sky. The reference exposures record the same time-independent sky, with no transient signal. Each science exposure records that static sky and may additionally contain a single point-source transient at a common sky coordinate; its flux and color may vary across exposures. Pixel noises have zero mean and known covariance models; noises in distinct exposures are mutually independent. Pixels flagged as unusable by the calibration or data-quality masks are excluded from the reference and science pixel vectors throughout.

To refer all exposures to a common frame, fix a local tangent plane \(\Omega\subset\mathbb R^2\) with a chosen tangent point, orientation, and coordinate scale; we call \(\Omega\) the \emph{shared plane}. For any reference or science exposure indexed by \(e\in\mathcal A\cup\mathcal B\),
\begin{equation}
  \Gamma_e:\mathcal D_e\longrightarrow\Omega
  \label{eq:detector-to-shared}
\end{equation}
is the exact detector-to-plane map, obtained by composing its WCS with the gnomonic projection associated with \(\Omega\). We assume \(\Gamma_e\) is a diffeomorphism from the detector domain \(\mathcal D_e\) onto its footprint in \(\Omega\). Although any smooth sky-to-plane projection yielding such a diffeomorphism would suffice, here we adopt a local tangent plane with gnomonic projection. The shared plane supplies coordinates for the latent sky. It is not an image and has no pixels: no exposure is resampled or interpolated onto it.

\subsection{Native-Pixel Responses on the Shared Plane}
\label{sec:reference-pixel}

Reference pixels have global indices \(i,j\in\{1,\ldots,N_R\}\), with \(a_i\in\mathcal A\) denoting the exposure containing pixel \(i\). Science exposure \(b\in\mathcal B\) has local pixel indices \(\ell,m\in\{1,\ldots,N_b\}\). We assume that all exposures share a common system bandpass, so that the static sky defines a single, exposure-independent band-weighted surface brightness on the celestial sphere. Let \(f_e(\bm u)\) denote its projection into exposure \(e\)'s native coordinates prior to PSF blurring and pixel response, and \(f(\xv)\) its projection onto the shared plane.

For a reference pixel \(i\), we write \(a=a_i\). Its effective response kernel \(\kappa_i\) for the static sky combines the optical PSF, pixel integration, charge diffusion, and a pixelwise unit conversion from collected flux to the recorded pixel units; for calibrated surface-brightness exposures in \(\mathrm{MJy\,sr^{-1}}\) as adopted throughout \textsc{UNDULA}, this factor divides by pixel \(i\)'s sky solid angle. The recorded pixel value can be written as
\begin{equation}
  R_i
  =
  \int_{\mathcal D_a}
       \kappa_i(\bm u)\,
       f_a(\bm u)\,\dd^2u
  + \epsilon_i ,
  \label{eq:detector-sample}
\end{equation}
where \(\epsilon_i\) denotes the pixel noise. The two projected profiles \(f\) and \(f_a\) give the band-weighted flux per unit coordinate area on \(\Omega\) and \(\mathcal D_a\), respectively, and conservation of flux across corresponding area elements gives
\begin{equation}
  f(\xv)\,\dd^2x
  =
  f_a(\bm u)\,\dd^2u,
  \quad
  \xv=\Gamma_a(\bm u),
  \label{eq:scene-transport}
\end{equation}
so the effective kernel transports by composition with the full inverse map,
\begin{equation}
  K_i(\xv)
  :=
  \kappa_i\!\left(\Gamma_a^{-1}(\xv)\right).
  \label{eq:kernel-transport}
\end{equation}
This transport is an exact change of coordinates using the full map \(\Gamma_a\). On the shared plane, \(R_i\) retains the same form, with \(K_i\) as its effective response kernel:
\begin{equation}
  R_i
  =
  \int_{\Omega} K_i(\xv)\,f(\xv)\,\dd^2x+\epsilon_i .
  \label{eq:reference-shared}
\end{equation}

For a science pixel \(\ell\) in exposure \(b\), let \(\kappa_\ell\) be its effective response kernel for the static sky. The point-source transient has flux \(F_b\) at shared-plane position \(\xv_\star\). Let \(\mathring{\kappa}_\ell\) denote its effective response kernel, which may differ from the static-sky kernel because the transient has its own spectral energy distribution. The recorded science pixel value can be written as
\begin{equation}
  S_\ell
  =
  \int_{\mathcal D_b}\kappa_\ell(\bm u)f_b(\bm u)\,\dd^2u
  +F_b\,\mathring{\kappa}_\ell(\bm u_\star)+\eta_\ell ,
  \label{eq:S-detector}
\end{equation}
where \(\bm u_\star=\Gamma_b^{-1}(\xv_\star)\) is the transient position projected onto the native detector plane, and \(\eta_\ell\) denotes the pixel noise.

The two effective response kernels are transported to the shared plane as
\begin{equation}
  K_\ell(\xv)
  :=
  \kappa_\ell\!\left(\Gamma_b^{-1}(\xv)\right),
  \quad
  \mathring{K}_\ell(\xv)
  :=
  \mathring{\kappa}_\ell\!\left(\Gamma_b^{-1}(\xv)\right).
  \label{eq:science-kernel-transport}
\end{equation}
On the shared plane, \(S_\ell\) retains the same form:
\begin{equation}
  S_\ell
  =
  \int_{\Omega}K_\ell(\xv)f(\xv)\,\dd^2x
  +F_b\,\mathring{K}_\ell(\xv_\star)+\eta_\ell .
  \label{eq:S-continuous}
\end{equation}

\subsection{A Finite-Dimensional Fourier Representation}
\label{sec:finite-scene}

All information about the static sky and the point transient reaches the detector through the telescope optics. The finite aperture imposes an optical cutoff spatial frequency: every pixel response is insensitive to sky modes above this cutoff \citep{RoweIMCOM2011}. Subsequent linear detector-level effects, including pixel integration and charge diffusion, further attenuate high spatial frequencies and cannot restore modes suppressed by the optics.

Now, we restrict a source on the shared plane, whether the static sky or the point transient, to a square fundamental tile \(\mathcal T_L\subset\Omega\) of side \(L\), and extend that source periodically across the tile boundaries. Its nonzero Fourier components then occur only at the discrete frequencies \(\nuv_{\kv}=\kv/L\), with \(\kv\in\mathbb Z^2\). We choose a common cutoff spatial frequency \(\nu_c\) that bounds the effective Fourier support of all transported effective response kernels \(K_i\), \(K_\ell\), and \(\mathring K_\ell\) under consideration. Combining this frequency discretization with the common response cutoff, the retained Fourier-mode set is
\begin{equation}
  \mathcal F_L
  :=
  \big\{\,\nuv_{\kv}=\kv/L \;:\;
  |\nuv_{\kv}|\le\nu_c \,\big\},
  \quad
  M:=|\mathcal F_L|.
  \label{eq:modelist}
\end{equation}

Throughout this paper, we fix the following index conventions. The retained frequencies are enumerated as \(\nuv_\alpha\in\mathcal F_L\), and Greek indices \(\alpha,\beta,\gamma\in\{1,\ldots,M\}\) range over this mode set. The global indices \(i,j\in\{1,\ldots,N_R\}\) label reference pixels across all reference exposures, with \(a_i,a_j\in\mathcal A\) identifying their respective exposures. For a specified science exposure \(b\), the local indices \(\ell,m\in\{1,\ldots,N_b\}\) label its pixels and are therefore dependent on \(b\). {We use the Einstein summation convention: an index appearing once as a superscript and once as a subscript within a product is summed over.}

On the retained mode set \(\mathcal F_L\) of Equation~\ref{eq:modelist}, the static sky and a unit point source at \(\xv_\star\) are represented by the coefficients
\begin{equation}
  \begin{gathered}
  \relax
  f^\alpha
  :=
  \frac{1}{L^2}
  \int_{\mathcal T_L}
  f(\xv)\exp\mkern2mu\bigl(-2\pi\mathrm{i}\nuv_\alpha\cdot\xv\bigr)\dd^2x,\\
  \vartheta^\alpha(\xv_\star)
  :=
  \frac{1}{L^2}
  \exp\mkern2mu\bigl(-2\pi\mathrm{i}\nuv_\alpha\cdot\xv_\star\bigr).
  \end{gathered}
  \label{eq:scenespace}
\end{equation}
These coefficients give the retained Fourier representation of each source. Approximating the sky on \(\mathcal T_L\) by its retained periodic modes gives
\begin{equation}
  f(\xv)
  =f^\alpha\exp\mkern2mu\bigl(2\pi\mathrm{i}\nuv_\alpha\cdot\xv\bigr),
  \quad \xv\in\mathcal T_L.
  \label{eq:scene-synthesis}
\end{equation}
A real sky is not periodic on a finite tile; in practice the tile is padded and only its interior is retained.

Evaluated on this same mode set, the reference, science, and transient responses reduce to finitely many components:
\begin{equation}
  \begin{gathered}
  \relax
  A_{i\alpha}
  :=
  \int_{\Omega}K_i(\xv)
  \exp\mkern2mu\bigl(2\pi\mathrm{i}\nuv_\alpha\cdot\xv\bigr)\dd^2x,\\
  B_{\ell\alpha}
  :=
  \int_{\Omega}K_\ell(\xv)
  \exp\mkern2mu\bigl(2\pi\mathrm{i}\nuv_\alpha\cdot\xv\bigr)\dd^2x,\\
  \mathring{B}_{\ell\alpha}
  :=
  \int_{\Omega}\mathring{K}_\ell(\xv)
  \exp\mkern2mu\bigl(2\pi\mathrm{i}\nuv_\alpha\cdot\xv\bigr)\dd^2x.
  \end{gathered}
  \label{eq:row}
\end{equation}
These arrays admit a pixel-by-pixel reading. Each pixel, reference or science, responds to the sky through its own response profile, i.e., the continuous effective response kernel \(K_i\), \(K_\ell\), or \(\mathring K_\ell\). Restricted to the band-limited scene under the periodic-extension assumption, this entire response profile is sufficiently encoded by \(M\) numbers: \(A_{i\alpha}\) records how pixel \(i\) responds to the sky mode \(\nuv_\alpha\). The discretization thus replaces one continuous response function per pixel with one finite response vector per pixel, without losing information about the pixel's response. Substitution into Equation~\ref{eq:reference-shared} gives
\begin{equation}
  R_i=A_{i\alpha}f^\alpha+\epsilon_i .
  \label{eq:R-finite}
\end{equation}
This representation, in which a pixel value is a projection of the Fourier-space sky signal before PSF convolution onto a pixel-specific basis function that combines a transfer function with the phase of the pixel position, is similar to that of \citet{LiMandelbaum2023}, who write the smoothed pixel values of a well-sampled coadded image in this form to derive analytical shear responses. Here, the transfer function is the native effective response of each undersampled pixel, and the sky coefficients \(f^\alpha\) are unknowns to be fitted across exposures.

For a science pixel, we define its unit-flux transient response \(t_\ell\), which acts as a template of the transient signal on the detector. When the transported transient response kernel \(\mathring K_\ell\) is confined within \(\mathcal T_L\), Equation~\ref{eq:S-continuous} becomes
\begin{equation}
  \begin{gathered}
  S_\ell=B_{\ell\alpha}f^\alpha+F_bt_\ell+\eta_\ell,\\
  t_\ell
  :=
  \mathring{B}_{\ell\alpha}\vartheta^\alpha(\xv_\star)
  =
  \mathring{K}_\ell(\xv_\star).
  \end{gathered}
  \label{eq:S}
\end{equation}

\begin{figure*}[tp]
\centering
\includegraphics[width=\textwidth]{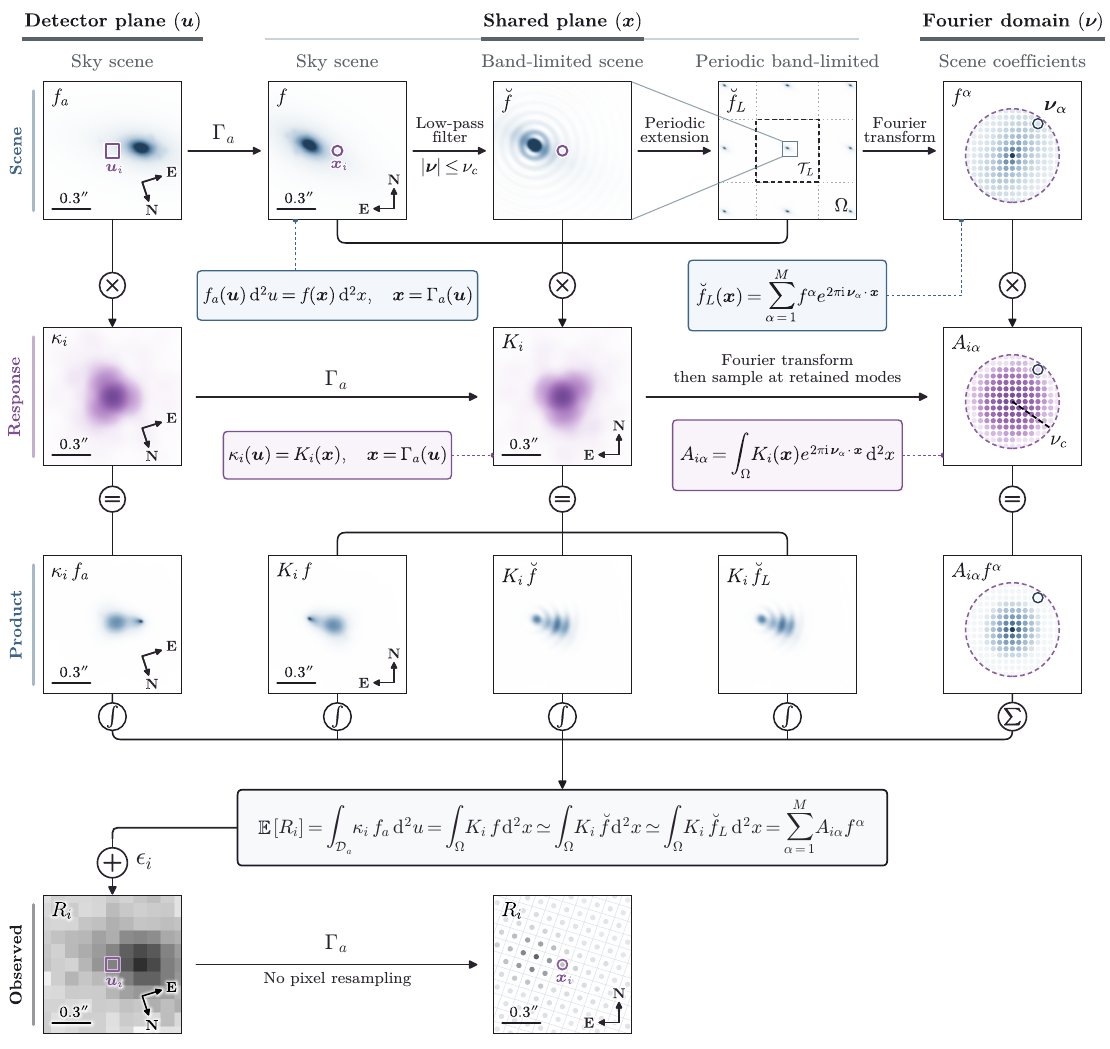}
\caption{Shared-plane forward model for one native reference pixel in a simulated Roman F106 exposure. \emph{Scene:} the projected band-weighted sky \(f_a\) on exposure \(a\)'s detector plane, its flux-conserving counterpart \(f\) on the shared plane (Equation~\ref{eq:scene-transport}), the sky \(\breve f\) band-limited to \(\nu_c\), its periodic extension \(\breve f_L\), and the coefficients \(f^\alpha\) at the retained frequencies \(\nuv_\alpha\) in the Fourier domain of the shared plane. To make the periodic repetition visible, \(\breve f_L\) is displayed over a wider field of view spanning \(\Omega\), with the tile \(\mathcal T_L\) dashed, whereas all other spatial panels show a zoomed view around pixel \(i\). \emph{Response:} the effective response kernel \(\kappa_i\) of pixel \(i\) on the detector plane, its transported form \(K_i\) on the shared plane (Equation~\ref{eq:kernel-transport}), and its discrete components \(A_{i\alpha}\) on the retained modes (Equation~\ref{eq:row}). \emph{Product:} the product of the scene and response at each stage. Below this row, the four spatial integrals and the mode sum converge in the summary equation, tracing step by step how the pixel's expected value moves from the detector plane onto the shared plane, through band-limiting and periodic extension, and into a finite sum over the \(M\) retained shared-plane modes (Equation~\ref{eq:R-finite}). \emph{Observed:} adding the pixel noise \(\epsilon_i\) gives the recorded pixel value \(R_i\) in the noisy exposure, whose native pixel centers are mapped by \(\Gamma_a\) onto the shared plane without pixel resampling. Purple squares mark pixel \(i\) at \(\bm u_i\) on the detector plane, and purple circles mark its mapped center \(\xv_i\) on the shared plane. In the Fourier panels, the dashed circle marks the frequency cutoff \(\nu_c\) and the open circle highlights a single retained mode \(\nuv_\alpha\).}
\label{fig:reference-pixel}
\end{figure*}

Together, the change of coordinates onto the shared plane and the finite Fourier representation reduce the noiseless static-sky signal in each native pixel from a detector-plane integral to a finite sum over the retained shared-plane modes, with no pixel resampling. To demonstrate both steps concretely, Figure~\ref{fig:reference-pixel} traces a single reference pixel in a simulated Roman exposure from the detector plane to the retained Fourier basis (Equations~\ref{eq:detector-sample}--\ref{eq:reference-shared} and \ref{eq:modelist}--\ref{eq:R-finite}). In each science pixel, the noiseless static-sky signal takes this same mode-sum form, whereas the noiseless point-source transient component is read directly from the discrete native-pixel template at the source position and scaled by the transient flux.

\subsection{Transient Templates and Position Uncertainty}
\label{sec:template-position}

In practice, the true transient position \(\xv_\star\) on the shared plane is not known exactly, making the corresponding true transient template \(t_\ell\) unavailable to the analysis. For each science exposure \(b\), the analysis must therefore use an \emph{adopted transient position} \(\check\xv_{\star,b}\), obtained either from an external measurement or inferred directly from the science data. In either case, the adopted position may differ from the true position by a small displacement. In this work, for simplicity, we account for this positional error but ignore astrometric registration errors by treating the detector-to-shared-plane maps of Equation~\ref{eq:detector-to-shared} as exactly known. 
For each science exposure \(b\), we define the corresponding \emph{adopted transient template} \(\check t_\ell\), referred to as the \emph{adopted template} for brevity in what follows, by
\begin{equation}
  \check t_\ell:=\mathring{K}_\ell(\check\xv_{\star,b}),
  \quad
  \check\xv_{\star,b}=\xv_\star-\bm d_b,
  \label{eq:joint-adopted-template}
\end{equation}
where \(\bm d_b\) is the small, unknown displacement vector from the adopted position to the true position on the shared plane. 
Expanding the transient template error to first order in the positional perturbation \(\bm d_b\) gives
\begin{equation}
  t_\ell-\check t_\ell
  \simeq d_{b,1}\,\partial_1\mathring{K}_\ell(\check\xv_{\star,b})
  +d_{b,2}\,\partial_2\mathring{K}_\ell(\check\xv_{\star,b}),
  \label{eq:joint-shift-tangent}
\end{equation}
where \(d_{b,1}\) and \(d_{b,2}\) are the components of \(\bm d_b\), and \(\partial_1\mathring{K}_\ell\) and \(\partial_2\mathring{K}_\ell\) denote the partial derivatives of \(\mathring{K}_\ell\) with respect to the two shared-plane coordinates. Throughout the following analysis, we adopt this first-order model and neglect terms of order \(\|\bm d_b\|^2\) and higher. In all statistical derivations below, we condition on the adopted positions \(\check\xv_{\star,b}\), treating the resulting templates as fixed.

The two derivative images evaluated at \(\check\xv_{\star,b}\) are typically dipole-like, along each shared-plane axis. The first-order template error is their linear combination, with its orientation and amplitude controlled by \(\bm d_b\). For convenience of the subsequent analysis, for each science exposure \(b\) we define its \emph{adopted template triplet} \(T_{\ell c}\), \(c\in\{1,2,3\}\), assembled from the adopted template image and the two single-axis dipole images, that is,
\begin{equation}
  \begin{gathered}
  T_{\ell 1}:=\mathring{K}_\ell(\check\xv_{\star,b})=\check t_\ell,\\
  T_{\ell 2}:=\partial_1\mathring{K}_\ell(\check\xv_{\star,b}),
  \quad
  T_{\ell 3}:=\partial_2\mathring{K}_\ell(\check\xv_{\star,b}).
  \end{gathered}
  \label{eq:joint-tangent-columns}
\end{equation}
The first-order transient template is therefore
\begin{equation}
  t_\ell
  =T_{\ell 1}+d_{b,1}T_{\ell 2}+d_{b,2}T_{\ell 3}.
  \label{eq:template-in-extended}
\end{equation}
A science exposure takes the form
\begin{equation}
  \begin{gathered}
  S_\ell=B_{\ell\alpha}f^\alpha+T_{\ell c}\amp_b^{c}+\eta_\ell,\\
  (\amp_b^{1},\amp_b^{2},\amp_b^{3}):=(F_b,\;F_bd_{b,1},\;F_bd_{b,2}),
  \end{gathered}
  \label{eq:S-extended}
\end{equation}
where the transient signal is a linear combination of the three components of the adopted template triplet, with amplitudes \(\amp_b^{c}\). {We assume that the three columns of the adopted template triplet \(T\) are linearly independent on the valid pixels of science exposure \(b\). This means that the pixel pattern of any one template cannot be reproduced by a linear combination of the other two.}

\section{Differencing with the Reference-Only Construction}
\label{sec:estimator}

The reference-only construction fits the static scene to the reference exposures, renders that estimate into each science exposure, and subtracts it. We formulate the same scene reconstruction with a choice of solution map: the Moore--Penrose solution supplies the exact unbiased benchmark, while ridge regularization with refinement controls the noise from weakly constrained scene modes. Both choices share the difference-image and photometric statistics below. The science exposures do not enter this scene fit; Section~\ref{sec:noref} develops the joint construction.

Throughout this section, we fix a science exposure \(b\in\mathcal B\). All science-side quantities refer to this fixed exposure. We assume that each dependent index \(p,q,\ell,m\) identifies the science exposure it belongs to; the exposure label \(b\) is therefore suppressed whenever a dependent index is present, and retained explicitly for science-side scalars, which carry none. Reference-side quantities such as \(A\) and \(R\) are global, so their index-free forms carry no ambiguity.

\subsection{When Does an Unbiased Difference Exist?}
\label{sec:operator}\label{sec:general}

Consider a scene-blind linear difference of the form
\begin{equation}
  D_p=V_p{}^\ell S_\ell-U_p{}^iR_i ,
  \label{eq:general-difference}
\end{equation}
where the real matrices \(V\) and \(U\) act directly on the native science and reference pixel vectors, respectively. We refer to \(V\) as the \emph{science-side transformation} and to \(U\) as the \emph{matching transformation}: \(V\) is prescribed, whereas \(U\) is to be constructed to cancel the static sky. In our work, both transformations are required to be scene blind: the prescribed \(V\) and its matching \(U\) are independent of the unknown scene coefficients \(f^\alpha\) and the transient flux \(F_b\), so the same linear rule can be applied to every admissible scene. The difference image is registered to the science image: it has the same shape and uses the same pixel indexing, with \(p,q\in\{1,\ldots,N_b\}\). This registration is adopted for every difference product in this work.

Define the residual static-scene response by
\begin{equation}
  C_{p\alpha}
  :=V_p{}^\ell B_{\ell\alpha}-U_p{}^iA_{i\alpha},
  \label{eq:general-residual-operator}
\end{equation}
and write \(\tau_p:=V_p{}^\ell t_\ell\) for the transformed transient template.
Using the zero conditional means of the input noises, the conditional mean of the difference can be written as
\begin{equation}
  \mathbb E[D_p\mid f,F_b]
  =F_b\tau_p+\mu_p(f),
  \quad
  \mu_p(f):=C_{p\alpha}f^\alpha.
  \label{eq:general-residual-mean}
\end{equation}
Here \(\mu_p(f)\) represents the scene-dependent bias of the difference image. The difference is exactly unbiased with respect to every static scene if and only if \(C=0\), or equivalently if the two responses agree for every free pair \((p,\alpha)\):
\begin{equation}
  U_p{}^iA_{i\alpha}=V_p{}^\ell B_{\ell\alpha},
  \quad \forall\,p,\alpha.
  \label{eq:host-cancellation}
\end{equation}
In null-space language, the existence of a matching transformation \(U\) satisfying Equation~\ref{eq:host-cancellation} for a fixed \(V\) is equivalent to
\begin{equation}
  \Null(A)\subseteq\Null(VB).
  \label{eq:fixed-v-null-inclusion}
\end{equation}
\noindent This null-space inclusion has a natural interpretation: it requires that no static-sky mode be visible to the transformed science response \(VB\) while remaining invisible to the reference response \(A\). In plainer terms, the reference must be at least as powerful an observer of the static sky as the transformed science exposure. Otherwise, a sky mode visible only to the science side would leak into the difference, and no linear transformation of the reference pixels could cancel it.

In this work, we further require the science-side transformation \(V\) to obey the \emph{sky-mode preservation condition}: reweighting or attenuation is allowed, but \(V\) may not completely discard any sky mode visible to the original science response. In null-space language,
\begin{equation}
  \Null(VB)=\Null(B).
  \label{eq:science-preserving}
\end{equation}
In particular, the identity choice \(V=I\) satisfies this condition. Using Equation~\ref{eq:science-preserving}, the existence condition for an unbiased difference is reduced to
\begin{equation}
  \Null(A)\subseteq\Null(B).
  \label{eq:null-inclusion}
\end{equation}
This condition requires the observational reach of the reference response \(A\) to encompass that of the science response \(B\), both fully determined by the instrument configuration and the observing geometry alone.

\subsection{Static-Scene Fit and Differencing}
\label{sec:scene-blind-construction}\label{sec:estimator-induced-matching}

To preserve scene blindness of the reconstruction, here we adopt a real-symmetric reference weighting covariance \(\widetilde\Sigma\succ0\) specified in advance. It is the scene-independent component of the reference noise, carrying the background and detector contributions; it excludes only the scene-dependent part, such as source-Poisson variance. Two fixed rules are used to reconstruct the static scene from the references, an exact choice and a regularized choice; we present them in turn.

The \emph{exact choice} is the generalized least-squares (GLS) fit of the static scene to the references, which minimizes the weighted squared norm of the reference residual
\begin{equation}
  \chi^2(g)
  :=
  \left(R_i-A_{i\alpha}g^\alpha\right)^*
  (\widetilde\Sigma^{-1})^{ij}
  \left(R_j-A_{j\beta}g^\beta\right).
  \label{eq:gls-objective}
\end{equation}
Its minimizers are the solutions of the normal equation
\begin{equation}
  \begin{gathered}
  H_{\alpha\beta}\widehat f_{+}^{\,\beta}=\rho_\alpha,\\
  H_{\alpha\beta}
  :=A_{i\alpha}^*(\widetilde\Sigma^{-1})^{ij}A_{j\beta},
  \quad
  \rho_\alpha
  :=A_{i\alpha}^*(\widetilde\Sigma^{-1})^{ij}R_j,
  \end{gathered}
  \label{eq:gls-normal-equation}
\end{equation}
where \(H\) is the weighted normal matrix and \(\rho\) is the weighted back-projection of the reference data into scene-coefficient space. Since \(\rho\in\Range(H)\), the normal equation always has a solution. We choose the solution with minimum coefficient norm, given by the Moore--Penrose pseudoinverse, and write it through a solution map \(Q_{+}\) acting on \(\rho\):
\begin{equation}
  \widehat f_{+}^{\,\alpha}=Q_{+}^{\alpha\beta}\rho_\beta,
  \quad
  Q_{+}:=H^+.
  \label{eq:scene-estimator}
\end{equation}
Here the superscript \(+\) on \(H\) denotes the Moore--Penrose pseudoinverse that inverts nonzero eigenmodes of \(H\) and sets zero-eigenvalue modes to zero (Section~\ref{sec:ridge}); the subscript \(+\) on \(\widehat f\) and \(Q\) labels the exact choice.

For the \emph{regularized choice}, we combine a small ridge \citep{HoerlKennard1970} with iterated-Tikhonov refinement \citep{HankeGroetsch1998} to suppress noise amplification in sky modes weakly constrained by the references. We fix a ridge parameter \(\lambda>0\) and a nonnegative integer \(k\) specifying the number of refinement steps, and define the ridged normal matrix by
\begin{equation}
  (H_\lambda)_{\alpha\beta}:=H_{\alpha\beta}+\lambda\delta_{\alpha\beta},
  \quad H_\lambda\succ0.
  \label{eq:static-ridged-normal-matrix}
\end{equation}
Incorporating the ridge and the refinement steps, the problem to solve for the static-scene fit becomes
\begin{equation}
  \begin{gathered}
  (H_\lambda)_{\alpha\beta}\widehat f_{\lambda,0}^{\,\beta}=\rho_\alpha,\\
  (H_\lambda)_{\alpha\beta}\widehat f_{\lambda,\iota}^{\,\beta}
    =\rho_\alpha+\lambda\delta_{\alpha\beta}\widehat f_{\lambda,\iota-1}^{\,\beta},
  \quad \iota=1,\ldots,k.
  \end{gathered}
  \label{eq:static-refinement}
\end{equation}
Here {\(\rho_\alpha\) retains its definition in Equation~\ref{eq:gls-normal-equation}. The} first line gives the initial ridged estimate, and the second line is applied successively for \(\iota=1,\ldots,k\). Since \(H_\lambda\succ0\), each round has a unique solution, and the final one, \(\widehat f_{\lambda,k}\), is the static-scene fit we use. Unrolling the recursion again expresses the estimate through a solution map,
\begin{equation}
  \begin{gathered}
  \widehat f_{\lambda,k}^{\,\alpha}=Q_{\lambda,k}^{\alpha\beta}\rho_\beta,\\
  Q_{\lambda,k}
  :=H_\lambda^{-1}\sum_{\iota=0}^{k}
     (\lambda H_\lambda^{-1})^\iota,
  \end{gathered}
  \label{eq:regularized-reconstruction}
\end{equation}
where \(Q_{\lambda,k}\) is Hermitian and positive definite. Equivalently, the estimate is the unique solution of a single normal equation,
\begin{equation}
  (H_{\lambda,k})_{\alpha\beta}\widehat f_{\lambda,k}^{\,\beta}=\rho_\alpha,
  \quad
  H_{\lambda,k}:=Q_{\lambda,k}^{-1}.
  \label{eq:regularized-normal-equation}
\end{equation}
This is the regularized counterpart of Equation~\ref{eq:gls-normal-equation}.

{We introduce the unified notation}
\begin{equation}
  (\widehat f,Q):=
  \begin{cases}
    (\widehat f_{+},Q_{+}), & \text{exact choice},\\
    (\widehat f_{\lambda,k},Q_{\lambda,k}), & \text{regularized choice}.
  \end{cases}
  \label{eq:unified-solution-pair}
\end{equation}
{In this notation, the static-scene estimate has the unified form}
\begin{equation}
  \widehat f^\alpha=Q^{\alpha\beta}\rho_\beta.
  \label{eq:general-scene-reconstruction}
\end{equation}
{Substituting the definition of \(\rho_\beta\) from Equation~\ref{eq:gls-normal-equation} expresses the estimate as a linear map of the reference data}{,}
\begin{equation}
  \widehat f^\alpha=G^{\alpha i}R_i,
  \quad
  G^{\alpha i}:=Q^{\alpha\beta}A_{j\beta}^*(\widetilde\Sigma^{-1})^{ji}.
  \label{eq:reference-reconstruction-map}
\end{equation}
The reconstruction map \(G^{\alpha i}\) is scene blind, as desired: it depends only on the reference response, the scene-independent weighting covariance, and the chosen solution rule.

For either {solution} choice, substituting the reference model of Equation~\ref{eq:R-finite} and using the zero conditional mean of the reference noise, its conditional expectation is
\begin{equation}
  \mathbb E[\widehat f^\alpha\mid f]
  =P^\alpha{}_{\beta}f^\beta,
  \quad P^\alpha{}_{\beta}:={Q^{\alpha\gamma}H_{\gamma\beta}=G^{\alpha i}A_{i\beta}}{.}
  \label{eq:general-scene-mean}
\end{equation}
Thus, the conditional-mean static-scene reconstruction error is
\begin{equation}
  \mathcal E^\alpha(f)
  :=\mathbb E[\widehat f^\alpha\mid f]-f^\alpha
  =\left(P^\alpha{}_{\beta}-\delta^\alpha{}_{\beta}\right)f^\beta{.}
  \label{eq:gls-mean-error}
\end{equation}
We render the reconstructed static scene through the science response, subtract it from the science exposure, and apply the science-side transformation to generate the difference image,
\begin{equation}
  D_p:=V_p{}^\ell(S_\ell-B_{\ell\alpha}\widehat f^\alpha){.}
  \label{eq:rendered-scene-subtraction}
\end{equation}
Equation~\ref{eq:rendered-scene-subtraction} separates subtraction from the science-side transformation: first form the native difference with \(V=I\), then apply the prescribed \(V\).

Substituting {Equation~\ref{eq:reference-reconstruction-map} into Equation~\ref{eq:rendered-scene-subtraction}} expresses \(D\) in the linear form of Equation~\ref{eq:general-difference}, with matching transformation
\begin{equation}
  U_p{}^i:=V_p{}^\ell B_{\ell\alpha}G^{\alpha i}.
  \label{eq:induced-matching}
\end{equation}
Inserting this transformation into Equation~\ref{eq:general-residual-operator} gives the residual response to the static scene,
\begin{equation}
  C_{p\alpha}
  =V_p{}^\ell B_{\ell\alpha}-U_p{}^iA_{i\alpha}
  =V_p{}^\ell B_{\ell\beta}
  \left(\delta^\beta{}_{\alpha}-P^\beta{}_{\alpha}\right).
  \label{eq:gls-residual-operator}
\end{equation}
Like \(G\), \(C\) is scene blind: it depends only on the responses, the scene-independent weighting covariance, and the prescribed science-side transformation, with a specified solution choice.

\subsection{Difference-Image Statistics}
\label{sec:noise-performance}

For either solution choice, the difference image has the following conditional mean:
\begin{equation}
  \begin{gathered}
  \mathbb E[D_p\mid f,F_b]
  =F_b\tau_p+\mu_p(f),\\
  \mu_p(f)
  =C_{p\alpha}f^\alpha .
  \end{gathered}
  \label{eq:difference-conditional-mean}
\end{equation}
To propagate the actual noise, define the full physical covariances of the reference and science noises, \(\epsilon_i\) and \(\eta_\ell\), by
\begin{equation}
  \begin{gathered}
  \Sigma_{ij}
  :=\mathbb E\!\left[\epsilon_i\epsilon_j^*\mid f\right],
  \quad \Sigma\succ0,\\
  \Xi_{\ell m}
  :=\mathbb E\!\left[
  \eta_\ell\eta_m^*\mid f,F_b
  \right],
  \quad \Xi\succ0.
  \end{gathered}
  \label{eq:physical-noise-covariances}
\end{equation}
Both \(\Sigma\) and \(\Xi\) are real symmetric and positive definite, and, unlike the weighting covariance \(\widetilde\Sigma\), include scene-dependent contributions such as source-Poisson noise. Therefore, the covariance of the estimated static-scene coefficients is
\begin{equation}
  \Pi^{\alpha\beta}
  =\operatorname{Cov}\!\left(
    \widehat f^\alpha,\widehat f^\beta\mid f
  \right)
  =G^{\alpha i}\Sigma_{ij}
   \left(G^{\beta j}\right)^*.
  \label{eq:scene-covariance}
\end{equation}
Through the prescribed science-side transformation \(V\), the covariance of the transformed science noise becomes
\begin{equation}
  \Theta_{pq}
  :=V_p{}^\ell\Xi_{\ell m}\left(V_q{}^m\right)^*.
  \label{eq:science-side-transformation}
\end{equation}
For conditionally independent reference and science noise, the difference covariance combines the contributions from the two sides,
\begin{equation}
  \begin{aligned}
  \Delta_{pq}
  &:=\operatorname{Cov}
  (D_p,D_q\mid f,F_b)\\
  &\phantom{:}=V_p{}^\ell
   \left[
   B_{\ell\alpha}\Pi^{\alpha\beta}B_{m\beta}^*
   +\Xi_{\ell m}
   \right]
   \left(V_q{}^m\right)^*.
  \end{aligned}
  \label{eq:cd}
\end{equation}
{The} physical difference covariance in Equation~\ref{eq:cd} {generally} depends on the {static} scene {and transient flux through \(\Sigma\) and \(\Xi\); this dependence {can be neglected}} in the background-limited {case}.

\subsection{Transient-Flux Statistics}
\label{sec:flux-statistics}

{For either solution choice}, we {estimate} the transient flux {using} covariance-aware photometry. {For} the prescribed science-side transformation {\(V\)}, the {transformed} adopted template triplet {is}
\begin{equation}
  \etau_{pc}:=V_p{}^\ell T_{\ell c}.
  \label{eq:transformed-transient-template}
\end{equation}
{Here we consider transformations \(V\) that preserve the linear independence of the columns of \(T\), as every invertible \(V\) does.} {The} transient flux estimator {is}
\begin{equation}
  \widehat F_b
  :=\Re\!\left[\left(\omega^p\right)^*D_p\right],
  \label{eq:flux-estimator}
\end{equation}
{where the adopted pixel weights are}
\begin{equation}
  \begin{gathered}
  \omega^p:={Z^p{}_c}
  \bigl({\Imat}_b^{-1}\bigr)^{c1},\\
  ({\Imat}_b)_{cc'}
  :=\etau_{pc}^*{Z^p{}_{c'}},\quad
  {Z^p{}_c:=(\Delta^+)^{pq}\etau_{qc}}.
  \end{gathered}
  \label{eq:flux-weight}
\end{equation}
{{Here,} \(\Imat_b\) is the {positive-definite} template {calibration} matrix and \({\Delta}^+\) {is} the Moore--Penrose pseudoinverse {of the physical difference covariance}.} The covariance-aware weights satisfy
\begin{equation}
  (\omega^p)^*\etau_{pc}=\delta_{1c},
  \label{eq:flux-weight-calibration}
\end{equation}
which we refer to as the \emph{weight calibration condition}: the weights are required to leave the flux invariant under the linear measurement of the adopted template, and to be blind to the two single-axis dipole images. {Within the approximation of Equation~\ref{eq:joint-shift-tangent}, this condition guarantees that the measured flux has zero response to an error in the adopted transient position. A more accurate adopted transient position remains helpful in suppressing the higher-order contributions neglected in Equation~\ref{eq:joint-shift-tangent}.}

{The conditional mean, with the flux-estimate bias written explicitly, is
\begin{equation}
  \begin{gathered}
  \mathbb E[\widehat F_b\mid f,F_b]
  =F_b+{\mathscr B}_b(f),\\
  {\mathscr B}_b(f):=\Re\!\left[(\omega^p)^*\mu_p(f)\right].
  \end{gathered}
  \label{eq:flux-bias}
\end{equation}}%
{The conditional variance is
\begin{equation}
  \operatorname{Var}(\widehat F_b\mid f,F_b)
  =(\omega^p)^*\Delta_{pq}\omega^q
  =\bigl({\Imat}_b^{-1}\bigr)^{11}=:\mathcal I_b^{-1}.
  \label{eq:flux-variance}
\end{equation}}%
When the difference is unbiased for every static scene, that bias term vanishes, recovering an unconditionally unbiased flux estimate. The estimator's S/N is defined as
\begin{equation}
  {\snr}_b:={F_b}\mathcal I_b^{1/2}.
  \label{eq:transient-snr}
\end{equation}
Note that the potential bias in the transient flux does not enter this S/N.

We note that this photometric flow, from the adopted weight to the flux statistics and the S/N, is fully determined by the difference-image mean and covariance together with the {transformed} adopted template triplet, regardless of how the difference is produced. Appendix~\ref{app:optimal-photometry} {provides a general treatment of covariance-aware linear photometry, proving} the optimality of this weight among calibrated linear weights and {describing} {S/N} retention under {linear transformations}.

For comparison, define a baseline with no reference subtraction, applying the same weighted photometry directly to the transformed science image. We mark it by \(\infty\) as a right superscript; this trivial difference image and its conditional mean are
\begin{equation}
  \begin{gathered}
  D_p^\infty
  :=V_p{}^\ell S_\ell,\\
  \mathbb E[D_p^\infty\mid f,F_b]
  =F_b\tau_p+V_p{}^\ell B_{\ell\alpha}f^\alpha.
  \end{gathered}
  \label{eq:ideal-reference-difference}
\end{equation}
Its covariance contains only the science-side contribution \(\Theta\). The corresponding covariance-aware weight is built by the same prescription, now with \(\Theta\), using
\begin{equation}
  ({\Imat}_b^\infty)_{cc'}
  :=\etau_{pc}^*(\Theta^+)^{pq}\etau_{qc'}{,}
  \label{eq:ideal-reference-weight}
\end{equation}
{where \(\Imat_b^\infty\) is referred to as the template {calibration} matrix for this baseline. Its S/N is}
\begin{equation}
  {\snr}_b^\infty
  :={F_b}
  \left[\mathcal I_b^\infty\right]^{1/2},
  \quad
  \mathcal I_b^\infty
  :=\Bigl\{\Bigl[\bigl({\Imat}_b^\infty\bigr)^{-1}\Bigr]^{11}\Bigr\}^{-1}.
  \label{eq:ideal-reference-snr}
\end{equation}
No reference-side operation is involved in this baseline. The S/N retention factor is therefore
\begin{equation}
  \zeta_b
  :=\frac{{\snr}_b}{{\snr}_b^\infty}
  =\left[
    \frac{\mathcal I_b}{\mathcal I_b^\infty}
  \right]^{1/2}
  \in(0,1] .
  \label{eq:snr-retention}
\end{equation}
The bound follows because the reference fit adds a positive-semidefinite noise covariance to \(\Theta\). The S/N retention factor may be scene dependent due to the involvement of the full physical covariance.

\begingroup
So far, we have developed the flux statistics for each science exposure separately. For light-curve analysis, we may also need to account for correlations between flux estimates from different exposures. These correlations arise because the difference images share noise propagated from the same fitted static scene. For exposures \(b\) and \(b'\), the conditional flux covariance is
\begin{equation}
  \begin{gathered}
  \operatorname{Cov}(\widehat F_b,\widehat F_{b'})
  =\Re\bigl\{[\omega^p(b)]^*\Delta_{pq}(b,b')\,\omega^q(b')\bigr\},\\
  \Delta_{pq}(b,b'):=\operatorname{Cov}\bigl(D_p(b),D_q(b')\bigr).
  \end{gathered}
  \label{eq:crossepoch}
\end{equation}
Here we write the previously suppressed exposure labels explicitly as parenthesized arguments. For \(b=b'\), this expression reduces to the single-exposure variance in Equation~\ref{eq:flux-variance}.
\endgroup

\subsection{Scene-Independent Whitening}
\label{sec:practical-v}

Across the sections above, the science-side transformation \(V\) has been treated as prescribed. {For either solution choice, we now choose \(V\) to whiten the} scene-independent noise component for transient detection and standalone external use. Where that component dominates, as in the background, the pixels of the difference are approximately uncorrelated.

Combining Equations~\ref{eq:scene-covariance} and \ref{eq:cd}, the difference covariance depends linearly on the two input covariances. For arbitrary reference and science covariances \(\Sigma^\circ\) and \(\Xi^\circ\), define the covariance function
\begin{equation}
  \begin{gathered}
  \Delta_{pq}[\Sigma^\circ,\Xi^\circ]:={}\\
  V_p{}^\ell\bigl[
  B_{\ell\alpha}G^{\alpha i}\Sigma^\circ_{ij}(G^{\beta j})^*B_{m\beta}^*
  +\Xi^\circ_{\ell m}
  \bigr](V_q{}^m)^*.
  \end{gathered}
  \label{eq:practical-covariance-map}
\end{equation}
We split the physical covariances into their scene-independent components and positive-semidefinite remainders:
\begin{equation}
  \begin{gathered}
  \Sigma_{ij}=\widetilde\Sigma_{ij}+\Sigma'_{ij},
  \quad
  \Xi_{\ell m}=\widetilde\Xi_{\ell m}+\Xi'_{\ell m}.
  \end{gathered}
  \label{eq:practical-input-covariance-components}
\end{equation}
Here \(\widetilde\Xi\succ0\) is the scene-independent science covariance, real symmetric and specified in advance like \(\widetilde\Sigma\), while \(\Sigma'\succeq0\) and \(\Xi'\succeq0\) collect the remaining physical-noise contributions. Linearity then gives the two-component difference covariance directly:
\begin{equation}
  \Delta_{pq}[\Sigma,\Xi]
  =\Delta_{pq}[\widetilde\Sigma,\widetilde\Xi]
  +\Delta_{pq}[\Sigma',\Xi'].
  \label{eq:practical-covariance-components}
\end{equation}
We choose \(V\) so that the scene-independent first component of Equation~\ref{eq:practical-covariance-components} is white. We define
\begin{equation}
  \begin{aligned}
  \mathcal C_{\ell m}
  &:=\Delta_{\ell m}[\widetilde\Sigma,\widetilde\Xi]\Big|_{V=I}\\
  &\phantom{:}=B_{\ell\alpha}G^{\alpha i}\widetilde\Sigma_{ij}
  \left(G^{\beta j}\right)^*B_{m\beta}^*
  +\widetilde\Xi_{\ell m}.
  \end{aligned}
  \label{eq:practical-background-covariance}
\end{equation}
to be the scene-independent component of the covariance of the native difference. The whitening choice is therefore
\begin{equation}
  V=\mathcal V,
  \quad
  \mathcal V:=\mathcal C^{-1/2},
  \label{eq:practical-background-whitening}
\end{equation}
where \(\mathcal C\) is the matrix given in Equation~\ref{eq:practical-background-covariance}.

Because \(\widetilde\Xi\succ0\) and \(G\widetilde\Sigma G^\dagger\succeq0\), the matrix \(\mathcal C\) satisfies \(\mathcal C\succ0\), so \(\mathcal V\) exists and is invertible. Its invertibility guarantees the sky-mode preservation condition in Equation~\ref{eq:science-preserving}; and since an invertible transformation preserves the attainable information as shown in Appendix~\ref{app:optimal-photometry}, we have \(\mathcal I_b(\mathcal V)=\mathcal I_b(I)\). Its S/N retention factor \(\zeta_b\) is therefore the same as for the native difference. The whitening transformation \(\mathcal V\) depends only on the known responses and scene-independent covariances and is therefore scene blind, as desired.

\subsection{\texorpdfstring{{Unbiasedness and Regularization}}{Unbiasedness and Regularization}}
\label{sec:exact-and-regularized-bias}\label{sec:ridge}

The exact choice indeed yields an unbiased difference whenever the existence condition in Equation~\ref{eq:null-inclusion} holds. Since \(\widetilde\Sigma\succ0\), \(H\) and \(A\) have the same null space, and \(P_+=H^+H\) is the orthogonal projector onto \(\Range(H)\). The conditional-mean reconstruction error therefore satisfies
\begin{equation}
  \mathcal E_+(f)\in\Null(A).
  \label{eq:gls-mean-nullspace}
\end{equation}
Given \(\Null(A)\subseteq\Null(B)\), this error is also invisible to the science response, and the difference bias vanishes unconditionally, as desired:
\begin{equation}
  \mu_{+,p}(f)
  =-V_p{}^\ell B_{\ell\alpha}\mathcal E_+^\alpha(f)
  =0,
  \quad \forall f,
  \label{eq:gls-zero-bias}
\end{equation}
{so the bias term in Equation~\ref{eq:flux-bias} also vanishes and covariance-aware photometry yields an unbiased flux estimate under this null-space condition.} We note that the scene fit need not recover the full static scene to give an unbiased difference. Moreover, among all linear matching transformations that share the residual response of Equation~\ref{eq:gls-residual-operator}, the Gauss--Markov theorem shows that the {GLS-}{induced} \(U\) of Equation~\ref{eq:induced-matching} minimizes the covariance of the matched reference \(UR\), in the sense of the Loewner order under the adopted weighting covariance \(\widetilde\Sigma\).

Exact unbiasedness, however, has a cost: a sky mode only weakly constrained by the references is reconstructed with a large reference-side noise, which the exact choice faithfully propagates into the difference. Since exact cancellation is usually more than is needed in practice, the regularized choice trades a small bias for suppressing this amplification by shrinking the weakly constrained coefficients. To describe its effect, let \((s_r,\bm e_r)\) be the eigenpairs of \(H\). We have
\begin{equation}
  \begin{gathered}
  H_{\alpha\beta}\bm e_r^{\beta}=s_r\delta_{\alpha\beta}\bm e_r^{\beta},
  \quad
  (\bm e_r^{\alpha})^*\delta_{\alpha\beta}\bm e_{r'}^{\beta}=\delta_{rr'},\\
  s_r=(A_{i\alpha}\bm e_r^{\alpha})^*(\widetilde\Sigma^{-1})^{ij}A_{j\beta}\bm e_r^{\beta}\ge0 .
  \end{gathered}
  \label{eq:regularized-eigenmodes}
\end{equation}
Therefore, \(s_r\) can be interpreted as the noise-weighted sensitivity of the reference to the unit-amplitude sky mode \(\bm e_r\) under the adopted weighting covariance \(\widetilde\Sigma\). Projecting the static scene and its estimates, both the exact and the regularized one, onto these eigendirections,
\begin{equation}
  \begin{gathered}
  c_r:=(\bm e_r^{\alpha})^*\delta_{\alpha\beta}f^{\beta},\\
  \widehat c_{+,r}:=(\bm e_r^{\alpha})^*\delta_{\alpha\beta}\widehat f_{+}^{\,\beta},
  \quad
  \widehat c_{\lambda,k,r}:=(\bm e_r^{\alpha})^*\delta_{\alpha\beta}\widehat f_{\lambda,k}^{\,\beta},
  \end{gathered}
  \label{eq:regularized-mode-coefficients}
\end{equation}
we see that, because the regularized solution map \(Q_{\lambda,k}\) is a polynomial in \(H_\lambda^{-1}\), it shares the eigenvectors of \(H\) and acts on each of them as a scalar; its behavior can therefore be summarized as follows: for every mode with \(s_r>0\), it scales the exact projected coefficient by a fixed shrinkage factor,
\begin{equation}
  \begin{gathered}
  \widehat c_{\lambda,k,r}=\phi_{\lambda,k,r}\,\widehat c_{+,r},\\
  \phi_{\lambda,k,r}:=1-\bigl(\frac{\lambda}{s_r+\lambda}\bigr)^{k+1},
  \quad 0<\phi_{\lambda,k,r}<1 .
  \end{gathered}
  \label{eq:regularized-shrinkage-factor}
\end{equation}
Along the modes with \(s_r=0\), both estimates vanish. Consequently, for every mode with \(s_r>0\), the regularization rescales the conditional mean of the projected coefficient relative to its exact counterpart,
\begin{equation}
  \mathbb E[\widehat c_{+,r}\mid f]=c_r ,
  \quad
  \mathbb E[\widehat c_{\lambda,k,r}\mid f]=\phi_{\lambda,k,r} c_r ,
  \label{eq:regularized-mode-mean}
\end{equation}
and likewise the scene-independent component of its covariance, i.e., the component under the adopted weighting covariance \(\widetilde\Sigma\):
\begin{equation}
  \begin{gathered}
  \operatorname{Cov}_{\widetilde\Sigma}(\widehat c_{+,r},\widehat c_{+,r'}\mid f)
  =\frac{\delta_{rr'}}{s_r},\\
  \operatorname{Cov}_{\widetilde\Sigma}(\widehat c_{\lambda,k,r},\widehat c_{\lambda,k,r'}\mid f)
  =\phi_{\lambda,k,r}^2\,\frac{\delta_{rr'}}{s_r}.
  \end{gathered}
  \label{eq:regularized-mode-statistics}
\end{equation}
Since the regularization shrinks the projected coefficient of each mode by \(\phi_{\lambda,k,r}\), the shrinkage naturally appears in its conditional mean, by the factor \(\phi_{\lambda,k,r}\), and in its scene-independent covariance component, by the factor \(\phi_{\lambda,k,r}^2\). The action of the regularization on the scene-dependent covariance component is similar: its entry for the pair of modes \((r,r')\) is multiplied by \(\phi_{\lambda,k,r}\phi_{\lambda,k,r'}\), while the counterpart covariance matrix is no longer diagonal.

The parameters \(\lambda\) and \(k\) control this bias--variance trade-off. According to Equation~\ref{eq:regularized-shrinkage-factor}, for a sky mode with a normal reference sensitivity, \(s_r\gg\lambda\), the shrinkage factor \(\phi_{\lambda,k,r}\) is close to one, making the shrinkage marginal. That is, the regularization behaves essentially trivially on such a sky mode and keeps its projected coefficient aligned with the Moore--Penrose value. In short, the normal sky modes are essentially immune to the regularization. It is therefore clear why we introduce the refinement: through the exponent \(k+1\) in Equation~\ref{eq:regularized-shrinkage-factor}, the refinement steps push \(\phi_{\lambda,k,r}\) even closer to one for the normal sky modes, keeping the solution even closer to the Moore--Penrose solution and further reducing the potential bias, while the suppression of the weak sky modes is retained. We demonstrate the effect of the regularization from the static-scene fit to the resulting difference image in a particular case in Appendix~\ref{app:difference-level-tradeoff}.

From a Bayesian perspective, the unrefined ridge step acts like placing an isotropic zero-mean Gaussian prior with variance \(\lambda^{-1}\) on the scene coefficients under a Gaussian likelihood with covariance \(\widetilde\Sigma\), pulling weakly constrained modes toward zero. This Bayesian reading serves only to motivate the point estimate, and we do not use it as a physical prior on galaxies. Rather, the penalty serves to damp noise in poorly constrained sky modes, while iterative refinement pushes well-observed modes back toward the prior-free unbiased solution.

\section{Differencing with the Joint Construction}
\label{sec:noref}

The joint construction fits the static scene to both the reference and science exposures, renders that estimate into each science exposure, and subtracts it. The science exposures carry additional information about the static sky, but this information is entangled with the transient signal. To protect the scene fit from the transient, we use only the component of each science exposure orthogonal to its adopted template triplet under the scene-independent weighting covariance. As in Section~\ref{sec:estimator}, an exact choice and a regularized choice are discussed in this section.

Although all science exposures enter the scene fit, science-pixel quantities refer to one exposure at a time. We retain the dependent-index convention of Section~\ref{sec:estimator}: the indices \(\ell,m,p,q\) identify their science exposure, so its label \(b\) is suppressed whenever such an index is present and retained for science-side scalars. Other index-free science-side quantities are understood to refer to the exposure specified by the context. Throughout, a science exposure used for the joint static-scene fit carries the separate label \(\bsc\in\mathcal B\), which distinguishes it from the science exposure \(b\) being differenced.

\subsection{The Joint Static-Scene Fit and Differencing}
\label{sec:joint-fit}
\label{sec:joint-template-error}

Unlike Section~\ref{sec:estimator}, where the static scene is estimated by finding the trial scene that best explains the observed reference exposures alone, the joint construction requires the trial scene to explain the observed reference and science exposures together. A science exposure is modeled by Equation~\ref{eq:S-extended}, in which the transient enters through the adopted template triplet \(T_{\ell c}\) with the three amplitudes \(\amp_b^{c}\). These amplitudes are unknown, so the joint fit carries them as three free parameters per science exposure. For each science exposure \(\bsc\), let \(\varPhi_{\bsc}^{c}\) denote the trial amplitudes acting on the adopted template triplet. As in Section~\ref{sec:practical-v}, each science exposure carries its own scene-independent weighting covariance \(\widetilde\Xi\succ0\).

For the exact choice, the joint GLS objective for simultaneously optimizing the static scene and the per-exposure amplitudes is
\begin{equation}
  \begin{gathered}
  \chi_{\rm J}^2\!\left(g,\{\varPhi_{\bsc}\}\right)
  :=\chi^2(g)
  +\sum_{\bsc\in\mathcal B}\chi_{\bsc}^2\!\left(g,\varPhi_{\bsc}\right),\\
  \begin{aligned}
  \chi_{\bsc}^2(g,\varPhi)
  &:={}\bigl(S_\ell-B_{\ell\alpha}g^\alpha-T_{\ell c}\varPhi^{c}\bigr)^*
  (\widetilde\Xi^{-1})^{\ell m}\\[-2pt]
  &\quad\times
  \bigl(S_m-B_{m\beta}g^\beta-T_{mc'}\varPhi^{c'}\bigr).
  \end{aligned}
  \end{gathered}
  \label{eq:joint-objective}
\end{equation}
The reference term \(\chi^2(g)\) is the reference-only objective defined in Equation~\ref{eq:gls-objective}. Profiling over the per-exposure amplitudes converts the joint problem into the following two-step minimization:
\begin{equation}
  \begin{gathered}
  \min_{g,\{\varPhi_{\bsc}\}}
  \chi_{\rm J}^2\!\left(g,\{\varPhi_{\bsc}\}\right)
  =\min_g\chi_{\rm P}^2(g),\\
  \chi_{\rm P}^2(g)
  :=\chi^2(g)
  +\sum_{\bsc\in\mathcal B}
  \min_{\varPhi_{\bsc}}\chi_{\bsc}^2\!\left(g,\varPhi_{\bsc}\right).
  \end{gathered}
  \label{eq:joint-nested-minimization}
\end{equation}
For each science exposure \(\bsc\), the inner minimization can be written as
\begin{equation}
  \min_{\varPhi}\chi_{\bsc}^2(g,\varPhi)
  =\left(S_\ell-B_{\ell\alpha}g^\alpha\right)^*\mathcal M^{\ell m}
  \left(S_m-B_{m\beta}g^\beta\right),
  \label{eq:joint-inner-minimum}
\end{equation}
where
\begin{equation}
  \begin{gathered}
  \mathcal M^{\ell m}
  :=\!(\widetilde\Xi^{-1})^{\ell m}
  -\mkern-1mu(\widetilde\Xi^{-1})^{\ell\ell'}T_{\ell'c}
  (\mathcal G^{-1})^{cc'}
  T_{m'c'}^{*}(\widetilde\Xi^{-1})^{m'm},\\
  \mathcal G_{cc'}
  :=T_{\ell''c}^{*}(\widetilde\Xi^{-1})^{\ell''m''}T_{m''c'} {.}
  \end{gathered}
  \label{eq:joint-deflated-precision}
\end{equation}
{Here} \(\mathcal G\) is {positive definite by template independence and \(\widetilde\Xi\succ0\)}. {The} weighting operator satisfies
\begin{equation}
  \mathcal M^{\ell m}T_{mc}=0
  \ \ \forall\,c,
  \quad
  \mathcal M\succeq0{.}
  \label{eq:joint-deflation-properties}
\end{equation}
We note that this weighting operator yields
\begin{equation}
  \bigl(T_{\ell c}\varPhi^{c}\bigr)^*\mathcal M^{\ell m}
  \bigl(T_{mc'}\varPhi^{c'}\bigr)=0
  \quad\forall\,\varPhi .
  \label{eq:joint-triplet-blind}
\end{equation}

Substituting Equation~\ref{eq:joint-inner-minimum} into Equation~\ref{eq:joint-nested-minimization}, the amplitudes disappear, leaving a minimization over the static scene alone,
\begin{equation}
  \begin{aligned}
  \chi_{\rm P}^2(g)
  &=\chi^2(g)
  +\sum_{\bsc\in\mathcal B}
  \bigl(S_\ell-B_{\ell\alpha}g^\alpha\bigr)^*
  \mathcal M^{\ell m}\\[-2pt]
  &\quad\times
  \bigl(S_m-B_{m\beta}g^\beta\bigr).
  \end{aligned}
  \label{eq:joint-profiled-objective}
\end{equation}
Seen this way, according to Equation~\ref{eq:joint-triplet-blind}, the optimization of the static scene is designed to be transparent to any linear combination of the three components of the adopted template triplet present in the science exposure, and hence insensitive to any transient signal lying in that adopted subspace. Only the information in each science exposure orthogonal to the adopted template triplet will be used to constrain the static scene. Differentiating Equation~\ref{eq:joint-profiled-objective} gives the joint normal equation
\begin{equation}
  (H_{\rm J})_{\alpha\beta}\widehat f_{{\rm J},+}^{\,\beta}
  =(\rho_{\rm J})_\alpha.
  \label{eq:joint-normal-equation}
\end{equation}
This has the same form as the reference-only normal equation in Equation~\ref{eq:gls-normal-equation}, but with \(H\) and \(\rho\) updated to
\begin{equation}
  \begin{aligned}
  (H_{\rm J})_{\alpha\beta}
  &:=H_{\alpha\beta}
  +\sum_{\bsc\in\mathcal B}
  B_{\ell\alpha}^*\mathcal M^{\ell m}B_{m\beta},\\
  (\rho_{\rm J})_\alpha
  &:=\rho_\alpha
  +\sum_{\bsc\in\mathcal B}
  B_{\ell\alpha}^*\mathcal M^{\ell m}S_m.
  \end{aligned}
  \label{eq:joint-normal-objects}
\end{equation}
Here \(H\) and \(\rho\) are the reference-only quantities defined in Equation~\ref{eq:gls-normal-equation}. The exact choice takes the Moore--Penrose solution of minimum coefficient norm,
\begin{equation}
  \widehat f_{{\rm J},+}^{\,\alpha}=Q_{{\rm J},+}^{\alpha\beta}(\rho_{\rm J})_\beta,
  \quad
  Q_{{\rm J},+}:=H_{\rm J}^{+}.
  \label{eq:joint-scene-solution}
\end{equation}

For the regularized choice, we apply the ridge and refinement to the joint normal equation. Likewise, with the ridge parameter \(\lambda>0\) and the number \(k\) of refinement steps as before, the ridged joint normal matrix is
\begin{equation}
  (H_{{\rm J},\lambda})_{\alpha\beta}:=(H_{\rm J})_{\alpha\beta}+\lambda\delta_{\alpha\beta},
  \quad H_{{\rm J},\lambda}\succ0,
  \label{eq:joint-ridged-normal-matrix}
\end{equation}
and the problem to solve becomes
\begin{equation}
  \begin{gathered}
  (H_{{\rm J},\lambda})_{\alpha\beta}\widehat f_{{\rm J},\lambda,0}^{\,\beta}=(\rho_{\rm J})_\alpha,\\
  (H_{{\rm J},\lambda})_{\alpha\beta}\widehat f_{{\rm J},\lambda,\iota}^{\,\beta}
    =(\rho_{\rm J})_\alpha+\lambda\delta_{\alpha\beta}\widehat f_{{\rm J},\lambda,\iota-1}^{\,\beta},
  \quad \iota=1,\ldots,k.
  \end{gathered}
  \label{eq:joint-refinement}
\end{equation}
Since \(H_{{\rm J},\lambda}\) is Hermitian positive definite, each round has a unique solution, and the final one, \(\widehat f_{{\rm J},\lambda,k}\), is the joint static-scene fit we use. Unrolling the recursion expresses the estimate through the joint solution map,
\begin{equation}
  \begin{gathered}
  \widehat f_{{\rm J},\lambda,k}^{\,\alpha}=Q_{{\rm J},\lambda,k}^{\alpha\beta}(\rho_{\rm J})_\beta,\\
  Q_{{\rm J},\lambda,k}:=H_{{\rm J},\lambda}^{-1}
  \sum_{\iota=0}^{k}(\lambda H_{{\rm J},\lambda}^{-1})^{\iota},
  \end{gathered}
  \label{eq:joint-solution-map}
\end{equation}
where \(Q_{{\rm J},\lambda,k}\) is Hermitian and positive definite. Equivalently, the estimate is the unique solution of the single normal equation
\begin{equation}
  (H_{{\rm J},\lambda,k})_{\alpha\beta}\widehat f_{{\rm J},\lambda,k}^{\,\beta}=(\rho_{\rm J})_\alpha,
  \quad
  H_{{\rm J},\lambda,k}:=Q_{{\rm J},\lambda,k}^{-1},
  \label{eq:joint-regularized-normal-equation}
\end{equation}
the joint counterpart of Equation~\ref{eq:regularized-normal-equation}.

Following Section~\ref{sec:scene-blind-construction}, {we introduce the unified notation}
\begin{equation}
  (\widehat f_{\rm J},Q_{\rm J}):=
  \begin{cases}
    (\widehat f_{{\rm J},+},Q_{{\rm J},+}), & \text{exact choice},\\
    (\widehat f_{{\rm J},\lambda,k},Q_{{\rm J},\lambda,k}),
      & \text{regularized choice}.
  \end{cases}
  \label{eq:joint-unified-solution-pair}
\end{equation}
In this notation, the joint scene estimate {has the unified form}
\begin{equation}
  \widehat f_{\rm J}^{\alpha}
  =Q_{\rm J}^{\alpha\beta}(\rho_{\rm J})_\beta.
  \label{eq:joint-linear-reconstruction}
\end{equation}
{Substituting the definition of \((\rho_{\rm J})_\beta\) from Equation~\ref{eq:joint-normal-objects} expresses the estimate as a linear map of the reference and science data}{,}
\begin{equation}
  \begin{gathered}
  \widehat f_{\rm J}^{\alpha}
  =G_{\rm R}^{\alpha i}R_i
  +\sum_{\bsc\in\mathcal B}G_{\bsc}^{\alpha\ell}S_\ell,\\
  G_{\rm R}^{\alpha i}
  :=Q_{\rm J}^{\alpha\beta}A_{j\beta}^*
  (\widetilde\Sigma^{-1})^{ji},
  \quad
  G_{\bsc}^{\alpha\ell}
  :=Q_{\rm J}^{\alpha\beta}B_{m\beta}^*\mathcal M^{m\ell}.
  \end{gathered}
  \label{eq:joint-reconstruction-maps}
\end{equation}
Here \(G_{\rm R}\) acts on the reference pixels, and \(G_{\bsc}\) on the science exposure \(\bsc\) used for the static-scene fit; the dependent index \(\ell\) in the sum therefore belongs to \(\bsc\). These reconstruction maps are scene blind, as desired: they depend only on the responses, adopted template triplets, scene-independent weighting covariances, and chosen solution rule. By Equation~\ref{eq:joint-deflation-properties}, each science-side map annihilates its adopted triplet,
\begin{equation}
  G_{\bsc}^{\alpha\ell}T_{\ell c}=0
  \quad\forall\,\bsc,c.
  \label{eq:joint-template-protection}
\end{equation}
Thus the transient signal of Equation~\ref{eq:S-extended} does not contribute to the static-scene reconstruction for either {solution} choice.

\subsection{Difference-Image Statistics}
\label{sec:joint-noise-performance}

For either {solution} choice, the joint static-scene estimate has conditional expectation
\begin{equation}
  \mathbb E[\widehat f_{\rm J}^{\alpha}\mid f,\{F_{\bsc}\}]
  =(P_{\rm J})^\alpha{}_{\beta}f^\beta,
  \quad
  (P_{\rm J})^\alpha{}_{\beta}:=Q_{\rm J}^{\alpha\gamma}(H_{\rm J})_{\gamma\beta},
  \label{eq:joint-scene-mean}
\end{equation}
and conditional-mean reconstruction error
\begin{equation}
  \mathcal E_{\rm J}^{\alpha}(f)
  :=\mathbb E[\widehat f_{\rm J}^{\alpha}\mid f,\{F_{\bsc}\}]-f^\alpha
  =\bigl[(P_{\rm J})^\alpha{}_{\beta}-\delta^\alpha{}_{\beta}\bigr]f^\beta.
  \label{eq:joint-scene-error}
\end{equation}
For the science exposure \(b\) being differenced, define the joint residual static-scene response by
\begin{equation}
  (C_{\rm J})_{p\alpha}
  :=V_p{}^\ell B_{\ell\beta}
  \bigl[\delta^\beta{}_{\alpha}-(P_{\rm J})^\beta{}_{\alpha}\bigr].
  \label{eq:joint-residual-operator}
\end{equation}
This response has the same form as Equation~\ref{eq:gls-residual-operator}, with \(P_{\rm J}\) in place of \(P\), and is scene blind likewise.

Rendering the estimate through \(B\), subtracting it from the science data, and applying the prescribed transformation \(V\) gives the difference image,
\begin{equation}
  (D_{\rm J})_p
  :=V_p{}^\ell\bigl(S_\ell-B_{\ell\alpha}\widehat f_{\rm J}^{\alpha}\bigr).
  \label{eq:joint-difference}
\end{equation}
As in Section~\ref{sec:scene-blind-construction}, one can first form the native difference with \(V=I\) and then apply \(V\). Combining Equations~\ref{eq:joint-scene-mean} and \ref{eq:joint-difference}, its conditional mean is
\begin{equation}
  \begin{gathered}
  \mathbb E[(D_{\rm J})_p\mid f,\{F_{\bsc}\}]
  =\etau_{pc}\amp_b^c+(\mu_{\rm J})_p(f),\\
  (\mu_{\rm J})_p(f)
  :=(C_{\rm J})_{p\alpha}f^\alpha.
  \end{gathered}
  \label{eq:joint-difference-mean}
\end{equation}
Here \(\etau_{pc}\) is the transformed {adopted} template triplet of Equation~\ref{eq:transformed-transient-template}, and \(\mu_{\rm J}\) represents the static-scene bias of the joint difference.

For either {solution} choice, we use the physical covariances \(\Sigma\) and \(\Xi\) of Equation~\ref{eq:physical-noise-covariances} to propagate the actual noise. The joint scene covariance can be written as
\begin{equation}
  \begin{aligned}
  \Pi_{\rm J}^{\alpha\beta}
  &:=\operatorname{Cov}(\widehat f_{\rm J}^{\alpha},
  \widehat f_{\rm J}^{\beta}\mid f,\{F_{\bsc}\})\\
  &=G_{\rm R}^{\alpha i}\Sigma_{ij}(G_{\rm R}^{\beta j})^*
  +\sum_{\bsc\in\mathcal B}G_{\bsc}^{\alpha\ell}\Xi_{\ell m}(\bsc)(G_{\bsc}^{\beta m})^*.
  \end{aligned}
  \label{eq:joint-scene-covariance}
\end{equation}
The dependent indices \(\ell,m\) inside the sum belong to the science exposure \(\bsc\) used for the static-scene fit, not to the science exposure being differenced. For a fixed science exposure \(b\), its pixels are correlated with the scene estimate they helped determine,
\begin{equation}
  \Upsilon_{{\rm J},\ell}{}^{\beta}
  :=\operatorname{Cov}(S_\ell,\widehat f_{\rm J}^{\beta}
  \mid f,\{F_{\bsc}\})
  =\Xi_{\ell m}(G_b^{\beta m})^*.
  \label{eq:joint-cross-covariance}
\end{equation}
Here \(G_b\) is the map of Equation~{\ref{eq:joint-reconstruction-maps}} at \(\bsc=b\). The covariance of the difference image is consequently
\begin{equation}
  \begin{aligned}
  (\Delta_{\rm J})_{pq}
  &:=\operatorname{Cov}\bigl(
  (D_{\rm J})_p,(D_{\rm J})_q\mid f,\{F_{\bsc}\}\bigr)\\
  &\phantom{:}=V_p{}^\ell\bigl[
  B_{\ell\alpha}\Pi_{\rm J}^{\alpha\beta}B_{m\beta}^*
  -\Upsilon_{{\rm J},\ell}{}^{\beta}B_{m\beta}^*\\
  &\quad
  -B_{\ell\alpha}(\Upsilon_{{\rm J},m}{}^{\alpha})^*
  +\Xi_{\ell m}
  \bigr]\bigl(V_q{}^m\bigr)^*.
  \end{aligned}
  \label{eq:joint-cd}
\end{equation}
The first and last terms mirror Equation~\ref{eq:cd}; the two additional negative cross terms are the imprint of using the science exposure itself in the static-scene fit.

\subsection{Transient-Flux Statistics}
\label{sec:joint-flux-statistics}

The covariance-aware photometry of Section~\ref{sec:flux-statistics} applies to the joint construction {for either solution choice}. The corresponding transient flux estimate {is}
\begin{equation}
  \widehat F_{{\rm J},b}
  :=\Re\!\left[(\omega_{\rm J}^p)^*(D_{\rm J})_p\right],
  \label{eq:joint-flux-estimator}
\end{equation}
{where the adopted pixel weights are}
\begin{equation}
  \begin{gathered}
  {\omega_{\rm J}^p:=(Z_{\rm J})^p{}_c
  \bigl(\Imat_{{\rm J},b}^{-1}\bigr)^{c1},}\\
  {(\Imat_{{\rm J},b})_{cc'}
  :=\etau_{pc}^*(Z_{\rm J})^p{}_{c'},\quad
  (Z_{\rm J})^p{}_c:=(\Delta_{\rm J}^+)^{pq}\etau_{qc}.}
  \end{gathered}
  \label{eq:joint-flux-weight}
\end{equation}
{Here,} \({\Imat}_{{\rm J},b}\) {is the} {template {calibration} matrix}. The transformed adopted template triplet \(\etau_{pc}\) {of Equation~\ref{eq:transformed-transient-template}} is {reused}, and the weight satisfies the calibration condition of Equation~\ref{eq:flux-weight-calibration}.

{Conditional on \(f\) and \(\{F_{\bsc}\}\), the corresponding mean is}
{
\begin{equation}
  \begin{gathered}
  \mathbb E[\widehat F_{{\rm J},b}]
  =F_b+{\mathscr B}_{{\rm J},b}(f),\\
  {\mathscr B}_{{\rm J},b}(f)
  :=\Re\!\left[(\omega_{\rm J}^p)^*(\mu_{\rm J})_p(f)\right],
  \end{gathered}
  \label{eq:joint-flux-bias}
\end{equation}
}%
where \((\mu_{\rm J})_p(f)\) is the joint difference-image bias of Equation~\ref{eq:joint-difference-mean}. {The flux-estimate bias \({\mathscr B}_{{\rm J},b}(f)\)} vanishes when the joint difference is unbiased. {The conditional variance is
\begin{equation}
  \operatorname{Var}(\widehat F_{{\rm J},b})
  =(\omega_{\rm J}^p)^*(\Delta_{\rm J})_{pq}\omega_{\rm J}^q
  =\bigl({\Imat}_{{\rm J},b}^{-1}\bigr)^{11}
  =:\mathcal I_{{\rm J},b}^{-1}.
  \label{eq:joint-flux-variance}
\end{equation}}%
The estimator's S/N is defined as
\begin{equation}
  {\snr}_{{\rm J},b}:=F_b\mathcal I_{{\rm J},b}^{1/2}.
  \label{eq:joint-transient-snr}
\end{equation}
As before, this definition excludes the potential flux bias. {The general treatment in Appendix~\ref{app:optimal-photometry} also applies to the joint photometry above.} The science-only baseline of Equation~\ref{eq:ideal-reference-snr} is unchanged, since it involves no static-scene reconstruction. The joint S/N retention factor is therefore
\begin{equation}
  \zeta_{{\rm J},b}
  :=\frac{{\snr}_{{\rm J},b}}{{\snr}_b^\infty}
  =\left(\frac{\mathcal I_{{\rm J},b}}{\mathcal I_b^\infty}\right)^{1/2}.
  \label{eq:joint-snr-retention}
\end{equation}

\begingroup
Likewise, for light-curve analysis, we may also need to account for correlations between the joint flux estimates. For exposures \(b\) and \(b'\), their conditional covariance is
\begin{equation}
  \begin{gathered}
  \operatorname{Cov}(\widehat F_{{\rm J},b},\widehat F_{{\rm J},b'})
  =\Re\bigl\{[\omega_{\rm J}^p(b)]^*(\Delta_{\rm J})_{pq}(b,b')\,\omega_{\rm J}^q(b')\bigr\},\\
  (\Delta_{\rm J})_{pq}(b,b'):=\operatorname{Cov}\bigl((D_{\rm J})_p(b),(D_{\rm J})_q(b')\bigr),
  \end{gathered}
  \label{eq:joint-crossepoch}
\end{equation}
which reduces to Equation~\ref{eq:joint-flux-variance} for \(b=b'\).
\endgroup

\par\removelastskip\vskip 0pt
\begingroup
\subsection{Scene-Independent Whitening}
\label{sec:joint-practical-v}

For {either solution choice in} the {joint construction}, we again choose \(V\) to whiten the scene-independent noise component of the difference image. For science exposure \(b\), the corresponding component of the native difference covariance is
\begin{equation}
  \mathcal C_{\rm J}
  :=\Delta_{\rm J}[\widetilde\Sigma,\widetilde\Xi]\big|_{V=I},
  \label{eq:joint-background-covariance}
\end{equation}
where, following the convention of Equation~\ref{eq:practical-covariance-map}, \(\Delta_{\rm J}[\Sigma^\circ,\Xi^\circ]\) denotes the covariance function defined by Equation~\ref{eq:joint-cd} for arbitrary input covariances, with the reconstruction maps held fixed. The whitening transformation is likewise given by
\begin{equation}
  V=\mathcal V_{\rm J},
  \quad \mathcal V_{\rm J}:=\mathcal C_{\rm J}^{-1/2}.
  \label{eq:joint-background-whitening}
\end{equation}

{When \(\mathcal C_{\rm J}\) is positive definite, \(\mathcal V_{\rm J}\) exists and is invertible.}
{In this case, the invertibility of \(\mathcal V_{\rm J}\)} guarantees the sky-mode preservation condition of Equation~\ref{eq:science-preserving} and preserves the attainable photometric information, as shown in Appendix~\ref{app:optimal-photometry}; the S/N retention factor \(\zeta_{{\rm J},b}\) is therefore unchanged from the native joint difference. The transformation \(\mathcal V_{\rm J}\) depends only on the fixed responses, adopted template triplets, scene-independent covariances, and {chosen solution rule}, and is therefore scene blind, as desired.
\endgroup

\subsection{\texorpdfstring{{Unbiasedness and Regularization}}{Unbiasedness and Regularization}}
\label{sec:joint-differencing}

For the exact choice, \(P_{{\rm J},+}=H_{\rm J}^{+}H_{\rm J}\) is the orthogonal projector onto \(\Range(H_{\rm J})\). Since each science contribution to \(H_{\rm J}\) is positive semidefinite, the conditional-mean reconstruction error satisfies
\begin{equation}
  \mathcal E_{{\rm J},+}(f)\in\Null(H_{\rm J})
  \subseteq\Null(H)=\Null(A).
  \label{eq:joint-mean-nullspace}
\end{equation}
Unlike in the reference-only construction, the null space of the orthogonal projector \(P_{{\rm J},+}\) need not coincide with \(\Null(A)\). As desired, the reconstruction error of the joint fit {lies in a subspace of \(\Null(A)\)}. In short, the joint fit of the static scene is safe and {can be} better constrained: transparent to the transient signal, and yet informed by all exposures. Under the sky-mode preservation condition of Equation~\ref{eq:science-preserving}, the joint difference {\(D_{{\rm J},+}\)} is unbiased for every static scene if and only if
\begin{equation}
  \Null(H_{\rm J})\subseteq\Null(B).
  \label{eq:joint-exact-cancellation-condition}
\end{equation}
This condition guarantees that the mean static-scene reconstruction error \(\mathcal E_{{\rm J},+}(f)\), confined to \(\Null(H_{\rm J})\) by Equation~\ref{eq:joint-mean-nullspace}, is invisible to \(B\), and therefore to \(VB\), so that the bias \(\mu_{{\rm J},+}(f)\) vanishes. {The bias term in Equation~\ref{eq:joint-flux-bias} therefore also vanishes, so covariance-aware photometry yields an unbiased flux estimate under the null-space condition in Equation~\ref{eq:joint-exact-cancellation-condition}.} Unsurprisingly, the joint construction attains an unbiased difference more easily than the reference-only construction: the additional science exposures can rescue some sky modes invisible to the reference, so Equation~\ref{eq:joint-exact-cancellation-condition} can hold even when the reference-only existence condition fails. When the existence condition \(\Null(A)\subseteq\Null(B)\) in Equation~\ref{eq:null-inclusion} holds, the static-scene bias of the joint difference {\(D_{{\rm J},+}\)} therefore vanishes as well.

For the regularized choice, the eigenmode interpretation of Section~\ref{sec:ridge} applies with \(H\) replaced by \(H_{\rm J}\). For each positive eigenvalue \(s_r\) of \(H_{\rm J}\), the shrinkage factor of Equation~\ref{eq:regularized-shrinkage-factor} scales the exact joint coefficient and its conditional mean by \(\phi_{\lambda,k,r}\), and the scene-independent component of its variance by \(\phi_{\lambda,k,r}^2\). Along the modes with \(s_r=0\), both estimates vanish. The parameters \(\lambda\) and \(k\) likewise control the same bias--variance trade-off for the joint fit.

\begingroup
\renewcommand{\actheadfirst}[2]{\noalign{\vskip 1pt}\multicolumn{#1}{c}{\textit{#2}}\\ \noalign{\vskip 1pt}\hline\noalign{\vskip 1pt}}
\renewcommand{\acthead}[2]{\noalign{\vskip 1pt}\hline\noalign{\vskip 1pt}\multicolumn{#1}{c}{\textit{#2}}\\ \noalign{\vskip 1pt}\hline\noalign{\vskip 1pt}}
\begin{deluxetable*}{cclp{0pt}l@{\hspace{5pt}}c}[t]
\setlength{\tabcolsep}{2.5pt}
\tablewidth{0pt}
\tablecaption{Matrix-free actions used in this work.\label{tab:actions}}
\tablehead{\colhead{Label} & \colhead{\makebox[0.7in]{Action}} & \colhead{Operator} & & \colhead{{Computation}} & \colhead{Eq.}}
\startdata
\actheadfirst{6}{Response}
\act{R1} & \(A_{j\beta}h^\beta\) & \actop{reference response}
  &  & \actbf{{type-2 NUFFT}}
  & \ref{eq:static-forward-nufft-action}\\[0pt]
\act{R2} & \(A_{i\alpha}^*y^i\) & \actop{adjoint reference response}
  &  & \actbf{{type-1 NUFFT}}
  & \ref{eq:static-adjoint-nufft-action}\\[0pt]
\act{R3} & \(B_{\ell\alpha}h^\alpha\) & \actop{science response}
  &  & \actbf{{type-2 NUFFT}}
  & \ref{eq:science-render-nufft}\\[0pt]
\act{R4} & \(B_{\ell\alpha}^*v^\ell\) & \actop{adjoint science response}
  &  & \actbf{{type-1 NUFFT}}
  & \ref{eq:science-adjoint-nufft-action}\\[0pt]
\acthead{6}{Static-scene fit}
\act{S1} & \(H_{\alpha\beta}h^\beta\) & \actop{{reference-only normal matrix}}
  &  & \actbf{{\act{R1}, \act{R2}}}
  & \ref{eq:static-matrix-free-action}\\[0pt]
\act{S2} & \((H_{\rm J})_{\alpha\beta}h^\beta\) & \actop{joint normal matrix}
  &  & \actbf{{\act{S1}, \act{R3}, \act{R4}}}
  & \ref{eq:static-matrix-free-action}\\[0pt]
{\act{S3}} & {\((H_\lambda)_{\alpha\beta}h^\beta\)} & \actop{{reference-only ridged normal matrix}}
  &  & \actbf{{\act{S1}}}
  & {\ref{eq:generic-ridged-action}}\\[0pt]
{\act{S4}} & {\((H_{{\rm J},\lambda})_{\alpha\beta}h^\beta\)} & \actop{{joint ridged normal matrix}}
  &  & \actbf{{\act{S2}}}
  & {\ref{eq:generic-ridged-action}}\\[0pt]
{\act{S5}} & {\(Q_{\lambda,k}^{\alpha\beta}g_\beta\)} & \actop{{reference-only solution map}}
  &  & \actbf{{\act{S3}, CG solves}}
  & {\ref{eq:static-refinement-workflow}, \ref{eq:solution-map-action}}\\[0pt]
{\act{S6}} & {\(Q_{{\rm J},\lambda,k}^{\alpha\beta}g_\beta\)} & \actop{{joint solution map}}
  &  & \actbf{{\act{S4}, CG solves}}
  & {\ref{eq:static-refinement-workflow}, \ref{eq:solution-map-action}}\\[0pt]
\acthead{6}{{Whitening}}
\act{W1} & {\(\mathcal C_{\ell m}v^m\)} & \actop{{reference-only scene-independent covariance}}
  &  & \actbf{{\act{R4}, \act{S5}, \act{S1}, \act{S5}, \act{R3}}}
  & {\ref{eq:covariance-first-pass}, \ref{eq:matrix-free-background-action}}\\[0pt]
\act{W2} & {\((\mathcal C_{\rm J})_{\ell m}v^m\)} & \actop{{joint scene-independent covariance}}
  &  & \actbf{{\act{R4}, \act{S6}, \act{R4}, \act{R3}, \act{S2}, \act{S6}, \act{R3}}}
  & {\ref{eq:covariance-first-pass}, \ref{eq:joint-cross-vector-c}, \ref{eq:joint-cross-vector-b}, \ref{eq:joint-matrix-free-covariance-action}}\\[0pt]
{\act{W3}} & {\(\BulletAccent{\mathcal V}_p{}^\ell v_\ell\)} & \actop{{reference-only whitening}}
  &  & \actbf{{FFT}}
  & {\ref{eq:sampled-kernel}, \ref{eq:corrected-kernel}, \ref{eq:local-window-restriction}, \ref{eq:ideal-local-whitener-action}, \ref{eq:ideal-local-whitener-blend}, \ref{eq:adopted-whitening-action}}\\[0pt]
{\act{W4}} & {\((\BulletAccent{\mathcal V}_{\rm J})_p{}^\ell v_\ell\)} & \actop{{joint whitening}}
  &  & \actbf{{FFT}}
  & {\ref{eq:sampled-kernel}, \ref{eq:corrected-kernel}, \ref{eq:local-window-restriction}, \ref{eq:ideal-local-whitener-action}, \ref{eq:ideal-local-whitener-blend}, \ref{eq:adopted-whitening-action}}\\[0pt]
{\act{W5}} & {\((\BulletAccent{\mathcal V}_p{}^\ell)^*v^p\)} & \actop{{reference-only adjoint whitening}}
  &  & \actbf{{FFT}}
  & {\ref{eq:sampled-kernel}, \ref{eq:corrected-kernel}, \ref{eq:ideal-local-whitener-action}, \ref{eq:adopted-whitening-adjoint}}\\[0pt]
{\act{W6}} & {\(\bigl[(\BulletAccent{\mathcal V}_{\rm J})_p{}^\ell\bigr]^*v^p\)} & \actop{{joint adjoint whitening}}
  &  & \actbf{{FFT}}
  & {\ref{eq:sampled-kernel}, \ref{eq:corrected-kernel}, \ref{eq:ideal-local-whitener-action}, \ref{eq:adopted-whitening-adjoint}}\\[0pt]
\acthead{6}{{Photometry}}
{\act{P1}} & {\(H_{\beta\gamma}[\Sigma]h^\gamma\)} & \actop{{reference-only physical normal matrix}}
  &  & \actbf{{\act{R1}, \act{R2}}}
  & {\ref{eq:normal-matrix-of-covariance}}\\[0pt]
{\act{P2}} & {\((H_{\rm J})_{\beta\gamma}[\Sigma,\Xi]h^\gamma\)} & \actop{{joint physical normal matrix}}
  &  & \actbf{{\act{P1}, \act{R3}, \act{R4}}}
  & {\ref{eq:joint-normal-matrix-of-covariance}}\\[0pt]
{\act{P3}} & {\((\Delta|_I)_{\ell m}v^m\)} & \actop{{reference-only native physical covariance}}
  &  & \actbf{{\act{R4}, \act{S5}, \act{P1}, \act{S5}, \act{R3}}}
  & {\ref{eq:covariance-first-pass}, \ref{eq:matrix-free-background-action}}\\[0pt]
{\act{P4}} & {\((\Delta_{\rm J}|_I)_{\ell m}v^m\)} & \actop{{joint native physical covariance}}
  &  & \actbf{{\act{R4}, \act{S6}, \act{R4}, \act{R3}, \act{P2}, \act{S6}, \act{R3}}}
  & {\ref{eq:covariance-first-pass}, \ref{eq:joint-cross-vector-c}, \ref{eq:joint-cross-vector-b}, \ref{eq:joint-matrix-free-covariance-action}}\\[0pt]
{\act{P5}} & {\(\BulletAccent{\Delta}_{pq}v^q\)} & \actop{{reference-only delivered physical covariance}}
  &  & \actbf{{\act{W5}, \act{P3}, \act{W3}}}
  & {\ref{eq:delivered-physical-covariance}}\\[0pt]
{\act{P6}} & {\((\BulletAccent{\Delta}_{\rm J})_{pq}v^q\)} & \actop{{joint delivered physical covariance}}
  &  & \actbf{{\act{W6}, \act{P4}, \act{W4}}}
  & {\ref{eq:delivered-physical-covariance}}\\[0pt]
\enddata
\tablecomments{{Each entry applies a matrix to a single vector: a coefficient vector \(h\) or \(g\), a reference-pixel vector \(y\), or a science-pixel vector \(v\). The Computation column lists the main operations of each action in order of application to the input vector, omitting inexpensive weightings and additions. Some operations, notably in \act{S2}, \act{W2}, \act{P2}, and \act{P4}, are mutually independent and can run in parallel; the listed order is one valid sequence and does not expose these dependencies. {The Eq. column cites intermediate formulas followed by the action's defining equation, omitting references already given for component actions in other rows.} The shared formulas use the construction label introduced in Section~\ref{sec:computation}, omitted for reference-only entries and replaced by \({\rm J}\) for joint entries.}}
\end{deluxetable*}
\endgroup

\section{Matrix-Free Computation} \label{sec:computation}

{This section introduces a matrix-free approach covering the full computational flow of both constructions. For robustness, we adopt the regularized choice throughout. For both constructions, we use scene-independent whitening as the science-side transformation. The matrix-free formulas do not require diagonal input covariances, but our current implementation restricts both the scene-independent and full physical input covariances to diagonal form. Table~\ref{tab:actions} summarizes the matrix-free actions introduced in this section.}

{For simplicity, we use \(\oslash\) as a shared construction label, omitted for the reference-only construction and replaced by \({\rm J}\) for the joint construction. The same construction is understood throughout each formula, and quantities derived from construction-dependent inputs inherit the label.}
\label{par:construction-label}

\subsection{Computable Responses}
\label{sec:workform}

For reference pixel \(i\), let \(\bm u_i\) be its native detector-coordinate center and \(\xv_i:=\Gamma_{a_i}(\bm u_i)\) its shared-plane position under the full WCS. The effective kernel \(K_i\) on the shared plane carries two kinds of information that can be disentangled: where the kernel is placed, and how it looks once that placement is removed, namely its shape and normalization. Taking the pixel center \(\xv_i\) as the anchor point, the kernel can be described in a form that makes this disentanglement explicit. Recall that \(A_{i\alpha}\) is the noiseless signal in pixel \(i\) produced by a unit-amplitude Fourier scene mode \(\alpha\). Factoring out the phase of the anchor position disentangles the two kinds of information in this response: \begin{equation}
  \begin{gathered}
  A_{i\alpha}
  =W_{i\alpha}
  \exp\mkern2mu\bigl(2\pi\mathrm{i}\,\nuv_\alpha\cdot\xv_i\bigr),\\
  W_{i\alpha}
  :=\int_{\Omega-\xv_i} K_i(\xv_i+\bm s)
  \exp\mkern2mu\bigl(2\pi\mathrm{i}\,\nuv_\alpha\cdot\bm s\bigr)\dd^2s.
  \end{gathered}
  \label{eq:static-centered-transfer}
\end{equation}
This factorization follows exactly from Equation~\ref{eq:row} upon introducing the centered coordinate \(\bm s:=\xv-\xv_i\). The phase factor carries the anchor position, while \(W_{i\alpha}\), the centered transfer function of pixel \(i\), gives the Fourier response of its recentered effective kernel at \(\nuv_\alpha\). This separation is computationally useful. Once the positional information has been removed, the recentered kernel varies only slowly across the tile. The positional component can therefore be handled by a nonuniform fast Fourier transform \citep[NUFFT;][]{DuttRokhlin1993,GreengardLee2004}, while the profile information can be compressed into a representation with few degrees of freedom.

In real data, the profile factor \(W_{i\alpha}\) may vary from pixel to pixel but has limited spatial flexibility across the tile under consideration. We therefore represent it in a truncated singular-value-decomposition (SVD) basis \citep[cf.][]{Lauer2002}. For a reference pixel \(i\) in exposure \(a=a_i\), we have \begin{equation}
  W_{i\alpha}
  \simeq
  z_i{}^r\,\mathcal W^{(a)}_{r\alpha},
  \quad r=1,\ldots,r_{W,a}.
  \label{eq:static-transfer-compression}
\end{equation}
Here \(\mathcal W^{(a)}_{r\alpha}\) is the \(r\)th SVD basis vector in the coefficient space for exposure \(a\), and \(z_i{}^r\) is its coefficient at pixel \(i\). In our implementation, for each exposure we evaluate \(W_{i\alpha}\) at a modest grid of tile positions and perform a truncated SVD of the resulting matrix; this determines the basis vectors and their coefficients on that grid.\footnote{In our implementation, the coefficient subspace is first estimated from a representative subset of Fourier modes; full evaluations of \(W_{i\alpha}\) at a few selected tile positions then extend the basis vectors to the complete Fourier grid. This avoids a full high-dimensional SVD.} We then use a bilinear interpolation to obtain the coefficients \(z_i{}^r\) at every reference pixel. The retained rank \(r_{W,a}\) is chosen to balance approximation accuracy against computational cost.

The science response \(B_{\ell\alpha}\) admits the same treatment. For a pixel \(\ell\) in science exposure \(b\), write \(\xv_\ell:=\Gamma_b(\bm u_\ell)\). Following the same prescription as for the reference response, its centered factorization is \begin{equation}
  \begin{gathered}
  B_{\ell\alpha}
  =W_{\ell\alpha}
  \exp\mkern2mu\bigl(2\pi\mathrm{i}\,\nuv_\alpha\cdot\xv_\ell\bigr),\\
  W_{\ell\alpha}
  :=\int_{\Omega-\xv_\ell}K_\ell(\xv_\ell+\bm s)
  \exp\mkern2mu\bigl(2\pi\mathrm{i}\,\nuv_\alpha\cdot\bm s\bigr)\dd^2s{,}
  \end{gathered}
  \label{eq:science-centered-transfer}
\end{equation}
and its profile is compressed by the truncated-SVD representation \begin{equation}
  \begin{gathered}
  W_{\ell\alpha}
  \simeq z_\ell{}^r\,\mathcal W^{(b)}_{r\alpha},
  \quad r=1,\ldots,r_{W,b}.
  \end{gathered}
  \label{eq:science-transfer-compression}
\end{equation}
The retained ranks \(r_{W,a}\) and \(r_{W,b}\) therefore set the number of transforms required by the actions of the next subsection.

\subsection{Forward and Adjoint Response Actions}
\label{sec:response-actions}

The computations below use four basic operations: the forward and adjoint actions of the reference response \(A\) and each science response \(B\). For a coefficient vector \(h^\beta\) and a reference pixel \(j\) in exposure \(a=a_j\), Equations~\ref{eq:static-centered-transfer} and \ref{eq:static-transfer-compression} give the forward action,
\begin{equation}
  \begin{gathered}
  A_{j\beta}h^\beta
  \simeq
  \sum_{r=1}^{r_{W,a}}z_j{}^r
  \mathsf N_{2,j}^{(a,r)},\\
  \mathsf N_{2,j}^{(a,r)}
  :=
  \sum_\beta \mathcal W^{(a)}_{r\beta}h^\beta
    \exp\mkern2mu\bigl(
      2\pi\mathrm{i}\,\nuv_\beta\cdot\xv_j
    \bigr).
  \end{gathered}
  \label{eq:static-forward-nufft-action}
\end{equation}
For fixed \(a\) and \(r\), \(\mathsf N_{2,j}^{(a,r)}\) is one type-2 NUFFT, evaluating the weighted Fourier series at the irregular shared-plane positions \(\xv_j\) of valid pixels under arbitrary rotations, field distortion, and pixel masking. For a reference-pixel vector \(y^i\), the adjoint action is
\begin{equation}
  \begin{gathered}
  A_{i\alpha}^*y^i
  \simeq
  \sum_{a\in\mathcal A}\sum_{r=1}^{r_{W,a}}
  \bigl(\mathcal W^{(a)}_{r\alpha}\bigr)^*
  \mathsf N_{1,\alpha}^{(a,r)},\\
  \mathsf N_{1,\alpha}^{(a,r)}
  :=
  \sum_{i:a_i=a}(z_i{}^r)^*
  y^i
  \exp\mkern2mu\bigl(
    -2\pi\mathrm{i}\,\nuv_\alpha\cdot\xv_i
  \bigr).
  \end{gathered}
  \label{eq:static-adjoint-nufft-action}
\end{equation}
Here \(\mathsf N_{1,\alpha}^{(a,r)}\) is one type-1 NUFFT, evaluating the weighted Fourier sum of the pixel values on the frequency grid.

In parallel with Equations~\ref{eq:static-forward-nufft-action} and \ref{eq:static-adjoint-nufft-action}, the science factorizations of Equations~\ref{eq:science-centered-transfer} and \ref{eq:science-transfer-compression} give the counterpart actions of \(B\) for science exposure \(b\): the forward action,
\begin{equation}
  \begin{gathered}
  B_{\ell\alpha}h^\alpha
  \simeq
  \sum_{r=1}^{r_{W,b}}z_\ell{}^r
  \mathsf N_{2,\ell}^{(b,r)},\\
  \mathsf N_{2,\ell}^{(b,r)}
  :=\sum_\alpha
  \mathcal W^{(b)}_{r\alpha}
  h^\alpha
  \exp\mkern2mu\bigl(
  2\pi\mathrm{i}\,\nuv_\alpha\cdot\xv_\ell
  \bigr),
  \end{gathered}
  \label{eq:science-render-nufft}
\end{equation}
and adjoint action on a science-pixel vector \(v^\ell\),
\begin{equation}
  \begin{gathered}
  B_{\ell\alpha}^*v^\ell
  \simeq
  \sum_{r=1}^{r_{W,b}}
  \bigl(\mathcal W^{(b)}_{r\alpha}\bigr)^*
  \mathsf N_{1,\alpha}^{(b,r)},\\
  \mathsf N_{1,\alpha}^{(b,r)}
  :=\sum_{\ell}(z_\ell{}^r)^*
  v^\ell
  \exp\mkern2mu\bigl(
    -2\pi\mathrm{i}\,\nuv_\alpha\cdot\xv_\ell
  \bigr).
  \end{gathered}
  \label{eq:science-adjoint-nufft-action}
\end{equation}
Each action uses one NUFFT per exposure and retained basis vector, evaluated in our implementation with \texttt{FINUFFT} on CPUs \citep{Barnett2019} and \texttt{cuFINUFFT} on GPUs \citep{Shih2021}. The reference adjoint sums over all reference exposures, while each science exposure is handled separately.

\subsection{Static-Scene Fit}
\label{sec:matfree}
\label{sec:joint-computation}
\label{sec:science-rendering}

\begingroup
We compute the regularized static-scene fits of both constructions using matrix-free linear solves. {Using the construction label \(\oslash\), Equations~\ref{eq:regularized-reconstruction} and \ref{eq:joint-solution-map} express both fits in the common form}
\begin{equation}
  {\widehat f_{\oslash,\lambda,k}^{\,\alpha}}
  ={Q_{\oslash,\lambda,k}^{\alpha\beta}}{(\rho_{\oslash})_\beta}.
  \label{eq:generic-regularized-fit}
\end{equation}
{Here the \((\lambda,k)\) subscripts on \(\widehat f\) and \(Q\) identify the regularized choices in Equations~\ref{eq:unified-solution-pair} and \ref{eq:joint-unified-solution-pair}.}
\par\endgroup

{For either construction, the ridged normal matrix of Equation~\ref{eq:static-ridged-normal-matrix} or \ref{eq:joint-ridged-normal-matrix} takes the form}
\begin{equation}
  ({H_{\oslash,\lambda}})_{\alpha\beta}
  :={(H_{\oslash})_{\alpha\beta}}+\lambda\delta_{\alpha\beta},
  \quad {H_{\oslash,\lambda}}\succ0.
  \label{eq:generic-ridged-normal-matrix}
\end{equation}
{We compute \({\widehat f_{\oslash,\lambda,k}}\) through the successive linear solves prescribed in Equations~\ref{eq:static-refinement} and \ref{eq:joint-refinement}:}
\begin{equation}
  \begin{gathered}
  ({H_{\oslash,\lambda}})_{\alpha\beta}{\widehat f_{\oslash,\lambda,0}^{\,\beta}}={(\rho_{\oslash})_\alpha},\\
  ({H_{\oslash,\lambda}})_{\alpha\beta}{\widehat f_{\oslash,\lambda,\iota}^{\,\beta}}
    ={(\rho_{\oslash})_\alpha}+\lambda\delta_{\alpha\beta}{\widehat f_{\oslash,\lambda,\iota-1}^{\,\beta}},
  \quad \iota=1,\ldots,k.
  \end{gathered}
  \label{eq:static-refinement-workflow}
\end{equation}
Each round has the same Hermitian positive-definite matrix and a unique solution for \(\lambda>0\). We solve the linear system of each round by the conjugate-gradient (CG) method \citep{HestenesStiefel1952}, preconditioned with the Jacobi preconditioner \(\operatorname{diag}({H_{\oslash,\lambda}})\). The initial CG solve starts from zero; each later round starts from the preceding iterate.

CG requires only the action of \({H_{\oslash,\lambda}}\) on a trial coefficient vector \(h^\beta\), never the matrix itself. By Equation~\ref{eq:generic-ridged-normal-matrix},
\begin{equation}
  ({H_{\oslash,\lambda}})_{\alpha\beta}h^\beta
  ={(H_{\oslash})_{\alpha\beta}}h^\beta+\lambda\delta_{\alpha\beta}h^\beta,
  \label{eq:generic-ridged-action}
\end{equation}
so what remains is the action of \({H_{\oslash}}\) on \(h\). For clarity we write it separately for the two constructions. By the definitions of \(H\) and \(H_{\rm J}\) in Equations~\ref{eq:gls-normal-equation} and \ref{eq:joint-normal-objects}, both actions can be written as
\begin{equation}
  \begin{gathered}
  H_{\alpha\beta}h^\beta
  =A_{i\alpha}^*(\widetilde\Sigma^{-1})^{ij}
    \bigl(A_{j\beta}h^\beta\bigr),\\
  (H_{\rm J})_{\alpha\beta}h^\beta
  =H_{\alpha\beta}h^\beta+
    \sum_{\bsc\in\mathcal B}B_{\ell\alpha}^*(\bsc)\,
      \mathcal M^{\ell m}(\bsc)
      \bigl[B_{m\beta}(\bsc)h^\beta\bigr].
  \end{gathered}
  \label{eq:static-matrix-free-action}
\end{equation}
{These computations use the forward and adjoint actions of \(A\) and \(B\) in Section~\ref{sec:response-actions}, similar to matrix-free conjugate-gradient reconstruction in non-Cartesian magnetic resonance imaging \citep{Pruessmann2001,Fessler2005}. For the diagonal input covariances adopted in our implementation, the remaining work consists of inexpensive vector operations and a \(3\times3\) solve for each \(\mathcal M(\bsc)\) action of Equation~\ref{eq:joint-deflated-precision}.} Likewise, the right-hand sides of Equations~\ref{eq:gls-normal-equation} and \ref{eq:joint-normal-objects},
\begin{equation}
  \begin{gathered}
  \rho_\alpha=A_{i\alpha}^*(\widetilde\Sigma^{-1})^{ij}R_j,\\
  (\rho_{\rm J})_\alpha=\rho_\alpha+
    \sum\nolimits_{\bsc\in\mathcal B}B_{\ell\alpha}^*(\bsc)\,
    \mathcal M^{\ell m}(\bsc)\,S_m(\bsc),
  \end{gathered}
  \label{eq:matfree-rhs}
\end{equation}
{can be computed once for all refinement rounds using adjoint actions of \(A\) and \(B\) and the inexpensive operations described above.}

\begingroup
For fixed \({H_{\oslash}}\), \(\lambda\), and \(k\), the successive linear solves in Equation~\ref{eq:static-refinement-workflow} determine \({\widehat f_{\oslash,\lambda,k}}\) from the supplied right-hand-side coefficient vector \({\rho_{\oslash}}\). The same scheme remains valid with an arbitrary coefficient vector \(g\) in place of \({\rho_{\oslash}}\), thereby giving the action of the regularized solution map:
\begin{equation}
  {Q_{\oslash,\lambda,k}^{\alpha\beta}}g_\beta
  ={\widehat f_{\oslash,\lambda,k}^{\,\alpha}}\Bigr|_{{\rho_{\oslash}}\to g}.
  \label{eq:solution-map-action}
\end{equation}
The solution on the right-hand side is obtained from Equation~\ref{eq:static-refinement-workflow} with \(g\) in place of \({\rho_{\oslash}}\).
\par\endgroup

\subsection{Native Difference and Its Covariances}
\label{sec:computable-statistics}
Once the static-scene fit \({\widehat f_{\oslash,\lambda,k}}\) is available, rendering it into science exposure \(b\) and subtracting the result from that exposure gives the native difference, Equation~\ref{eq:rendered-scene-subtraction} or \ref{eq:joint-difference} at \(V=I\),
\begin{equation}
  ({D_{\oslash}}|_I)_\ell(b):=S_\ell(b)-B_{\ell\alpha}(b)\,{\widehat f_{\oslash,\lambda,k}^{\,\alpha}}.
  \label{eq:native-difference}
\end{equation}
The rendering is one forward action of \(B(b)\) through Equation~\ref{eq:science-render-nufft}. {We retain the dependent-index convention of Section~\ref{sec:estimator}, suppressing \(b\) when it is already identified by a science-pixel index.} Whitening this native difference gives the delivered image on which we measure the transient flux.

{For the subsequent whitening and photometry, we compute the actions of the scene-independent and physical covariances of the native difference on a trial science-pixel vector \(v^m\). For convenience, we define the following coefficient vector}
\begin{equation}
  {\mathfrak q_{\oslash}^\gamma}:={Q_{\oslash,\lambda,k}^{\gamma\alpha'}}B_{m\alpha'}^*v^m .
  \label{eq:covariance-first-pass}
\end{equation}
{We obtain \({\mathfrak q_{\oslash}}\) from \(v\) through the adjoint action of \(B\) in Equation~\ref{eq:science-adjoint-nufft-action}, followed by the action of \({Q_{\oslash,\lambda,k}}\) in Equation~\ref{eq:solution-map-action}. {For the joint construction only, we also form two science-pixel vectors for an input science covariance, one from the trial vector \(v\),}}
\begin{equation}
  {\mathfrak c^{m}[\Xi^\circ]
  :=\mathcal M^{m\ell}\Xi^\circ_{\ell m'}v^{m'}},
  \label{eq:joint-cross-vector-c}
\end{equation}
{and one from the coefficient vector \({\mathfrak q_{\rm J}}\),}
\begin{equation}
  {(\mathfrak b_{\rm J})_\ell}[\Xi^\circ]
  :=\Xi^\circ_{\ell m}\mathcal M^{mm'}B_{m'\gamma}{\mathfrak q_{\rm J}^\gamma}.
  \label{eq:joint-cross-vector-b}
\end{equation}
Here {\(\mathcal M\) is defined in Equation~\ref{eq:joint-deflated-precision}, and} \({\mathfrak b_{\rm J}}\) requires one forward action of \(B\) on \({\mathfrak q_{\rm J}}\). The next is a matrix, written as a function of an input reference covariance {and defined through its action on a coefficient vector \(h^\gamma\)},
\begin{equation}
  H_{\beta\gamma}[\Sigma^\circ]{h^\gamma}
  :=A_{i\beta}^*(\widetilde\Sigma^{-1})^{ij}\Sigma^\circ_{jj'}
    (\widetilde\Sigma^{-1})^{j'i'}{\bigl(}A_{i'\gamma}{h^\gamma\bigr)}.
  \label{eq:normal-matrix-of-covariance}
\end{equation}
{This action} requires a forward and an adjoint action of \(A\) by Equations~\ref{eq:static-forward-nufft-action} and \ref{eq:static-adjoint-nufft-action}; in this notation, \mbox{\(H=H[\widetilde\Sigma]\)}. The last is a matrix, written as a function of both input covariances {and likewise defined through its action},
\begin{equation}
  \begin{gathered}
  (H_{\rm J})_{\beta\gamma}[\Sigma^\circ,\Xi^\circ]{h^\gamma}
  :=H_{\beta\gamma}[\Sigma^\circ]{h^\gamma}\\
  +\sum\nolimits_{\bsc\in\mathcal B}B_{\ell\beta}^*(\bsc)\,\mathcal M^{\ell\ell'}(\bsc)\,
  \Xi^\circ_{\ell'm'}(\bsc)\,\mathcal M^{m'm}(\bsc)\,{\bigl[}B_{m\gamma}(\bsc){h^\gamma\bigr]}.
  \end{gathered}
  \label{eq:joint-normal-matrix-of-covariance}
\end{equation}
{This action} requires in addition a forward and an adjoint action of \(B\) for every science exposure \(\bsc\) by Equations~\ref{eq:science-render-nufft} and \ref{eq:science-adjoint-nufft-action}. Within the sum, the dependent indices \(\ell,\ell',m,m'\) belong to the science exposure \(\bsc\) used for the static-scene fit, not to the science exposure being differenced. In this notation, \mbox{\(H_{\rm J}=H_{\rm J}[\widetilde\Sigma,\widetilde\Xi]\)}, since \(\mathcal M\widetilde\Xi\mathcal M=\mathcal M\) by Equation~\ref{eq:joint-deflated-precision}.

For the reference-only construction, Equations~\ref{eq:practical-background-covariance} and \ref{eq:cd} give
\begin{equation}
  \begin{gathered}
  \mathcal C_{\ell m}v^m
  =B_{\ell\alpha}{Q_{\lambda,k}^{\alpha\beta}}H_{\beta\gamma}\mathfrak q^\gamma
  +\widetilde\Xi_{\ell m}v^m,\\
  (\Delta|_I)_{\ell m}v^m
  =B_{\ell\alpha}{Q_{\lambda,k}^{\alpha\beta}}H_{\beta\gamma}[\Sigma]\mathfrak q^\gamma
  +\Xi_{\ell m}v^m.
  \end{gathered}
  \label{eq:matrix-free-background-action}
\end{equation}
{Starting from} \(\mathfrak q\), {both require} a forward and an adjoint action of \(A\) by Equations~\ref{eq:static-forward-nufft-action} and \ref{eq:static-adjoint-nufft-action}, a solution-map application by Equation~\ref{eq:solution-map-action}, and a forward action of \(B\) by Equation~\ref{eq:science-render-nufft}.

For the joint construction, Equation~\ref{eq:joint-cd} adds the two science--scene cross terms, and gives
\begin{equation}
  \begin{aligned}
  (\mathcal C_{\rm J})_{\ell m}v^m
  &=B_{\ell\alpha}Q_{{\rm J},\lambda,k}^{\alpha\beta}
  \bigl((H_{\rm J})_{\beta\gamma}{\mathfrak q_{\rm J}^\gamma}
  -B_{m\beta}^*{\mathfrak c}^{m}[\widetilde\Xi]\bigr)\\
  &\quad-{(\mathfrak b_{\rm J})_\ell}[\widetilde\Xi]+\widetilde\Xi_{\ell m}v^m,\\
  (\Delta_{\rm J}|_I)_{\ell m}v^m
  &=B_{\ell\alpha}Q_{{\rm J},\lambda,k}^{\alpha\beta}
  \bigl((H_{\rm J})_{\beta\gamma}[\Sigma,\Xi]{\mathfrak q_{\rm J}^\gamma}
  -B_{m\beta}^*{\mathfrak c}^{m}[\Xi]\bigr)\\
  &\quad-{(\mathfrak b_{\rm J})_\ell}[\Xi]+\Xi_{\ell m}v^m.
  \end{aligned}
  \label{eq:joint-matrix-free-covariance-action}
\end{equation}
Both actions start from \({\mathfrak q_{\rm J}}\) and use the quantities of Equations~\ref{eq:joint-cross-vector-c}, \ref{eq:joint-cross-vector-b} and \ref{eq:joint-normal-matrix-of-covariance}, computed as described there, followed by a solution-map application by Equation~\ref{eq:solution-map-action} and a forward action of \(B\) by Equation~\ref{eq:science-render-nufft}. The two differ only in the input covariances.

\subsection{Local-Stationary Whitening}
\label{sec:local-whitening}

{In this subsection, we adopt an approximation to the action of the whitening transformation {for science exposure \(b\)}. For either construction, this transformation is the inverse square root of the scene-independent covariance of the native difference, as defined in Equations~\ref{eq:practical-background-whitening} and \ref{eq:joint-background-whitening} for the reference-only and joint constructions, respectively. Hence the covariance actions derived in Section~\ref{sec:computable-statistics} do not directly provide the required whitening action. {We write this covariance as \(\mathcal C_{\oslash}\), following the convention of this section.} {We assume that \(\mathcal C_{\oslash}\) has a finite correlation range and is locally stationary.} {A bullet accent indicates that the whitening approximation has been applied.}}

Let the positive integer \(\xi_{\rm c}\) denote the finite correlation range of \({\mathcal C_{\oslash}}\), measured in science pixels along each axis. The retained lag vectors form the square
\begin{equation}
  \mathcal{L}
  :=\{\bm\xi\in\mathbb Z^2:
      |\xi_x|\le\xi_{\rm c},\ |\xi_y|\le\xi_{\rm c}\}.
  \label{eq:retained-lags}
\end{equation}
To ensure that the image frame of the native difference can accommodate at least one complete lag square, we require at least \(2\xi_{\rm c}+1\) pixels along each axis.
The finite-range assumption makes covariance entries vanish outside this square:
\begin{equation}
  {(\mathcal C_{\oslash})_{\ell\ell'}}=0,
  \quad \bm\ell'-\bm\ell\notin\mathcal{L},
  \label{eq:lag-truncation}
\end{equation}
where \(\ell\) and \(\ell'\) label valid pixels of the native difference, with positions \(\bm\ell\) and \(\bm\ell'\) on the native science grid, respectively. For convenience, we represent each row of \({\mathcal C_{\oslash}}\) by a position-dependent covariance kernel \({\varrho_{\oslash,\stampindex{\bm\ell}}}\) on this lag square:
\begin{equation}
  {\varrho_{\oslash,\stampindex{\bm\ell}}}(\bm\xi)
  :={(\mathcal C_{\oslash})_{\ell\ell'}},
  \quad \bm\xi=\bm\ell'-\bm\ell\in\mathcal{L}.
  \label{eq:position-dependent-covariance-kernel}
\end{equation}
Note that \({\varrho_{\oslash,\stampindex{\bm\ell}}}\) may not be defined over the full lag square \(\mathcal L\) when no eligible pixel pair exists at some lags.

To apply the local-stationary approximation, we cover the native-difference frame with overlapping windows. With \(\xi_{\rm c}\) fixed, choose the nominal window side \(\mathsf w\) and stride \(\mathsf s\) as positive integers satisfying
\begin{equation}
  \mathsf w\ge2\xi_{\rm c}+1,
  \quad
  \mathsf s\le\mathsf w-2\xi_{\rm c}.
  \label{eq:window-parameters}
\end{equation}
From the frame corner with the smallest coordinates, place square windows at stride \(\mathsf s\) along each axis, stopping at the first window that covers the last frame pixel in that direction. Clipping to the frame gives rectangular footprints \(\mathsf W_n\) of size \(\mathsf h_n\times\mathsf w_n\). For each window \(\mathsf W_n\), we define the window-averaged stationary covariance kernel at lags with eligible pairs by
\begin{equation}
  \begin{gathered}
  {\varrho_{\oslash,n}}(\bm\xi)
  :=\frac{1}{|\mathsf Q_n(\bm\xi)|}
    \sum\nolimits_{\bm\ell\in\mathsf Q_n(\bm\xi)}
    {\varrho_{\oslash,\stampindex{\bm\ell}}}(\bm\xi),\\
  \mathsf Q_n(\bm\xi)
  :=\{\bm\ell\in\mathsf W_n:
       \bm\ell+\bm\xi=\bm\ell'\in\mathsf W_n\},
  \quad\bm\xi\in\mathcal{L}{,}
  \end{gathered}
  \label{eq:local-frozen-kernel}
\end{equation}
where both pixels of each eligible pair are valid and lie within \(\mathsf W_n\). Covariance symmetry makes \({\varrho_{\oslash,n}}\) even wherever defined. {Under the local-stationarity assumption within \(\mathsf W_n\), each value \({\varrho_{\oslash,\stampindex{\bm\ell}}}(\bm\xi)\) entering the average in Equation~\ref{eq:local-frozen-kernel} can be approximated by \({\varrho_{\oslash,n}}(\bm\xi)\).} For the Fourier computation below, we also use a padded square grid of side \(\mathsf p=\mathsf w+\xi_{\rm c}\).

For clarity, we first consider the simple case in which all frame pixels of the native difference are valid. For our whitening approximation, we construct a circular covariance matrix for each window \(n\) on the padded \(\mathsf p\times\mathsf p\) grid\footnote{Using a padded grid instead of the window itself reduces boundary errors introduced by circular convolution.}:
\begin{equation}
  \bigl({\BulletAccent{\mathcal C}_{\oslash,n}}\bigr)_{rr'}
  :={\varrho_{\oslash,n}}\!\left(\langle\bm r'-\bm r\rangle_{\mathsf p}\right),
  \label{eq:local-circular-covariance}
\end{equation}
where \(r,r'\) label pixels at local positions \(\bm r,\bm r'\) on the padded grid. The notation \(\langle\cdot\rangle_{\mathsf p}\) wraps each displacement component modulo \(\mathsf p\) into \([-\mathsf p/2,\mathsf p/2)\). In this all-valid case, the chosen window geometry makes \({\varrho_{\oslash,n}}\) fully defined on \(\mathcal L\). Here we extend \({\varrho_{\oslash,n}}\) by zero outside \(\mathcal L\) in Equation~\ref{eq:local-circular-covariance} to complete the definition of \({\BulletAccent{\mathcal C}_{\oslash,n}}\). Thus the action of \({\BulletAccent{\mathcal C}_{\oslash,n}}\) on a trial image defined on the padded grid is a circular convolution with the stationary covariance kernel \({\varrho_{\oslash,n}}\).

Although whitening requires the action of \({\mathcal C_{\oslash}^{-1/2}}\), we can connect it to repeated actions of \({\mathcal C_{\oslash}}\) through a polynomial approximation. Assume that \({\mathcal C_{\oslash}}\) and \({\BulletAccent{\mathcal C}_{\oslash,n}}\) have eigenvalues bounded below and above by two common positive constants. Truncating the Legendre expansion of \(f(x)=x^{-1/2}\) on this common spectral interval gives a polynomial approximation to the inverse square root of each eigenvalue. Through the spectral decomposition, this approximation carries over from the eigenvalues to the matrices themselves: the same polynomial evaluated at \({\mathcal C_{\oslash}}\) or \({\BulletAccent{\mathcal C}_{\oslash,n}}\) approximates the inverse square root of that matrix. Up to the polynomial approximation remainder, the inverse square root action of either covariance can thus be seen as a linear combination of repeated direct covariance actions, namely position-dependent convolutions for \({\mathcal C_{\oslash}}\) and circular convolutions for \({\BulletAccent{\mathcal C}_{\oslash,n}}\).

For a trial science-pixel vector \(v_\ell\), we define the window vector \(v_n\) by restricting \(v\) to \(\mathsf W_n\):
\begin{equation}
  (v_n)_w:=(\operatorname{Crop}_n)_w{}^\ell v_\ell ,
  \label{eq:local-window-restriction}
\end{equation}
where \(\operatorname{Crop}_n\) is the corresponding selection matrix and \(w\) labels pixels within the window. We approximate the whitening action on window \(\mathsf W_n\) by
\begin{equation}
  \begin{aligned}
  &(\operatorname{Crop}_n)_w{}^\ell
    ({\mathcal C_{\oslash}^{-1/2}})_\ell{}^m v_m\\
  &\quad\simeq(\operatorname{Trim}_n)_w{}^r
    \bigl[({\BulletAccent{\mathcal C}_{\oslash,n}})^{-1/2}\bigr]_r{}^{r'}
    \bigl[\operatorname{ZP}_{\mathsf p}(v_n)\bigr]_{r'} ,
  \end{aligned}
  \label{eq:local-whitening-comparison}
\end{equation}
where the linear map \(\operatorname{ZP}_{\mathsf p}\) places \(v_n\) in the leading corner of the padded grid with zeros elsewhere, and \(\operatorname{Trim}_n\), likewise written as a selection matrix, extracts the leading block of the filtered padded array to match the window shape. Note that different treatments of pixels outside the window can introduce discrepancies near the window edges in the convolved images, and repeated convolutions can carry these discrepancies inward. Equation~\ref{eq:local-whitening-comparison} therefore relies on local stationarity and neglects these propagated boundary effects, so the approximation is generally more accurate in the window interior. Since the covariance \({\BulletAccent{\mathcal C}_{\oslash,n}}\) can be diagonalized by the two-dimensional discrete Fourier transform (DFT) \citep[cf.][]{Strang1986,Chan1988}, we define the linear window transform \(\mathscr U_n\) to evaluate the right-hand side of Equation~\ref{eq:local-whitening-comparison} using fast Fourier transforms (FFTs):
\begin{equation}
  \begin{gathered}
  \mathscr U_n\!(v_n;{\varrho_{\oslash,n}})
  :=\operatorname{Trim}_n\!(
    \operatorname{DFT}^{-1}\![
    {\Lambda_{\oslash,n}^{-1/2}}\odot
    \operatorname{DFT}\!(\operatorname{ZP}_{\mathsf p}(v_n))
    ]),\\
  {\Lambda_{\oslash,n}}
  :=\operatorname{DFT}\Bigl(\operatorname{Roll}\bigl[
    \operatorname{ZP}_{\mathsf p}({\varrho_{\oslash,n}}),
    (-\xi_{\rm c},-\xi_{\rm c}){\bigr]\Bigr)},
  \end{gathered}
  \label{eq:ideal-local-whitener-action}
\end{equation}
where \({\varrho_{\oslash,n}}\) is held fixed, \(\odot\) denotes elementwise multiplication, and the reciprocal square root is taken elementwise. \(\operatorname{ZP}_{\mathsf p}\) places the centered kernel stamp \({\varrho_{\oslash,n}}\) in the leading corner of the padded grid with zeros elsewhere, and \(\operatorname{Roll}\) circularly shifts the padded array by \((-\xi_{\rm c},-\xi_{\rm c})\) to place zero lag at the origin. The forward DFT is unnormalized and its inverse includes \(\mathsf p^{-2}\).

To combine the window outputs across the image frame, we form a two-dimensional weighting profile as the product of two one-dimensional cosine-tapered profiles, one along each axis. Each is symmetric about the geometric center of the nominal window (before clipping to the frame) and sampled at the center of each pixel. With \(x\) measured from the nominal window center, we adopt
\begin{equation}
  h(x):=\cos^2\!\frac{\pi(|x|-\mathsf b/2)_+}{\mathsf w-\mathsf b},\,
  \mathsf b:=(2\mathsf s-\mathsf w)_+<\mathsf w,
  \label{eq:local-blend-profile}
\end{equation}
where \((\cdot)_+\) sets negative arguments to zero and \(\mathsf b\) is the width of the central plateau. Let \(\varpi_n\) be the weight stamp on \(\mathsf W_n\), sampled from the product of the profiles in Equation~\ref{eq:local-blend-profile} along the two axes. Blending the window outputs \(\mathscr U_n\!(v_n;{\varrho_{\oslash,n}})\) defines the linear full-frame transform \(\mathscr U\):
\begin{equation}
  \begin{gathered}
  \mathscr U(v;\{{\varrho_{\oslash,n}}\})
    :=\sum\nolimits_n\bar\varpi_n\odot
    \operatorname{Fill}_n\!\bigl(\mathscr U_n\!(v_n;{\varrho_{\oslash,n}})\bigr),\\
  \bar\varpi_n[p]
  :=\frac{\bigl[\operatorname{Fill}_n(\varpi_n)\bigr]_p}
           {\sum\nolimits_{n'}\bigl[\operatorname{Fill}_{n'}(\varpi_{n'})\bigr]_p},
  \end{gathered}
  \label{eq:ideal-local-whitener-blend}
\end{equation}
where \(\operatorname{Fill}_n\) places a window array onto the full image frame at \(\mathsf W_n\), with zeros elsewhere, and the weights \(\bar\varpi_n\) are normalized across windows. These weights favor window interiors over nominal edges in overlap regions, helping to reduce the impact of boundary errors. Through Equation~\ref{eq:ideal-local-whitener-blend}, \(\mathscr U\) approximates the action of \({\mathcal C_{\oslash}^{-1/2}}\) efficiently using the FFTs in Equation~\ref{eq:ideal-local-whitener-action} and pixelwise weighted sums.

\begingroup
We now turn to the general case, in which the image frame of the native difference may contain invalid pixels. To bridge this case to the all-valid flow, {we define the adopted whitening transformation \({\BulletAccent{\mathcal V}_{\oslash}}\) through the following approximation to the action of \({\mathcal C_{\oslash}^{-1/2}}\):}
\begin{equation}
  {(\BulletAccent{\mathcal V}_{\oslash})_p{}^\ell} v_\ell
  :=\Bigl[\operatorname{Gather}\!\bigl(
    \mathscr U\!\bigl(\operatorname{Scatter}(v);\{{\varrho_{\oslash,n}}\}\bigr)\bigr)\Bigr]_p,
  \label{eq:adopted-whitening-action}
\end{equation}
where, as before, \(v\) is a trial science-pixel vector containing all valid-pixel values, \(\mathscr U\) follows Equation~\ref{eq:ideal-local-whitener-blend} with the kernels \({\varrho_{\oslash,n}}\) from \({\mathcal C_{\oslash}}\) in Equation~\ref{eq:local-frozen-kernel}, \(\operatorname{Scatter}\) embeds \(v\) in the frame with zeros at invalid pixels, and \(\operatorname{Gather}\) extracts valid outputs in \(v\)'s ordering. Conceptually, the Scatter/Gather workaround in Equation~\ref{eq:adopted-whitening-action} adds an approximation to the all-valid flow in Equation~\ref{eq:ideal-local-whitener-blend}. The additional discrepancies from the target whitening action are expected to be concentrated near invalid pixels and weaker farther away.

The remaining step is to provide \({\varrho_{\oslash,n}}\). Since direct evaluation of the averages in Equation~\ref{eq:local-frozen-kernel} is computationally costly, we estimate each one using only a subset of the eligible pixel pairs. We average the selected entries at each lag and symmetrize:
\begin{equation}
  \begin{gathered}
  {\varrho_{\oslash,n}^{\sqm}}(\bm\xi)
  :=\tfrac12\bigl[{\varrho_{\oslash,n}^\diamond}(\bm\xi)
                 +{\varrho_{\oslash,n}^\diamond}(-\bm\xi)\bigr],\\
  {\varrho_{\oslash,n}^\diamond}(\bm\xi)
  :=\frac{1}{|\mathsf S_n(\bm\xi)|}
    \sum\nolimits_{\bm\ell\in\mathsf S_n(\bm\xi)}({\mathcal C_{\oslash}}\bm e_\ell)_{\ell'},
  \end{gathered}
  \label{eq:sampled-kernel}
\end{equation}
where \(\bm\xi\in\mathcal L\), \(\bm e_\ell\) is the unit vector at valid pixel \(\ell\), \(\ell'\) labels the valid partner at \(\bm\ell'=\bm\ell+\bm\xi\), and \(\mathsf S_n(\bm\xi)\) is a prescribed nonempty subset of \(\mathsf Q_n(\bm\xi)\), wherever pairs exist. The covariance action \({\mathcal C_{\oslash}}\bm e_\ell\), whose \(\ell'\) component equals \({(\mathcal C_{\oslash})_{\ell\ell'}}\) by symmetry, is evaluated as described in Section~\ref{sec:computable-statistics}. {We define the completed and corrected kernel by
\begin{equation}
  {\widehat\varrho_{\oslash,n}}
  :=\mathscr K_n\!\bigl(\{{\varrho_{\oslash,n'}^{\sqm}}\}\bigr),
  \label{eq:corrected-kernel}
\end{equation}
where \(\mathscr K_n\) fills any missing lags from another window's sampled kernel, preserving evenness, and then increases only the zero-lag value when needed to make the padded spectrum strictly positive, as required by Equation~\ref{eq:ideal-local-whitener-action}.} Substituting \({\widehat\varrho_{\oslash,n}}\) for \({\varrho_{\oslash,n}}\) in Equation~\ref{eq:adopted-whitening-action} completes the adopted whitening transformation \({\BulletAccent{\mathcal V}_{\oslash}}\). Section~\ref{sec:local-checks} assesses the resulting whitening accuracy.

\begingroup
Since Crop/Fill and Scatter/Gather are adjoint pairs and each window transform \(\mathscr U_n\) is self-adjoint, the adjoint action of \({\BulletAccent{\mathcal V}_{\oslash}}\) is given by
\begin{equation}
  \begin{gathered}
  {\bigl[}{(\BulletAccent{\mathcal V}_{\oslash})_p{}^\ell}{\bigr]}^*v^p
  =\Bigl[\operatorname{Gather}\Bigl(
    \sum\nolimits_n\operatorname{Fill}_n\!\bigl(\mathscr U_n\!(u_n;{\widehat\varrho_{\oslash,n}})\bigr)
    \Bigr)\Bigr]^\ell,\\
  u_n:=\operatorname{Crop}_n\!\bigl(
    \bar\varpi_n\odot\operatorname{Scatter}(v)\bigr),
  \end{gathered}
  \label{eq:adopted-whitening-adjoint}
\end{equation}
where \(\mathscr U_n\) is the window transform defined in Equation~\ref{eq:ideal-local-whitener-action}. This action requires one forward and one inverse FFT per window.
\par\endgroup

{Finally, applying the adopted whitening transformation to the native difference gives the delivered difference image:}
\begin{equation}
  {(\BulletAccent D_{\oslash})_p
  :=(\BulletAccent{\mathcal V}_{\oslash})_p{}^\ell(D_{\oslash}|_I)_\ell.}
  \label{eq:delivered-difference}
\end{equation}
{This uses the \(\BulletAccent{\mathcal V}_{\oslash}\) action defined in Equation~\ref{eq:adopted-whitening-action}.}
\par\endgroup

\begingroup
\subsection{Photometry}
\label{sec:computable-photometry}

We measure the transient flux in science exposure \(b\) from the delivered difference image using covariance-aware photometry. {For either construction, \(\Delta_{\oslash}|_I\) denotes the full physical covariance of the native difference.} After the {adopted {approximate} whitening transformation} of Section~\ref{sec:local-whitening}, the full physical covariance of the delivered difference image acts on a trial science-pixel vector \(v\) as
\begin{equation}
  {(\BulletAccent{\Delta}_{\oslash})_{pq}}v^q
  :={(\BulletAccent{\mathcal V}_{\oslash})_p{}^\ell}({\Delta_{\oslash}}|_I)_{\ell m}
    {\bigl[}{(\BulletAccent{\mathcal V}_{\oslash})_q{}^m}{\bigr]}^*v^q.
  \label{eq:delivered-physical-covariance}
\end{equation}
This action can be computed by applying the \({(\BulletAccent{\mathcal V}_{\oslash})^\dagger}\) action in Equation~\ref{eq:adopted-whitening-adjoint}, followed by the \({\Delta_{\oslash}}|_I\) action in Equation~\ref{eq:matrix-free-background-action} {or \ref{eq:joint-matrix-free-covariance-action}} and the \({\BulletAccent{\mathcal V}_{\oslash}}\) action in Equation~\ref{eq:adopted-whitening-action}. Under the {adopted approximate whitening} transformation {\(\BulletAccent{\mathcal V}_{\oslash}\)}, the {transformed} adopted template triplet {is}
\begin{equation}
  {(\BulletAccent{\etau}_{\oslash})_{pc}}:={(\BulletAccent{\mathcal V}_{\oslash})_p{}^\ell} T_{\ell c},
  \label{eq:transformed-triplet}
\end{equation}
which is Equation~\ref{eq:transformed-transient-template} with \(V={\BulletAccent{\mathcal V}_{\oslash}}\).

{For either construction, we approximate \(Z\) or \(Z_{\rm J}\)} {of} Equation{s}~{\ref{eq:flux-weight}} {and~\ref{eq:joint-flux-weight}} {for the delivered difference image, denoting the result by \(\BulletAccent{Z}_{\oslash}\)}. {For each template column} \(c\in\{1,2,3\}\), {we perform an independent approximate solve}:
\begin{equation}
  \begin{gathered}
  \left[
  (\BulletAccent{\Delta}_{\oslash})_{pq}(\BulletAccent{Z}_{\oslash})^q{}_c
  -(\BulletAccent{\etau}_{\oslash})_{pc}
  \right]_{p\in\mathsf S_b}\simeq0,
  \\
  \left[(\BulletAccent{Z}_{\oslash})^p{}_c\right]_{p\notin\mathsf S_b}=0,
  \end{gathered}
  \label{eq:photometric-columns}
\end{equation}
where {\(\mathsf S_b\) is the set of} valid pixels within a prescribed radius of the adopted transient position. {For computational efficiency, we restrict the unknown coefficients to {\(\mathsf S_b\)} and perform} a few {CG} iterations {starting from zero.} {At each CG iteration, we keep the trial vector at the full size and zero its entries outside \(\mathsf S_b\) before and after the \(\BulletAccent{\Delta}_{\oslash}\) action; the right-hand-side vector is the \(c\)-th column of \(\BulletAccent{\etau}_{\oslash}\) with the same entries set to zero.} We then construct the covariance-aware weight as in Equations~\ref{eq:flux-weight} and~\ref{eq:joint-flux-weight},
\begin{equation}
  \begin{gathered}
  {\BulletAccent{\omega}_{\oslash}^p}
  :={(\BulletAccent{Z}_{\oslash})^p{}_c}\bigl({\BulletAccent{\Imat}_{\oslash,b}^{-1}}\bigr)^{c1},\\
  ({\BulletAccent{\Imat}_{\oslash,b}})_{cc'}
  :=\bigl[{(\BulletAccent{\etau}_{\oslash})_{pc}}\bigr]^*{(\BulletAccent{Z}_{\oslash})^p{}_{c'}},
  \end{gathered}
  \label{eq:local-weight}
\end{equation}
where \({\BulletAccent{\Imat}_{\oslash,b}}\) is the {template} calibration matrix. {In our implementation, we check that this matrix is nonsingular, as is typically the case in practice.} {The resulting weight satisfies the {weight} calibration condition,}
\begin{equation}
  (\BulletAccent{\omega}_{\oslash}^p)^*(\BulletAccent{\etau}_{\oslash})_{pc}=\delta_{1c}{,}
  \label{eq:adopted-weight-calibration}
\end{equation}
{giving} unit response to the adopted template image and zero response to the two single-axis dipole images. {The resulting} flux estimate is
\begin{equation}
  {\widehat F_{\oslash,b}}:=\Re\bigl[({\BulletAccent{\omega}_{\oslash}^p})^*{(\BulletAccent{D}_{\oslash})_p}\bigr].
  \label{eq:computable-flux}
\end{equation}
We omit the bullet on \({\widehat F_{\oslash,b}}\).

With the adopted transformation and photometric weight {held fixed} under the first-order template model of Section~\ref{sec:template-position}, {Equation~\ref{eq:flux-bias} or \ref{eq:joint-flux-bias}} gives the conditional mean
\begin{equation}
  \begin{gathered}
  \mathbb E[{\widehat F_{\oslash,b}}\mid f,{\{F_{\bsc}\}}]
  =F_b+{\BulletAccent{\mathscr B}_{\oslash,b}}(f),\\
  {\BulletAccent{\mathscr B}_{\oslash,b}}(f)
  :=\Re\!\left[({\BulletAccent{\omega}_{\oslash}^p})^*{(\BulletAccent{\mu}_{\oslash})_p}(f)\right].
  \end{gathered}
  \label{eq:computable-flux-bias}
\end{equation}%
Here \({\BulletAccent{\mu}_{\oslash}}(f)\) is the difference-image bias of Equation~\ref{eq:difference-conditional-mean} {or \ref{eq:joint-difference-mean}} with \(V={\BulletAccent{\mathcal V}_{\oslash}}\). To compute \({\BulletAccent{\mu}_{\oslash}}(f)\) for a given static scene \(f\), we evaluate the conditional-mean reconstruction error of Equation~\ref{eq:gls-mean-error} {or \ref{eq:joint-scene-error}} using the \({H_{\oslash}}\) action in Equation~\ref{eq:static-matrix-free-action} followed by the \({Q_{\oslash,\lambda,k}}\) action in Equation~\ref{eq:solution-map-action}. Following Equation~\ref{eq:gls-residual-operator} {or \ref{eq:joint-residual-operator}}, we then obtain \({\BulletAccent{\mu}_{\oslash}}(f)\) by applying the \(B\) action in Equation~\ref{eq:science-render-nufft} {to the negative of this error}, followed by the \({\BulletAccent{\mathcal V}_{\oslash}}\) action in Equation~\ref{eq:adopted-whitening-action}. The conditional variance follows {the first equality of} {Equation~\ref{eq:flux-variance} or \ref{eq:joint-flux-variance}}:
\begin{equation}
  \operatorname{Var}({\widehat F_{\oslash,b}}\mid f,{\{F_{\bsc}\}})
  =({\BulletAccent{\omega}_{\oslash}^p})^*{(\BulletAccent{\Delta}_{\oslash})_{pq}}{\BulletAccent{\omega}_{\oslash}^q}.
  \label{eq:computable-flux-variance}
\end{equation}%
It can be evaluated using the \({\BulletAccent{\Delta}_{\oslash}}\) action in Equation~\ref{eq:delivered-physical-covariance} on \({\BulletAccent{\omega}_{\oslash}}\). Analogously to Equations~\ref{eq:transient-snr} and~\ref{eq:joint-transient-snr}, the estimator's S/N is
\begin{equation}
  {\BulletAccent{\snr}_{\oslash,b}}
  :=\frac{F_b}{\left[\operatorname{Var}({\widehat F_{\oslash,b}}\mid f,{\{F_{\bsc}\}})\right]^{1/2}},
  \label{eq:computable-snr}
\end{equation}%
and dividing it by the science-only limit of Equation~\ref{eq:ideal-reference-snr} under \(V={\BulletAccent{\mathcal V}_{\oslash}}\) gives the S/N retention factor, as in Equations~\ref{eq:snr-retention} and~\ref{eq:joint-snr-retention}. Thus, if the difference-image bias vanishes, the calibrated flux estimate remains unbiased despite the approximate photometric weights. In practice, the approximations used to construct the covariance-aware weight may slightly reduce the S/N relative to the optimum. 

\par\endgroup

\subsection{Complementary Monte Carlo Noise Propagation}
\label{sec:monte-carlo}

{The physical covariance of the delivered difference image is accessible through the action in Equation~\ref{eq:delivered-physical-covariance}: applying it to the unit vector at a given pixel yields that pixel's covariance with every difference pixel. However, repeated covariance actions can be computationally costly. For example, obtaining the variance map of the delivered difference image by this route requires one action per valid pixel across the image. Constructing the full covariance matrix of a selected region likewise requires one action per selected pixel, so the number of actions can still be substantial. With the responses, regularized reconstruction map, and adopted whitening transformation held fixed, our implementation includes optional Monte Carlo noise propagation, which can provide a more economical approach to estimating the physical covariance of the delivered difference image.}

We draw independent zero-mean reference and science noise images according to the physical covariances of Equation~\ref{eq:physical-noise-covariances}, and propagate each realization along the same linear route applied to the observed data, to obtain a realized difference image {for science exposure \(b\)}. {In the joint construction, each science-noise realization is used in both the static-scene fit and the corresponding difference. From the resulting ensemble, we can estimate the difference-image variance map and the covariance matrix of a selected region.\footnote{The Monte Carlo approach can follow the linear route one step further to transient-flux estimates by applying photometric weights held fixed across realizations. It can also be extended across multiple epochs, allowing, for example, estimation of the covariance of a transient light curve.}}

\section{Quality Control}
\label{sec:quality-control}

{We assess the adopted procedure through checks of overfitting and whitening accuracy.} {We retain the shared construction label \(\oslash\) introduced in Section~\ref{sec:computation}.}

\subsection{Probing Overfitting in the Joint Construction}
\label{sec:overfitting-certificate}

In the joint construction, the science exposure being differenced also helps determine the static-scene fit. When overfitting happens, rendering that fit back into the same exposure can reproduce the exposure's own random noise and subtract it away. In that case, the native difference may show flattened noise, due to noise absorption by the static-scene fit. We diagnose this effect by comparing the input science noise with the noise the fit renders back into the same exposure, before the science transformation is applied, using Monte Carlo noise propagation.

Consider the science exposure \(b\) being differenced, with diagonal noise covariance \(\Xi\). We repeat the Monte Carlo procedure of Section~\ref{sec:monte-carlo}, but draw only the noise for that exposure, while setting the noise realization of every other exposure to zero, so that the effect stands out. Each realization, indexed by \(s\), yields two images for the science exposure \(b\): the input noise image \(\eta_{\ell s}\) at pixel \(\ell\), and the rendered back image \(\theta_{\ell s}\). Over \(N_{\rm MC}\) realizations these build two stacks, and we compare them to probe the noise absorption in the static-scene fit.

We quantify the agreement of the two stacks with the leverage score
\begin{equation}
  \mathscr{L}_b
  :=\frac{1}{N_{\rm MC}}\sum_{s=1}^{N_{\rm MC}}
    \frac{1}{N_b}\sum_{\ell=1}^{N_b}
    \frac{\eta_{\ell s}\,\theta_{\ell s}}{\Xi_{\ell\ell}},
  \label{eq:mc-leverage}
\end{equation}
in which the product is normalized by the expected pixel variance \citep{Girard1989,Hutchinson1990}. If the rendered image reproduces the input noise exactly, i.e., in the limiting case of complete overfitting, the score is unity in expectation over noise realizations. When noise absorption is weak, the score instead tends toward zero.

\begingroup
\subsection{Assessing Whitening Accuracy}
\label{sec:local-checks}

We assess the adopted whitening transformation of Section~\ref{sec:local-whitening} by comparing the scene-independent covariance component of the {delivered} difference image with the expected identity matrix. {For either construction,} we examine the covariance residual matrix
\begin{equation}
  {(\mathscr E_{\oslash})_{pq}}:={(\BulletAccent{\mathcal V}_{\oslash})_p{}^\ell}{(\mathcal C_{\oslash})_{\ell m}}
    {\bigl[}{(\BulletAccent{\mathcal V}_{\oslash})_q{}^m}{\bigr]}^*-\delta_{pq}.
  \label{eq:wc-whitening-error}
\end{equation}
The residual tends to zero as \({\BulletAccent{\mathcal V}_{\oslash}}\) approaches \({\mathcal C_{\oslash}^{-1/2}}\), and vanishes when they coincide. For a fixed pixel \(q\) of the {delivered} difference image, its covariances with all difference pixels can be obtained by applying \({(\BulletAccent{\mathcal V}_{\oslash})^\dagger}\) to the unit vector at \(q\) using Equation~\ref{eq:adopted-whitening-adjoint}, followed by the \({\mathcal C_{\oslash}}\) action in Equation~\ref{eq:matrix-free-background-action} {or \ref{eq:joint-matrix-free-covariance-action}} and the \({\BulletAccent{\mathcal V}_{\oslash}}\) action in Equation~\ref{eq:adopted-whitening-action}. Subtracting that unit vector gives the residuals for the fixed pixel \(q\) in Equation~\ref{eq:wc-whitening-error}. For computational efficiency, we select a subset of pixels \(q\) across the image frame. Note that this comparison concerns only scene-independent noise.
\par\endgroup

\Needspace{6\baselineskip}
\section{Validation with Simulated Roman Observations}
\label{sec:roman}

\begin{figure*}[t]
\centering
\includegraphics[width=\textwidth]{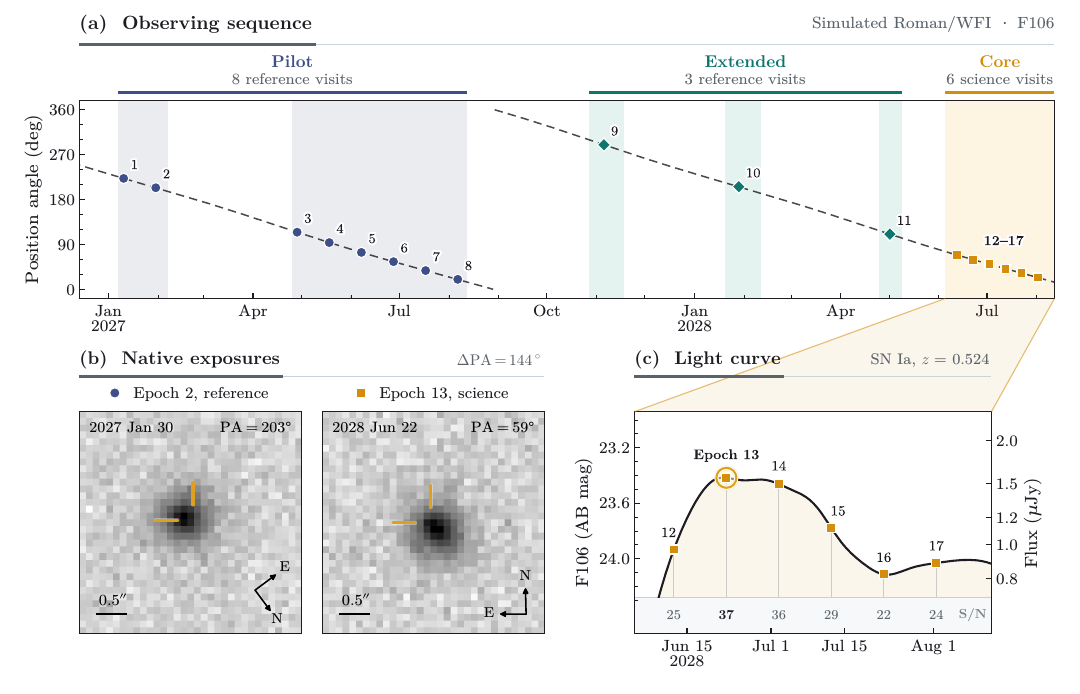}
\caption{Simulated Roman F106 observing sequence and injected Type Ia supernova. (a) Dates and V3 position angles, measured east of north, for the 17 visits: 11 transient-free reference visits across the pilot and extended phases, and six core science visits spaced by 10 days. Shaded bands mark the observing windows, and the dashed curve shows the nominal roll angle. (b) Native-pixel cutouts of reference epoch 2 and target science epoch 13, with gold ticks marking the supernova site. (c) Injected light curve across the core window, with target epoch 13 highlighted by a circle; numbers along the bottom give the ideal single-exposure S/N at each science visit for a known supernova position.}
\label{fig:roman-schedule}
\end{figure*}

In this section, we quantify the photometric bias of UNDULA using controlled simulations that provide both true injected transient fluxes and noise-free exposure twins. Rather than running a survey-scale simulation, we consider a Roman WFI F106 sequence following the observing strategy of the High-Latitude Time-Domain Survey \citep{ROTAC2025,Kessler2025,RDoxHLTDS}. Into this field, we inject a Type~Ia supernova close to the core of a compact host galaxy. In the undersampled regime, such a configuration is particularly challenging for conventional differencing based on resampling and convolution. Using this example, we compare the reference-only and joint constructions against a PSF-matched drizzle baseline, and examine how regularization trades photometric bias against S/N.

\subsection{Roman Survey Simulation}
\label{sec:roman-sim}

We simulate 17 WFI08 F106 visits of \(294\,\mathrm{s}\) in Euclid Deep Field South with a \texttt{GalSim}-based pipeline \citep{Rowe2015} that follows the Open\-Universe2024 prescriptions \citep{OpenUniverse2024}. Each visit renders a \(768\times768\) native-pixel cutout, spanning \(83''\times83''\) on the sky, around the target at its scheduled V3 roll angle and shifted position on WFI08. Within this region, the static scene is drawn from the Open\-Universe2024 catalog and contains 608 galaxies and seven field stars. Each galaxy combines bulge, disk, and star-forming knot components with weak-lensing shear. We inject a SALT3-NIR Type~Ia supernova \citep{Pierel2022} at redshift \(0.524\), offset by \(0\farcs156\) (\(1.4\) native pixels) from the center of a compact host galaxy with \(m_{\rm AB}=21.50\) in F106 and half-light radius \(0\farcs143\). Figure~\ref{fig:roman-schedule} shows the visit schedule, roll-angle variations, native cutouts, and injected light curve, and Table~\ref{tab:roman-config} summarizes the effects included and omitted in the simulation.

Each local cutout is rendered through a fourth-order TAN--SIP WCS fitted to the WFI08 SIAF field distortion from \texttt{pysiaf} \citep{Sahlmann2019}. Optical PSFs from \texttt{STPSF} \citep{Perrin2014,PerrinSTPSF2025} are tabulated on a \(15\times15\) WFI08 grid, convolved with the Open\-Universe2024 charge-diffusion kernel, and bilinearly interpolated in detector coordinates. Sky background levels vary across visits following \texttt{galsim.roman}, and twelve cosmic-ray pixels are masked per exposure. Each noisy exposure includes Poisson shot noise from the sky and astronomical sources together with read noise. Here, the sky and read-noise terms form the scene-independent noise component, source Poisson noise gives the scene-dependent component, and their sum defines the full physical variance. Across all 17 visits, one noisy exposure realization and its noise-free twin per visit form the illustrative dataset used throughout this section.

\subsection{Difference Imaging and Photometry}
\label{sec:roman-example}

We evaluate difference imaging and photometry at science epoch 13 near maximum light, where the injected supernova has a flux of \(1.56\,\mu\mathrm{Jy}\) (\(m_{\rm AB}=23.42\)), in two reference-coverage cases. The multiple-reference case uses all eight pilot visits (epochs 1--8), representing the typical scenario in which a transient is inactive during the pilot phase. Thus, all eight visits serve as transient-free references, and we apply the UNDULA reference-only construction. The single-reference case retains only reference epoch 2, rotated by \(144^\circ\) in V3 position angle relative to science epoch 13, emulating situations in which transient-free references are scarce, such as early-survey observations or long-lived, high-redshift transients whose signal contaminates most available visits. Restricting the reference set to a single exposure also serves as a stress test of whether low-bias differencing remains achievable under such severe reference limitations; here we apply both the reference-only construction and the joint construction, which constrains the static scene using that reference together with all six core science visits (epochs 12--17). In both cases, we compare UNDULA against a PSF-matched drizzle baseline, constructed by drizzling the reference exposures onto the native science grid with unit pixel fraction and inverse-variance weights \citep{FruchterHook2002} and convolving the science exposure with a spatially invariant \(21\times21\) matching kernel fitted with \texttt{HOTPANTS} \citep{AlardLupton1998,Becker2015} using supplied noise maps, a constant background term, and default kernel and stamp settings. Across all runs, transient fluxes are measured with the covariance-aware linear photometry of Section~\ref{sec:flux-statistics} (Appendix~\ref{app:optimal-photometry}), using the adopted template triplet of Section~\ref{sec:template-position}. Both the scene fit in the UNDULA joint construction and this photometry require an adopted transient position: for the reference-only construction and the baseline, the position is fitted on each noisy difference image with \texttt{Photutils} \citep{Bradley2026} using the corresponding effective PSF, whereas the joint construction adopts the position fitted on its reference-only counterpart. Table~\ref{tab:undula-config} summarizes the UNDULA configuration.

\begin{figure*}[tp]
\centering
\includegraphics[width=\textwidth]{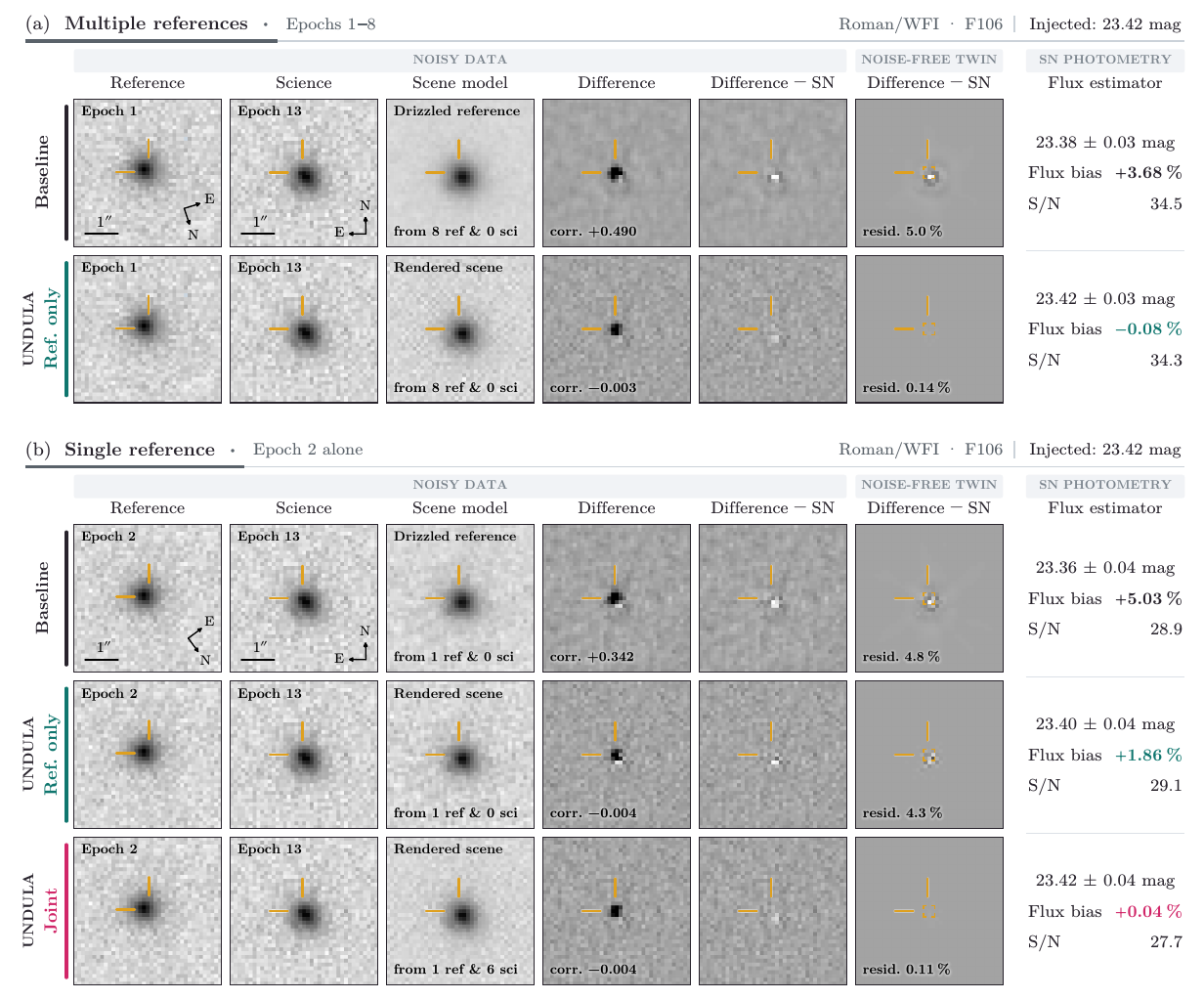}
\caption{Difference-imaging comparison for the simulated Roman supernova at science epoch 13. (a) Multiple-reference case using pilot epochs 1--8: the PSF-matched drizzle baseline and the UNDULA reference-only construction. (b) Single-reference case using epoch 2 alone: the baseline, the reference-only construction, and the joint construction, which additionally incorporates the six science visits. For UNDULA, ``Difference'' shows the delivered whitened difference image (Equation~\ref{eq:delivered-difference}). In that column, ``corr.'' gives the empirical Pearson correlation between horizontally adjacent background pixels across the full noisy frame; evaluating the whitened background covariance via Equation~\ref{eq:wc-whitening-error} predicts \(-0.001\), \(-0.002\), and \(+0.002\) for the three UNDULA rows. The two ``Difference \(-\) SN'' columns subtract the true injected supernova from ``Difference'' and its noise-free twin, after passing the supernova's noise-free native image through each row's whitening operator or matching kernel. In the noise-free stamp, gold corner marks enclose the \(3\times3\) pixels around the supernova peak. The label ``resid.'' gives their mean absolute residual relative to the transformed supernova peak for UNDULA and to the native supernova peak for the baselines. Rather than quoting the noisy measurement from this particular realization, the ``Flux estimator'' column characterizes each row's linear estimator with its fitted position and any baseline kernel held fixed: the expected AB magnitude and \(1\sigma\) uncertainty (Equations~\ref{eq:computable-flux-bias} and~\ref{eq:computable-flux-variance}; Section~\ref{sec:roman-example}), the fractional flux bias, and the S/N (Equation~\ref{eq:computable-snr}).}
\label{fig:roman-difference}
\end{figure*}

Figure~\ref{fig:roman-difference} compares the resulting difference images, host-subtraction residuals, and photometric performance across both cases. Rather than quoting noisy single-realization measurements from these images, its rightmost column characterizes the statistical properties of each row's flux estimator itself. In our setup, only two ingredients depend on the noisy realization: the fitted transient position and, for the baseline, the \texttt{HOTPANTS} matching kernel. Once both are held fixed from the noisy data, the entire mapping from the input exposures to the flux estimate reduces to a fixed linear operator. Propagating the full physical variance of the input exposures analytically through this operator yields its exact \(1\sigma\) uncertainty and S/N (Equations~\ref{eq:computable-flux-variance} and~\ref{eq:computable-snr}), while applying the same operator to the noise-free exposure twins gives its end-to-end expected flux and fractional bias. Because the simulated supernova is rendered with its exact shifted PSF rather than the first-order expansion of Equation~\ref{eq:S-extended}, this twin evaluation captures both the static-scene bias of Equation~\ref{eq:computable-flux-bias} and the higher-order position-offset terms neglected in Section~\ref{sec:template-position}. Throughout this test, we adopt an absolute fractional flux bias of \(0.1\%\) as our practical target tolerance. In the multiple-reference case, the baseline remains biased at \(+3.68\%\), whereas the UNDULA reference-only construction reaches \(-0.08\%\) bias, within the \(0.1\%\) tolerance, at nearly identical S/N (\(34.3\) versus \(34.5\), retaining \(95\%\) of the science-only limit; Equations~\ref{eq:ideal-reference-snr} and~\ref{eq:snr-retention}). Under the severe reference scarcity of the single-reference case, the baseline exhibits a large bias (\(+5.03\%\)), and the UNDULA reference-only construction also exceeds this tolerance (\(+1.86\%\) bias) at a similar S/N (\(29.1\) versus \(28.9\)). Switching to the UNDULA joint construction, which fits the static scene using that single reference together with all six science visits, reduces the bias to \(+0.04\%\), well within the \(0.1\%\) tolerance, accompanied by a modest \({\sim}5\%\) reduction in S/N relative to the biased single-reference runs (\(27.7\), or \(76\%\) of the science-only limit; Equation~\ref{eq:joint-snr-retention}). Across all three UNDULA rows, our local-stationary whitening (Section~\ref{sec:local-whitening}) brings the adjacent-pixel background correlation in the delivered difference image close to zero (\(-0.003\), \(-0.004\), and \(-0.004\), consistent with Equation~\ref{eq:wc-whitening-error}), whereas kernel convolution in the baselines leaves strong correlations of \(+0.490\) and \(+0.342\). Finally, in the joint construction, the target exposure has a leverage score of \(0.332\) from 16 Monte Carlo draws (Section~\ref{sec:overfitting-certificate}; Equation~\ref{eq:mc-leverage}), well below unity and showing no sign of significant overfitting.

\begingroup
\setlength{\belowdeluxetableskip}{-22pt}
\renewcommand{\actheadfirst}[2]{\multicolumn{#1}{c}{\rule[-3.5pt]{0pt}{12pt}\textit{#2}}\\ \hline\noalign{\vskip 2pt}}
\renewcommand{\acthead}[2]{\noalign{\vskip 2pt}\hline\multicolumn{#1}{c}{\rule[-3.5pt]{0pt}{12pt}\textit{#2}}\\ \hline\noalign{\vskip 2pt}}
\begin{deluxetable}{p{\dimexpr\columnwidth-4\tabcolsep-35.2pt\relax}c}[!t]
\tablewidth{0pt}
\tablecaption{Effects in the Roman simulation.\label{tab:roman-config}}
\tablehead{\multicolumn{1}{l}{\vrule depth 6pt height 12pt width 0pt\relax Effect} & \colhead{Included}}
\startdata
\actheadfirst{2}{Exposure geometry}
Visit-to-visit roll-angle and pointing shifts & \yes\\
Nonlinear SIAF field distortion & \yes\\
Astrometric registration errors & \no\\
\acthead{2}{Point-spread function}
Spatially varying optical PSF & \yes\\
Chromatic PSF for transient & \yes\\
Chromatic PSF for static sources & \no\\
PSF modeling errors & \no\\
\acthead{2}{Detector effects}
Charge diffusion & \yes\\
Cosmic-ray pixel masks & \yes\\
Interpixel capacitance & \no\\
Nonlinearity & \no\\[1.5pt]
\enddata
\tablecomments{All static sources share a 5700\,K blackbody PSF, whereas the transient PSF evolves across SALT3-NIR spectral phases. Omitting astrometric registration and PSF modeling errors means that difference imaging uses the true exposure WCS and PSF models.}
\end{deluxetable}
\endgroup

It is instructive to connect the results in Figure~\ref{fig:roman-difference} to the existence conditions established in Sections~\ref{sec:operator} and~\ref{sec:joint-differencing}. In the multiple-reference case, the eight pilot visits provide sufficient dither and roll-angle diversity to break the aliasing degeneracies of individual undersampled exposures and constrain the relevant sky modes to which the target science exposure at epoch~13 responds, effectively satisfying the existence condition \(\Null(A)\subseteq\Null(B)\) of Equation~\ref{eq:null-inclusion}\footnote{Here \(A\) and \(B\) are the linear response matrices mapping the shared-plane sky modes to the native pixels of the reference set---epochs~1--8 in the multiple-reference case or epoch~2 alone in the single-reference case---and of the target science exposure at epoch~13, respectively (Section~\ref{sec:finite-scene}), so their null spaces \(\Null(A)\) and \(\Null(B)\) consist of the sky modes invisible to those respective exposures. Similarly, \(H_{\rm J}\) is the normal matrix of the joint static-scene fit across reference epoch~2 and the six science visits at epochs~12--17 (Section~\ref{sec:joint-fit}; Equation~\ref{eq:joint-normal-equation}), and its null space \(\Null(H_{\rm J})\), a subset of \(\Null(A)\), consists of the sky modes that the joint fit cannot probe.} for this configuration and allowing the UNDULA reference-only construction to keep the flux bias within \(0.1\%\). In the single-reference case, by contrast, one undersampled reference exposure leaves sky modes in \(\Null(A)\) that remain visible to the rotated target science exposure, violating \(\Null(A)\subseteq\Null(B)\) and preventing the reference-only construction from removing the host-galaxy bias. Switching to the joint construction incorporates all six science visits into the static-scene fit, shrinking the unconstrained subspace from \(\Null(A)\) to \(\Null(H_{\rm J})\) via Equation~\ref{eq:joint-mean-nullspace} so that the joint existence condition \(\Null(H_{\rm J})\subseteq\Null(B)\) of Equation~\ref{eq:joint-exact-cancellation-condition} is effectively met and the flux bias is brought back within \(0.1\%\).

This framework also explains why, in this configuration, switching from the reference-only construction to the joint construction trades a modest loss in S/N for host-bias suppression. Consider a sky mode in \(\Null(A)\), missed by reference epoch~2, to which the target science exposure responds. Under the reference-only construction, that mode's fitted amplitude is set to zero as in Section~\ref{sec:ridge}: no noise is injected along it to degrade the photometric S/N, but any host-galaxy light projecting onto that mode goes unsubtracted and leaks directly into the flux bias. When the six science visits are incorporated in the joint construction, such modes become constrained, removing that unsubtracted host signal; because those constraints come from noisy exposures, however, estimating them injects variance along directions that previously carried none. Importantly, this S/N penalty is specific to underconstrained references: when the reference set already constrains the sky modes seen by the target exposure, no such mode starts from an artificial zero-variance state, and adding science exposures in the joint fit instead refines existing noisy mode estimates, so it need not incur a comparable S/N loss. Even under single-reference scarcity, accepting a modest reduction in statistical S/N to remove percent-level host-subtraction bias is a favorable trade-off for systematics-limited applications such as Type~Ia supernova cosmology.

\begingroup
\setlength{\belowdeluxetableskip}{-22pt}
\renewcommand{\arraystretch}{1.10}
\renewcommand{\actheadfirst}[2]{\multicolumn{#1}{c}{\rule[-3.5pt]{0pt}{12pt}\textit{#2}}\\ \hline\noalign{\vskip 2pt}}
\renewcommand{\acthead}[2]{\noalign{\vskip 2pt}\hline\multicolumn{#1}{c}{\rule[-3.5pt]{0pt}{12pt}\textit{#2}}\\ \hline\noalign{\vskip 2pt}}
\begin{deluxetable}{p{120pt}cc}[!t]
\setlength{\tabcolsep}{3.2pt}
\tablewidth{0pt}
\tablecaption{UNDULA configuration for Roman and JWST.\label{tab:undula-config}}
\tablehead{
  \multicolumn{1}{l}{\vrule depth 6pt height 12pt width 0pt\relax Parameter} &
  \colhead{Value} &
  \colhead{Eq.}
}
\startdata
\actheadfirst{3}{Shared-plane Fourier basis}
Shared-plane unit & $0\farcs108$ / $0\farcs0307$ & \ref{eq:detector-to-shared}\\
Tile side $L$ & $512$ units & \ref{eq:modelist}\\
Cutoff $\nu_c$ ($\mathrm{cyc\,unit^{-1}}$) & $1.40$ / $1.25$ & \ref{eq:modelist}\\
\acthead{3}{Computable response \& scene fit}
SVD rank $r_{W,a},\,r_{W,b}$ & $5$ & \ref{eq:static-transfer-compression}, \ref{eq:science-transfer-compression}\\
SVD tile grid & $17\times17$ & \ref{eq:static-transfer-compression}, \ref{eq:science-transfer-compression}\\
Refinement rounds $k$ & $1$ & \ref{eq:static-refinement-workflow}\\
Relative ridge $\lambda_{\rm rel}$, multi-ref. & $0.004$ & \ref{eq:generic-ridged-normal-matrix}\\
Relative ridge $\lambda_{\rm rel}$, single-ref. & $0.0063$ & \ref{eq:generic-ridged-normal-matrix}\\
\acthead{3}{Local whitening \& photometry}
Correlation range $\xi_{\rm c}$ & $24\;\mathrm{px}$ & \ref{eq:retained-lags}\\
Window side $\mathsf w$ & $128\;\mathrm{px}$ & \ref{eq:window-parameters}\\
Window stride $\mathsf s$ & $80\;\mathrm{px}$ & \ref{eq:window-parameters}\\
Weight CG steps & $3$ & \ref{eq:photometric-columns}\\[1.5pt]
\enddata
\tablecomments{Entries without a slash apply to both applications, whereas slashed entries list the Roman F106 and JWST F090W values in order. With $L=512$, the adopted cutoffs $\nu_c$ retain $M=1{,}612{,}193$ Fourier modes for Roman and $M=1{,}286{,}729$ for JWST. Each tile $\mathcal T_L$ is oriented north up, and the relative ridge parameter $\lambda_{\rm rel}:=\lambda/[M^{-1}\operatorname{tr}(H_{\oslash})]$ normalizes the ridge parameter $\lambda$ by the mean diagonal of $H_{\oslash}$.}
\end{deluxetable}
\endgroup

\subsection{Regularization}
\label{sec:roman-tradeoff}

When an unbiased difference image exists in the unregularized limit, regularization serves to suppress the noise amplified from weakly constrained sky modes that are both probed by the static-scene fit and visible to the target science exposure, as detailed in Sections~\ref{sec:ridge} and~\ref{sec:joint-differencing} and Appendix~\ref{app:difference-level-tradeoff}. Because excessive shrinkage also begins to damp well-constrained modes, choosing the relative ridge parameter \(\lambda_{\rm rel}\) of Table~\ref{tab:undula-config} involves a trade-off: suppressing noise to raise the photometric S/N as much as possible while keeping the induced transient flux bias within the target tolerance.

\begin{figure*}[tp]
\centering
\includegraphics[width=\textwidth]{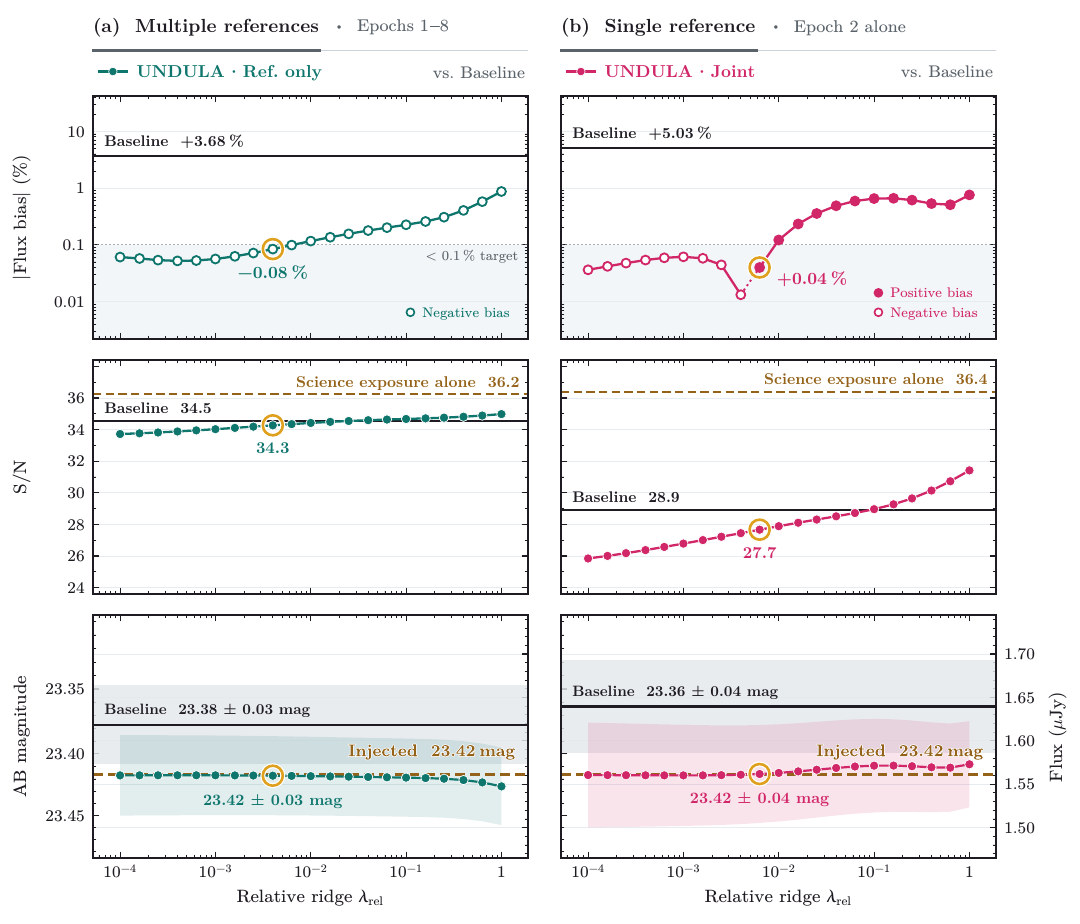}
\caption{Regularization trade-off for the simulated Roman supernova at science epoch 13. Each column compares an UNDULA construction against the baseline across relative ridges \(\lambda_{\rm rel}\): (a) the reference-only construction using pilot epochs 1--8, and (b) the joint construction using reference epoch 2 and the six science visits. Gold circles mark the adopted ridges, \(\lambda_{\rm rel}=0.004\) for the reference-only construction and \(\lambda_{\rm rel}=0.0063\) for the joint construction. Each horizontal baseline is independent of \(\lambda_{\rm rel}\) and repeats its values from Figure~\ref{fig:roman-difference}. At each \(\lambda_{\rm rel}\), the reference-only construction refits the supernova position on its own noisy difference image, whereas the joint construction uses the position fitted on the epoch-2 reference-only difference at the same \(\lambda_{\rm rel}\). Each point on a curve is then evaluated with that fitted position held fixed. \emph{Top:} absolute fractional flux bias, where dotted segments mark sign changes and the shaded region marks biases below \(0.1\%\). \emph{Middle:} photometric S/N (Equation~\ref{eq:computable-snr}), where the dashed line marks the ideal limit with noise from the science exposure alone (Equation~\ref{eq:ideal-reference-snr}). \emph{Bottom:} expected flux and \(1\sigma\) uncertainty (Equations~\ref{eq:computable-flux-bias} and~\ref{eq:computable-flux-variance}; Section~\ref{sec:roman-example}) relative to the dashed injected level.}
\label{fig:roman-tradeoff}
\end{figure*}

Figure~\ref{fig:roman-tradeoff} shows this trade-off across \(10^{-4}\le\lambda_{\rm rel}\le1\) for the UNDULA reference-only construction in the multiple-reference case and the UNDULA joint construction in the single-reference case. At each \(\lambda_{\rm rel}\), the determination of the transient position and the analytic evaluation of the flux estimator follow the same procedure as in Section~\ref{sec:roman-example}, whereas the baselines do not depend on \(\lambda_{\rm rel}\) and repeat their values from Figure~\ref{fig:roman-difference} as horizontal lines. As \(\lambda_{\rm rel}\) increases, stronger damping of weakly constrained modes raises the photometric S/N from \(33.7\) to \(35.0\) in the multiple-reference case and from \(25.8\) to \(31.4\) in the single-reference case, matching and eventually exceeding the baseline S/N while maintaining a smaller flux bias across the entire range tested. To meet our \(0.1\%\) bias tolerance---which in this example both constructions satisfy across nearly two orders of magnitude from \(\lambda_{\rm rel}=10^{-4}\) to \(0.0063\), without fine-tuning---we adopt \(\lambda_{\rm rel}=0.004\) in the multiple-reference case and \(\lambda_{\rm rel}=0.0063\) in the single-reference case, giving the relative ridge settings listed in Table~\ref{tab:undula-config}.

\section{Application to JADES JWST/NIRCam Observations}
\label{sec:jwst}

To complement the controlled Roman simulations, we consider real observations from JADES program~1180 in GOODS-South \citep{Eisenstein2023} taken in the JWST/NIRCam F090W band, where the PSF is severely undersampled \citep{Nardiello2022}, with an empirical FWHM of $0\farcs033$, or $1.07$ native pixels \citep{JDoxNIRCamPSF}. Rather than quantifying photometric bias, which would require dedicated JWST simulations, here we illustrate native-pixel difference imaging and photometry with UNDULA in practice. As examples from this field, we apply the reference-only and joint constructions to two known transients from \citet{DeCoursey2025}, and also check static-scene subtraction on several transient-free compact sources.

\subsection{Observations and Data Reduction}
\label{sec:jwst-reduction}

\begin{figure*}[tp]
\centering
\includegraphics[width=0.85\textwidth]{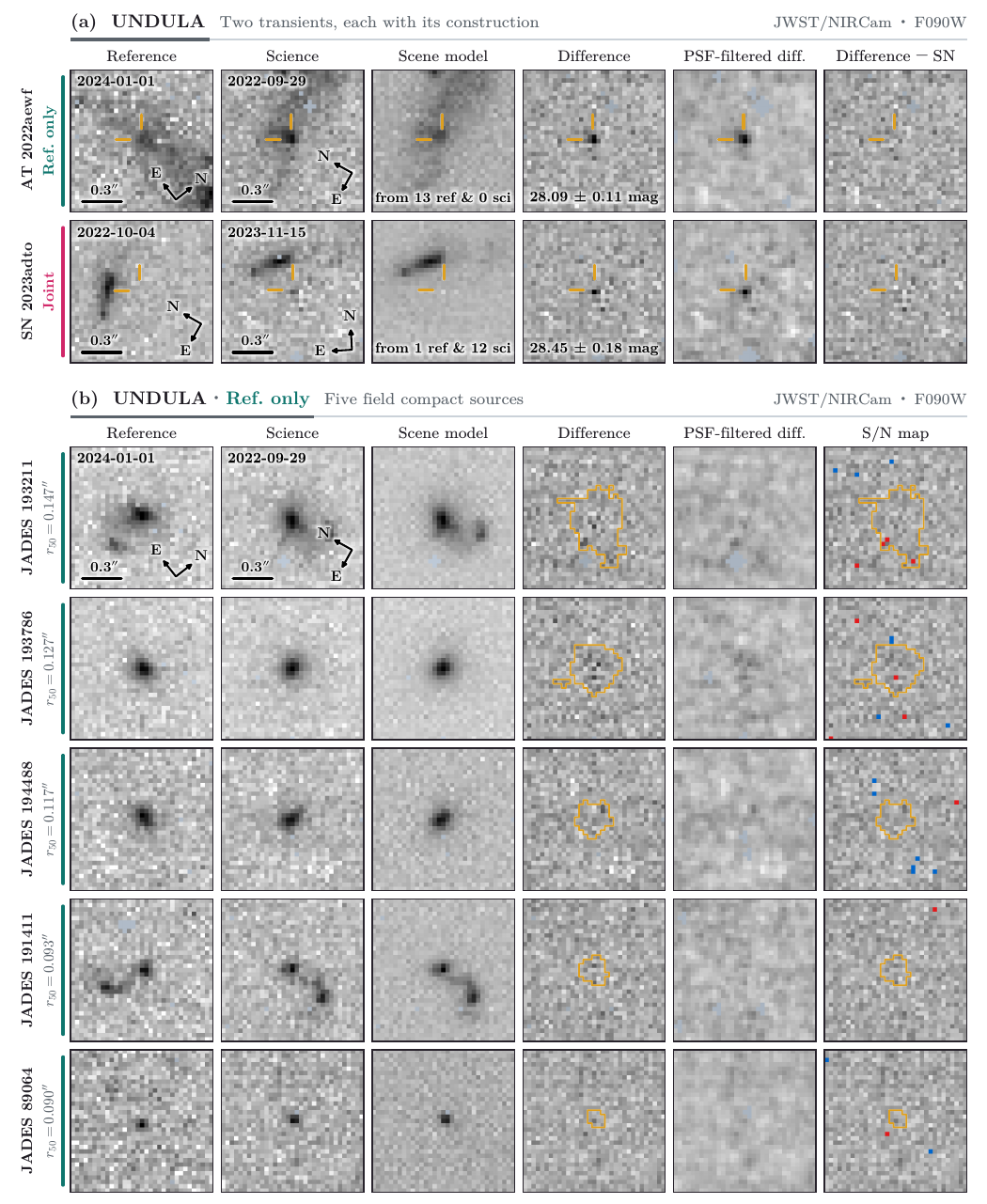}
\caption{Application of UNDULA to native JWST/NIRCam F090W exposures from JADES. (a) Two transients: AT~2022aewf reduced with the reference-only construction using 13 references, and SN~2023adto reduced with the joint construction using one reference and 12 science exposures. ``Difference'' reports the measured AB magnitude and \(1\sigma\) uncertainty (Equations~\ref{eq:computable-flux} and~\ref{eq:computable-flux-variance}), and ``Difference \(-\) SN'' subtracts the adopted transient template scaled by the measured flux after whitening. Gold ticks mark the adopted transient positions. (b) Five transient-free compact field sources in the AT~2022aewf exposure set, reduced with the reference-only construction and ordered by decreasing catalog half-light radius \(r_{50}\). ``S/N map'' divides the delivered difference by the square root of its Monte Carlo physical variance map (Section~\ref{sec:monte-carlo}), highlighting pixels beyond \(-3\sigma\) or \(+3\sigma\) in blue or red. Gold contours outline the source footprints. In both panels, ``PSF-filtered diff.'' correlates the delivered difference with the whitened local effective PSF to highlight point-source detections, and tinted pixels indicate locations affected by masking.}
\label{fig:jwst-difference}
\end{figure*}

JADES program~1180 imaged GOODS-South in 2022~September--October and revisited the field across three epochs between 2023~September and 2024~January, spanning $114^\circ$ in V3 position angle with individual F090W exposure times of $945$--$1374\,\mathrm{s}$. Mirroring Section~\ref{sec:roman}, to demonstrate the UNDULA reference-only construction, we select AT~2022aewf, using one 2022~September science exposure together with 13 transient-free reference exposures from the three 2023--2024 epochs, and examine five transient-free compact sources in the same exposure set. To demonstrate the UNDULA joint construction when only a single reference is available, we select SN~2023adto, combining a single pre-explosion reference exposure from 2022~October with 12 science exposures across the three 2023--2024 epochs and evaluating a 2023~November target exposure.

We process raw uncalibrated F090W exposures with the \texttt{jwst} calibration pipeline version~1.20.2 under CRDS context \texttt{jwst\_1477.pmap} \citep{Bushouse2023} to obtain calibrated Level~2 native exposures in units of $\mathrm{MJy\,sr^{-1}}$. During calibration, we apply $1/f$ noise removal following \citet{Bagley2023}, scattered-light wisp subtraction using STScI NIRCam templates \citep{Sunnquist2025} on affected detectors, and per-exposure sky subtraction. The exposure WCS is calibrated by aligning sources detected with \texttt{Source Extractor} \citep{Bertin1996} to compact reference sources in the JADES catalog \citep{Rieke2023JADES,Eisenstein2025DR2}.

Following Section~\ref{sec:roman-sim}, effective PSFs are tabulated on a $15\times15$ detector grid with \texttt{STPSF} \citep{Perrin2014,PerrinSTPSF2025} and bilinearly interpolated in detector coordinates. To weight the broadband F090W PSF, we adopt the default $5700\,\mathrm{K}$ blackbody spectrum for the static scene and AT~2022aewf, whereas for SN~2023adto at $z=1.62$ we account for color evolution across its three science epochs using approximate observed-frame blackbody temperatures of $4125$, $2300$, and $2250\,\mathrm{K}$ based on the multiband photometry of \citet{DeCoursey2025}. Diagonal native pixel variances are constructed from the Level~2 noise extensions: \texttt{VAR\_RNOISE} plus the background levels of \texttt{VAR\_POISSON} and \texttt{VAR\_FLAT} gives the scene-independent variance, whereas the squared \texttt{ERR} array, floored at the scene-independent variance, gives the full physical variance including source shot noise.

\subsection{Difference Imaging and Photometry}
\label{sec:jwst-results}

With the calibrated native exposure sets assembled in Section~\ref{sec:jwst-reduction}, we apply the UNDULA reference-only construction to AT~2022aewf and the five transient-free compact sources using their 13 references, and apply the UNDULA joint construction to SN~2023adto using its single retained pre-explosion reference together with its 12 science exposures. All UNDULA settings follow Table~\ref{tab:undula-config}, and transient fluxes are measured on the target science exposures with the covariance-aware linear photometry of Section~\ref{sec:roman-example}. Both this photometry and the joint scene fit require a predefined transient position to construct the adopted template triplet. For each transient, we drizzle the references onto each eligible native exposure in its brightest F090W epoch reported by \citet{DeCoursey2025}, subtract them directly, fit the position once per exposure with \texttt{Photutils} using the local effective PSF, and hold the highest-S/N sky coordinate fixed.

Figure~\ref{fig:jwst-difference} shows the resulting subtractions for the two transients on their target native exposures. For both targets, the rendered static scene removes the underlying host galaxy cleanly, leaving each transient clearly visible in the PSF-filtered difference image and showing no coherent residual once the whitened transient template scaled by the measured flux is subtracted. The UNDULA reference-only construction measures AT~2022aewf at $28.09\pm0.11\,\mathrm{mag}$ with $\mathrm{S/N}=10.0$, retaining $95\%$ of the science-only limit. In the single-reference case, the UNDULA joint construction measures SN~2023adto at $28.45\pm0.18\,\mathrm{mag}$ with $\mathrm{S/N}=5.9$, retaining $84\%$ of the science-only limit, and yields a leverage score of $0.144$ from 16 Monte Carlo draws, showing no sign of significant overfitting. As a consistency check, directly subtracting the drizzled references from each native target exposure and applying the same three-template photometry yields $28.08\pm0.11\,\mathrm{mag}$ ($\mathrm{S/N}=10.3$) for AT~2022aewf and $28.52\pm0.19\,\mathrm{mag}$ ($\mathrm{S/N}=5.7$) for SN~2023adto, in close agreement with UNDULA.

Figure~\ref{fig:jwst-difference} also tests static-scene subtraction on five transient-free JADES sources, comprising four compact galaxies and one point-source candidate with F090W half-light radii of $0\farcs09$--$0\farcs15$ \citep{Eisenstein2025DR2}. Dividing each delivered difference image by the square root of its physical variance map estimated from 256 Monte Carlo draws as in Section~\ref{sec:monte-carlo} gives the S/N maps on the right: no stamp contains a pixel beyond $5\sigma$, and residuals within the source footprints are limited to at most a few pixels near the $3\sigma$ level, consistent with background noise. Across blank sky in the two target science exposures, the delivered differences retain small horizontal adjacent-pixel correlations of $+0.08$ and $+0.06$, inherited from native NIRCam background correlations of $+0.10$ and $+0.08$ omitted by our diagonal noise model.

\section{Discussion}
\label{sec:discussion}

\subsection{Computational Cost and Practical Usage}
\label{sec:runtime}

\begin{figure*}[!t]
\centering
\includegraphics[width=\textwidth]{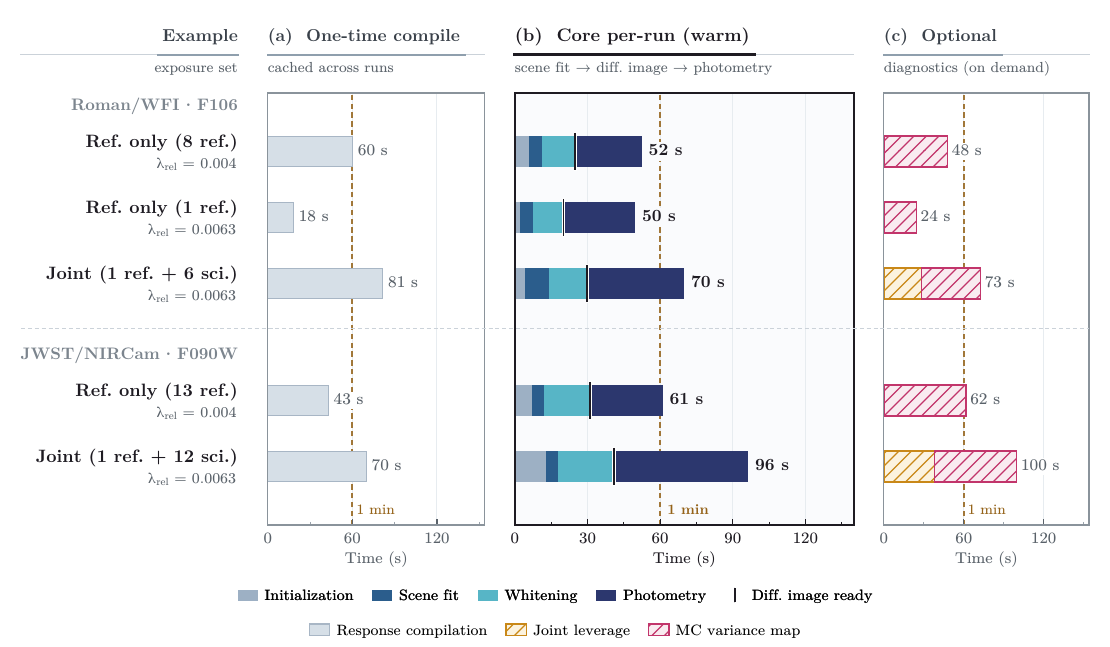}
\caption{Runtime of UNDULA for the five examples used in this work, benchmarked on a single NVIDIA A100 GPU with \(512\times512\) tiles. (a) One-time overhead for compiling the exposure responses (Section~\ref{sec:workform}). (b) Core per-run runtime: ``Initialization'' loads the cached responses, followed by scene fitting, whitening, and photometry. Black ticks mark when the delivered difference image is ready. (c) Optional Monte Carlo diagnostics: the joint-fit leverage score with 16 draws (Section~\ref{sec:overfitting-certificate}) and the delivered-difference variance map with 24 draws (Section~\ref{sec:monte-carlo}).}
\label{fig:runtime}
\end{figure*}

Real space-based observations involve arbitrary pointings and roll angles, field distortion, and spatially and temporally varying ePSFs across native exposures. UNDULA handles all of these effects directly, but doing so also significantly increases the computational complexity. Fortunately, our matrix-free formulation in Section~\ref{sec:computation} still achieves computational efficiency across the entire differencing and photometry workflow. With the calibrated native exposures and effective pixel responses given, we benchmark the three simulated Roman F106 runs from Section~\ref{sec:roman} and the two JWST F090W transient runs from Section~\ref{sec:jwst} one at a time in double precision on a single 40\,GB NVIDIA A100 GPU, using the $512\times512$ tiles and settings of Table~\ref{tab:undula-config}.

Figure~\ref{fig:runtime} separates the runtime into a one-time response compilation, the per-run core execution, and optional Monte Carlo diagnostics. Compiling the compressed shared-plane responses takes $18$--$81\,\mathrm{s}$; these compiled responses can be saved in advance and reused directly across runs on the same tile. With cached responses, the core run completes in $50$--$96\,\mathrm{s}$: the static-scene solve itself is rapid and the delivered difference image is ready in $20$--$41\,\mathrm{s}$, whereas local whitening and covariance-aware photometry represent the main computational bottleneck. UNDULA applies this whitening by default to provide uncorrelated background noise for transient detection and standalone external use, while also saving the unwhitened native difference. Because invertible whitening leaves the theoretical photometric information unchanged (Section~\ref{sec:practical-v}), users requiring only flux measurements can set \(V=I\) to skip local whitening and run photometry directly on the native difference at lower cost. Once obtained, the fitted static scene can also be rendered directly onto different science exposures without refitting. When requested, the optional Monte Carlo diagnostics add $24$--$100\,\mathrm{s}$. While UNDULA is primarily designed for GPU execution, a CPU backend is also available.

Compared with GPU-accelerated resampling-based differencing codes such as \texttt{SFFT} \citep{Hu2022}, the current UNDULA implementation carries a higher computational cost that can limit its throughput for time-critical blind survey-wide transient searches. The primary value of our framework lies in high-precision photometry, where the two constructions serve complementary roles. Requiring no prior position, the reference-only construction provides clean host subtraction near compact galaxy cores, reducing false positives and improving transient localization otherwise prone to host-subtraction residuals. Once a transient position is available, the joint construction incorporates the science exposures into the static-scene fit to maximize photometric accuracy and is particularly valuable when transient-free references are limited. For wide-field surveys requiring rapid turnaround under limited computing resources, one practical workflow is to use a fast conventional differencing code for initial wide-area candidate discovery. UNDULA can then be applied locally around high-priority or strongly host-contaminated candidates: the reference-only construction provides low-artifact subtraction and accurate localization, followed by covariance-aware photometry with the reference-only or joint construction.

Beyond difference imaging, the rendered static scene in the reference-only construction is itself a linear coadd of undersampled native exposures without pixel resampling. For standalone coaddition, the static scene fitted across exposures can simply be rendered onto a prescribed output grid with a target ePSF supported within the retained Fourier band. When this target response satisfies the null-space zero-bias condition of Section~\ref{sec:operator} (Equation~\ref{eq:null-inclusion}), the rendered coadd is unbiased in the unregularized limit and remains bias-controlled under regularization.

\subsection{Limitations and Outlook}
\label{sec:limitations}

While \textsc{UNDULA} provides a native-pixel framework for bias-controlled difference imaging, several practical assumptions and framework-level simplifications remain to be addressed:
\begin{enumerate}
\item \emph{Photometric calibration and bandpass.} Modeling all calibrated exposures through a single exposure-independent band-weighted static scene (Section~\ref{sec:reference-pixel}) assumes a common system bandpass shape across detectors, together with ideal flat-fielding and photometric calibration to remove pixel-to-pixel and array-to-array sensitivity variations. The impact of departures from these idealized calibrations is not examined in this work.

\item \emph{Astrometry, ePSFs, and pixel noise.} Our formulation takes exposure WCS solutions and ePSF models as exact, without accounting for astrometric or PSF modeling mismatches, detector nonlinearity, or noise correlations from interpixel capacitance. In particular, constructing these band-weighted ePSFs requires specifying static-scene and transient spectra (Section~\ref{sec:reference-pixel}), so uncertainties in either spectrum enter directly as ePSF errors. In an illustrative check on our Roman F106 multiple-reference example (Section~\ref{sec:roman-example}), perturbing the assumed $5700\,\mathrm{K}$ static-scene blackbody spectrum by $\pm1000\,\mathrm{K}$ shifts the reference-only flux bias by about $0.01\%$, while varying the supernova rest-frame phase around maximum light by $\pm2\,\mathrm{days}$ changes it by less than $0.08\%$ (about $0.06\%$ on average). Moreover, although our mathematical framework is general enough to accommodate correlated pixel noise, the current \textsc{UNDULA} implementation restricts input noise models to diagonal pixel variances.

\item \emph{Scene-blindness and chromatic PSFs.} The scene-blind property of our framework relies on modeling the static scene with a preassigned fiducial spectrum. In broadband observations, however, chromatic PSFs come into play: because different scenes vary in color, each pixel's response kernel cannot be determined in advance without knowing the sky, an effect that the present framework does not yet handle.

\item \emph{Single-exposure scope.} For simplicity, this work focuses on difference imaging and photometry for a single science exposure at a time, given an externally supplied transient position. Time-domain surveys ultimately require optimal measurements across an entire light curve: jointly determining the transient position and combining multiple exposures within each epoch and across epochs on native pixels, with careful treatment of cross-exposure and cross-epoch covariances.
\end{enumerate}

In a companion paper, we will extend our framework to optimal multi-epoch light-curve measurements for high-precision science cases such as supernova cosmology, while testing and adapting the method on real data and more realistic simulations.

\section{Summary}
\label{sec:summary}

In this work, we develop a scene-blind linear framework to enable bias-controlled difference imaging and photometry for undersampled space-based observations directly on native detector pixels, without image resampling. Representing the latent static sky in a finite Fourier basis on a shared plane, the framework linearly fits the static scene and renders it onto each native science exposure for subtraction. We summarize the main features of this framework as follows:
\begin{enumerate}
\item \emph{General observing geometry and varying ePSFs.} Operating directly on native exposures, the formulation accommodates arbitrary pointings and roll angles, nonlinear field distortion, pixel masks, and spatially and temporally varying ePSFs within a unified linear forward model.

\item \emph{Reference-only and joint constructions.} Depending on whether exposures containing transient signal enter the static-scene fit, the framework provides two constructions. The reference-only construction fits the static scene solely from transient-free references without requiring a predefined transient position, whereas the joint construction incorporates science exposures by profiling out the transient signal around an adopted sky position on each visit.

\item \emph{Tolerance to transient-position uncertainty.} Augmenting the point-source template at the adopted sky position with its two first-order spatial derivatives forms a template triplet that absorbs small centering offsets, protecting both the joint static-scene fit and subsequent photometry against leading-order localization errors.

\item \emph{Explicit zero-bias conditions and regularization.} Exact null-space conditions specify when every admissible static scene cancels in the unregularized limit, clarifying how dither and roll diversity across exposures eliminates aliasing bias. In practice, ridge regularization with iterative refinement suppresses noise amplification from weakly constrained sky modes while keeping well-observed modes close to this zero-bias limit.

\item \emph{Whitened difference images.} Scene-independent whitening removes background pixel correlations without losing photometric information, and is approximated in practice by sliding-window local-stationary whitening to produce the delivered difference image.

\item \emph{Covariance-aware linear photometry.} Generalizing optimal PSF photometry to correlated difference images, the framework propagates the full physical pixel covariance through the differencing operator to construct a minimum-variance linear flux estimator calibrated on the template triplet, together with analytic flux uncertainties.

\item \emph{Efficient matrix-free implementation.} Combining truncated-SVD compression of spatially varying pixel responses with nonuniform fast Fourier transforms and conjugate-gradient solves, our software package \textsc{UNDULA} casts all scene-fitting, whitening, photometric, and Monte Carlo diagnostic operators into matrix-free form, avoiding dense normal or pixel-covariance matrices. For the $512\times512$ tiles benchmarked in this work, cached runs complete on a single NVIDIA A100 GPU in $50$--$96\,\mathrm{s}$, with delivered difference images ready in $20$--$41\,\mathrm{s}$.
\end{enumerate}

We demonstrate \textsc{UNDULA} on both controlled simulations and real space-based observations. In simulated Roman WFI observations in the severely undersampled F106 band, using a challenging configuration with a Type~Ia supernova near the core of a compact host galaxy, the reference-only construction with eight pilot references achieves $-0.08\%$ flux bias while retaining $95\%$ of the science-only S/N limit, compared with $+3.68\%$ bias for a PSF-matched drizzle baseline. Under single-reference scarcity, the joint construction across six science visits achieves $+0.04\%$ bias and retains $76\%$ of the science-only S/N limit, compared with $+5.03\%$ bias for the baseline. Applied to real, severely undersampled JADES JWST/NIRCam F090W exposures, both constructions cleanly subtract the host galaxies of AT~2022aewf and SN~2023adto as well as five compact field sources on individual native exposures, retaining $95\%$ and $84\%$ of the science-only S/N limit with no sign of joint-fit overfitting. Together, these results demonstrate that our native-pixel linear framework provides a practical approach to bias-controlled difference imaging and transient photometry for undersampled space-based observations, supporting precision time-domain applications such as supernova cosmology with Roman and JWST.

\begin{acknowledgments}
We thank Michael Troxel, David Rubin, and Antonella Palmese for useful discussions. This work is supported by NASA under award No.~80NSSC24M0023 (``A Roman PIT to Support Cosmological Measurements with Type~Ia Supernovae'') as part of the NASA Roman Supernova Project Infrastructure Team. L.H. also acknowledges partial support from NASA through grant JWST-AR-05965 from the Space Telescope Science Institute (STScI). The JWST observations used in this work were obtained from the Mikulski Archive for Space Telescopes (MAST) at STScI. This research used computing resources at the National Energy Research Scientific Computing Center (NERSC).
\end{acknowledgments}

\software{\textsc{UNDULA} (this paper), \texttt{NumPy} \citep{numpy2020}, \texttt{SciPy} \citep{Virtanen2020}, \texttt{Astropy} \citep{Astropy2013,Astropy2018,Astropy2022}, \texttt{FINUFFT} \citep{Barnett2019}, \texttt{cuFINUFFT} \citep{Shih2021}, \texttt{CuPy} \citep{Okuta2017}, \texttt{GalSim} \citep{Rowe2015}, \texttt{STPSF} \citep{Perrin2014,PerrinSTPSF2025}, \texttt{JWST Calibration Pipeline} \citep{Bushouse2023}, \texttt{drizzle} \citep{FruchterHook2002}, \texttt{HOTPANTS} \citep{Becker2015}, \texttt{Photutils} \citep{Bradley2026}, \texttt{Source Extractor} \citep{Bertin1996}, \texttt{sncosmo} \citep{Barbary2016}, \texttt{pysiaf} \citep{Sahlmann2019}, \texttt{Matplotlib} \citep{matplotlib2007}.}

\makeatletter\@booleantrue\raggedcolumn@sw\makeatother
\onecolumngrid
\appendix
\makeatletter\@addtoreset{equation}{section}\makeatother
\vspace{-1em}
\twocolumngrid

\section{An Illustration of Regularization Effects in Difference Imaging}
\label{app:difference-level-tradeoff}

{We illustrate how the regularization of Section~\ref{sec:ridge} affects the difference image in a particular case of the reference-only construction. Specifically, take \(V=I\) and a diagonal scene-independent science covariance \(\widetilde\Xi\), so that the science pixels have uncorrelated noise components with possibly unequal variances. For science exposure \(b\), we define its noise-weighted sensitivity to the unit-amplitude sky mode \(\bm e_r\) by}
\begin{equation}
  \begin{gathered}
  {\varsigma_r:=(B_{\ell\alpha}\bm e_r^\alpha)^*
  (\widetilde\Xi^{-1})^{\ell m}B_{m\beta}\bm e_r^\beta=}
  \sum_\ell\varsigma_r[\ell],\\
  \varsigma_r[\ell]:=\frac{|B_{\ell\alpha}\bm e_r^{\alpha}|^2}{\widetilde\Xi_{\ell\ell}}.
  \end{gathered}
  \label{eq:regularized-science-sensitivity}
\end{equation}
{This is the science counterpart of the reference sensitivity in Equation~\ref{eq:regularized-eigenmodes}, written as a sum of pixel contributions using the diagonal form of \(\widetilde\Xi\).

For the regularized choice, the scene-independent variance at difference pixel \(\ell\) is}
\begin{equation}
  \operatorname{Var}_{\widetilde\Sigma,\widetilde\Xi}(D_{\lambda,k,\ell})
  =\widetilde\Xi_{\ell\ell}
  +\sum_{r:\,s_r>0}\frac{\phi_{\lambda,k,r}^2}{s_r}\,
  \bigl|B_{\ell\alpha}\bm e_r^{\alpha}\bigr|^2 .
  \label{eq:regularized-pixel-variance}
\end{equation}
{The first term is the science pixel's own variance, while the second is the variance contribution from the matched reference. {For a mode with \(s_r>0\), its matched-reference variance contribution relative to the science variance at pixel \(\ell\) defines the noise-amplification ratio}}
\begin{equation}
  \psi_{\lambda,k,r\ell}
  :=\frac{(\phi_{\lambda,k,r}^2/s_r)\,|B_{\ell\alpha}\bm e_r^{\alpha}|^2}{\widetilde\Xi_{\ell\ell}}
  =\phi_{\lambda,k,r}^2\,\frac{\varsigma_r[\ell]}{s_r}.
  \label{eq:regularized-noise-amplification}
\end{equation}
{For the Moore--Penrose choice, propagating the first line of Equation~\ref{eq:regularized-mode-statistics} in the same way gives}
{\begin{equation}
  \operatorname{Var}_{\widetilde\Sigma,\widetilde\Xi}(D_{+,\ell})
  =\widetilde\Xi_{\ell\ell}
  +\sum_{r:\,s_r>0}\frac{1}{s_r}\,
  \bigl|B_{\ell\alpha}\bm e_r^{\alpha}\bigr|^2 .
  \label{eq:mp-pixel-variance}
\end{equation}}%
{Likewise, for a mode with \(s_r>0\), the corresponding noise-amplification ratio is}
{\begin{equation}
  \psi_{+,r\ell}
  :=\frac{|B_{\ell\alpha}\bm e_r^{\alpha}|^2/s_r}{\widetilde\Xi_{\ell\ell}}
  =\frac{\varsigma_r[\ell]}{s_r}.
  \label{eq:mp-noise-amplification}
\end{equation}}%
{Therefore, introducing regularization reduces this variance ratio by a factor of \(\phi_{\lambda,k,r}^2\).

Regularization can be particularly useful when a sky mode has appreciable science sensitivity at the chosen pixel but is weakly constrained by the references. Such modes can have a high noise-amplification ratio in Equation~\ref{eq:mp-noise-amplification}. For a fixed, small \(k\), Equation~\ref{eq:regularized-shrinkage-factor} makes \(\phi_{\lambda,k,r}^2\) small when \(s_r\ll\lambda\), so regularization can sharply reduce this ratio through Equation~\ref{eq:regularized-noise-amplification}, as expected.}

\section{Covariance-Aware Linear Photometry}
\label{app:optimal-photometry}
\begingroup
{We consider a general input image with a specified mean model and covariance. We seek to estimate the source flux through a linear weighted sum of its pixels, with optimality defined by the variance of the estimate. Let \(D\) denote this image {as a vector of} \(N\) {pixel values, with} \(K\) adopted signal templates. Its basic configuration is}
\begin{equation}
  D,\mu\in\mathbb R^N,\;
  \etau\in\mathbb R^{N\times K},\;
  \amp\in\mathbb R^K,\;
  \Delta\in\mathbb R^{N\times N},
  \label{eq:om-inputs}
\end{equation}%
{such that the noisy input image \(D\) satisfies}
\begin{equation}
  \mathbb E[D_p]=\etau_{pc}\amp^c+\mu_p,
  \quad \operatorname{Cov}(D_p,D_q)=\Delta_{pq},
  \label{eq:om-model}
\end{equation}%
{where \(\etau\) is the matrix of adopted signal templates, \(\amp\) is the vector of their amplitudes, \(\mu\) is the additive bias vector in the image mean, and \(\Delta\) is the physical covariance matrix of the image. The indices \(p,q\) label the \(N\) pixels, and \(c\) labels the \(K\) template columns. We take the first component of the amplitude vector to be the flux to be estimated,}
\begin{equation}
  F:=\amp^1.
  \label{eq:om-target-flux}
\end{equation}%
{The remaining coefficients are nuisance amplitudes. The measurement uses the observed realization of \(D\) and treats \(\etau\) and \(\Delta\) as known. The amplitudes \(\amp\) and residual mean \(\mu\) are deterministic in the conditional calculation, but need not be known to construct the photometric weight.} {We assume that \(\Delta\) is positive semidefinite and that, for each template column \(c\), the system}
{\begin{equation}
  \Delta_{pq}x^q=\etau_{pc}
  \label{eq:om-range-condition}
\end{equation}}%
{admits a solution \(x\in\mathbb R^N\).} {The equivalent range condition is \(\Range(\etau)\subseteq\Range(\Delta)\), where \(\Range\) denotes the column space.} {We also assume that the \(K\) columns of \(\etau\) are linearly independent.}

{{Here we consider only} fixed photometric weights \({\mathfrak{u}}\in\mathbb R^N\) satisfying the {weight} calibration condition,}
\begin{equation}
  ({\mathfrak{u}^{p}})^*\etau_{pc}=\delta_{1c}.
  \label{eq:om-calibration}
\end{equation}%
{This gives unit response to the flux template. {For any such weight,} the linear flux estimate is}
\begin{equation}
  \widehat F[{\mathfrak{u}}]:=\Re\!\left[({\mathfrak{u}^{p}})^*D_p\right],
  \label{eq:om-estimator-class}
\end{equation}%
{with mean and variance}
\begin{equation}
  \begin{gathered}
  \mathbb E[\widehat F[{\mathfrak{u}}]]
  =F+\Re\!\left[({\mathfrak{u}^{p}})^*\mu_p\right],\\
  \operatorname{Var}(\widehat F[{\mathfrak{u}}])
  =({\mathfrak{u}^{p}})^*\Delta_{pq}{\mathfrak{u}^{q}}.
  \end{gathered}
  \label{eq:om-moments}
\end{equation}%
{These photometric weights have zero response to the nuisance templates.}

{We now consider the covariance-aware photometric weight defined by}
{\begin{equation}
  \begin{gathered}
  \omega^p:={Z^p{}_c}(\Imat^{-1})^{c1},\\
  \Imat_{cc'}:=\etau_{pc}^*{Z^p{}_{c'}},
  \quad {Z^p{}_c:=(\Delta^+)^{pq}\etau_{qc}}.
  \end{gathered}
  \label{eq:om-optimal-weight}
\end{equation}}%
{Here \(\Delta^+\) denotes the Moore--Penrose pseudoinverse of the covariance \(\Delta\). The solvability assumption in Equation~\ref{eq:om-range-condition} ensures that each column of \(Z\) solves the corresponding system. This assumption and template independence make the template calibration matrix \(\Imat\) positive definite, so its ordinary inverse exists. This weight satisfies the required weight calibration condition,}
\begin{equation}
  (\omega^p)^*\etau_{pc}=\delta_{1c},
  \label{eq:om-optimal-calibration}
\end{equation}%
{and also obeys}
\begin{equation}
  \Delta_{pq}\omega^q=\etau_{pc}(\Imat^{-1})^{c1}.
  \label{eq:om-normal-relation}
\end{equation}%
{Its variance is therefore}
\begin{equation}
  \operatorname{Var}(\widehat F[\omega])
  =(\omega^p)^*\Delta_{pq}\omega^q
  =(\Imat^{-1})^{11}\mathrel{=:}\mathcal I^{-1}{.}
  \label{eq:om-optimal-variance}
\end{equation}%
{For any other calibrated weight, write \({\mathfrak{u}}=\omega+{\mathfrak{d}}\). We then have}
\begin{equation}
  ({\mathfrak{u}^{p}})^*\Delta_{pq}{\mathfrak{u}^{q}}
  =\mathcal I^{-1}+({\mathfrak{d}^{p}})^*\Delta_{pq}{\mathfrak{d}^{q}}
  \ge\mathcal I^{-1}{,}
  \label{eq:om-cross-term}
\end{equation}%
{where the weight calibration condition in Equation~\ref{eq:om-optimal-calibration}, together with Equation~\ref{eq:om-normal-relation}, eliminates both cross terms. Therefore, \(\omega\) minimizes the variance of the flux estimate, with minimum variance \({1/\mathcal I}\).}%

{We now examine the effect of a fixed linear transformation \(V\in\mathbb R^{N\times N}\) on the photometry, using primes for the transformed quantities.}
\begin{equation}
  \begin{gathered}
  D'_p=V_p{}^\ell D_\ell,
  \quad \mu'_p=V_p{}^\ell\mu_\ell,\\
  \etau'_{pc}=V_p{}^\ell\etau_{\ell c},
  \quad \Delta'_{pq}=V_p{}^\ell\Delta_{\ell m}(V_q{}^m)^*.
  \end{gathered}
  \label{eq:om-transformed-product}
\end{equation}%
{We consider {only linear} transformations {\(V\)} that preserve the linear independence of the template columns; every invertible {\(V\)} does so.} {The transformed covariance \(\Delta'\) is positive semidefinite and inherits the range condition from Equation~\ref{eq:om-range-condition}:}
{\begin{equation}
  \begin{gathered}
  \Delta'=(V\Delta^{1/2})(V\Delta^{1/2})^\dagger,\\
  \Range(\etau')\subseteq\Range(V\Delta^{1/2})
  =\Range(\Delta').
  \end{gathered}
  \label{eq:om-range-propagation}
\end{equation}}%
{Here \(\Delta\) and \(\Delta^{1/2}\) have the same column space.}
{Therefore, the optimal-weight prescription above applies to both the original and transformed images, with weights \(\omega,\omega'\) and minimum variances \({1/\mathcal I},{1/\mathcal I'}\), respectively.}

{Let \(\mathfrak u'\) be any fixed linear weight on the transformed image, and define its pullback \(\mathfrak u\) on the original image by}
{\begin{equation}
  {\mathfrak{u}^{\ell}=(V_p{}^\ell)^*\mathfrak{u}'^{p}.}
  \label{eq:om-pullback}
\end{equation}}%
{Equations~\ref{eq:om-transformed-product} and \ref{eq:om-pullback} give equal template responses,}
{\begin{equation}
  ({\mathfrak{u}^{\ell}})^*\etau_{\ell c}
  =({\mathfrak{u}'^{p}})^*\etau'_{pc}{,}
  \label{eq:om-pullback-calibration}
\end{equation}}%
{so one weight satisfies the weight calibration condition of Equation~\ref{eq:om-calibration} if and only if the other does.} {{The} weighted pixel sums also agree:}
{\begin{equation}
  ({\mathfrak{u}'^{p}})^*D'_p=({\mathfrak{u}^{\ell}})^*D_\ell.
  \label{eq:om-pullback-moments}
\end{equation}}%
{Hence, the two flux estimates have the same bias and variance. {Every calibrated weight on the transformed image thus has a calibrated counterpart on the original image. No linear transformation can improve the minimum flux variance among calibrated weights, so}}
\begin{equation}
  {(\mathcal I')^{-1}\ge\mathcal I^{-1}.}
  \label{eq:om-information-bound}
\end{equation}%

{For an invertible \(V\), let \(\mathfrak u=\omega\), the optimal weight on the original image, and define}
\begin{equation}
  {\mathfrak{u}'^{p}}\mathrel{:=}[(V^{-1})_\ell{}^p]^*\omega^\ell.
  \label{eq:om-invertible-weight}
\end{equation}%
{The pair then satisfies the pullback relation in Equation~\ref{eq:om-pullback}, so \(\mathfrak u'\) pulls back to \(\mathfrak u=\omega\). Since \(\mathfrak u\) is calibrated, Equation~\ref{eq:om-pullback-calibration} implies that \(\mathfrak u'\) is calibrated as well. Equation~\ref{eq:om-pullback-moments} then gives the same flux estimate and variance \(1/\mathcal I\). The minimum flux variance among calibrated weights on the transformed image is therefore no greater than \(1/\mathcal I\). Together with Equation~\ref{eq:om-information-bound}, we have}
{\begin{equation}
  V\text{ invertible}\quad\Longrightarrow\quad
  (\mathcal I')^{-1}=\mathcal I^{-1}.
  \label{eq:om-invertible-variance}
\end{equation}}%

\begingroup
We now establish the range conditions for the covariance-aware photometry in Sections~\ref{sec:flux-statistics} and \ref{sec:joint-flux-statistics}. We follow the convention of Section~\ref{sec:computation}, using \(\oslash\) as a construction label, omitted for the reference-only construction and replaced by \({\rm J}\) for the joint construction. For each science exposure \(b\), the delivered difference image admits the decomposition
\begin{equation}
  \begin{gathered}
  D_{\oslash}=D_{\oslash,1}+D_{\oslash,2},\\
  (D_{\oslash,1})_p:=(L_{\oslash})_p{}^\ell S_\ell(b).
  \end{gathered}
  \label{eq:om-branch-image-components}
\end{equation}%
Here \(S(b)\) denotes the input image of science exposure \(b\). For the reference-only construction, Equations~{\ref{eq:reference-reconstruction-map}} and \ref{eq:rendered-scene-subtraction} give
\begin{equation}
  L_p{}^\ell:=V_p{}^\ell,
  \quad (D_2)_p:=-V_p{}^\ell B_{\ell\alpha}G^{\alpha i}R_i.
  \label{eq:om-proof-reference-components}
\end{equation}%
For the joint construction, Equations~{\ref{eq:joint-reconstruction-maps}} and \ref{eq:joint-difference} instead give
\begin{equation}
  \begin{gathered}
  (L_{\rm J})_p{}^\ell
  :=V_p{}^m\bigl(\delta_m{}^\ell-B_{m\alpha}G_b^{\alpha\ell}\bigr),\\
  (D_{{\rm J},2})_p:=-V_p{}^\ell B_{\ell\alpha}
  \Bigl[G_{\rm R}^{\alpha i}R_i
  +\sum_{\bsc\ne b}G_{\bsc}^{\alpha m}S_m(\bsc)\Bigr].
  \end{gathered}
  \label{eq:om-proof-joint-map}
\end{equation}%
The first component collects all contributions from science exposure \(b\), while the second collects those from the remaining input images. The two components are conditionally independent, so the covariance of the delivered difference image can be written as
\begin{equation}
  \Delta_{\oslash}=L_{\oslash}\Xi L_{\oslash}^\dagger
  +\operatorname{Cov}(D_{\oslash,2})
  \succeq L_{\oslash}\Xi L_{\oslash}^\dagger.
  \label{eq:om-branch-covariance-bound}
\end{equation}%
For either construction, we also have
\begin{equation}
  (L_{\oslash})_p{}^\ell T_{\ell c}
  =V_p{}^\ell T_{\ell c}=\etau_{pc}.
  \label{eq:om-branch-template-response}
\end{equation}%

Consider any \(x\in\Null(\Delta_{\oslash})\). By Equation~\ref{eq:om-branch-covariance-bound}, we have
\begin{equation}
  0=x^\dagger\Delta_{\oslash}x
  \ge(L_{\oslash}^\dagger x)^\dagger\Xi(L_{\oslash}^\dagger x)
  \ge0.
  \label{eq:om-branch-null-bound}
\end{equation}%
Since \(\Xi\succ0\), this forces \(L_{\oslash}^\dagger x=0\). Equation~\ref{eq:om-branch-template-response} then gives
\begin{equation}
  \etau_{pc}^*x^p
  =T_{\ell c}^*\bigl[(L_{\oslash})_p{}^\ell\bigr]^*x^p=0.
  \label{eq:om-branch-template-null}
\end{equation}%
Since \(x\) was arbitrary, we have
\begin{equation}
  \Null(\Delta_{\oslash})\subseteq\Null(\etau^\dagger).
  \label{eq:om-branch-null-inclusion}
\end{equation}%
Taking orthogonal complements reverses this inclusion, giving
\begin{equation}
  \Range(\etau)\subseteq\Range(\Delta_{\oslash}).
  \label{eq:om-branch-range-condition}
\end{equation}%
This argument holds for both the exact and regularized choices in Sections~\ref{sec:estimator} and \ref{sec:noref}.
\par\endgroup

\par\endgroup

\makeatletter\@booleantrue\raggedcolumn@sw\makeatother
\bibliographystyle{aasjournalv7}
\bibliography{references}

\end{document}

%% file: preamble.tex
\usepackage{amsmath,amssymb,amsthm,bm,accents}
\usepackage{booktabs}
\usepackage{placeins}
\usepackage{needspace}
\usepackage[percent]{overpic}
\usepackage{framed}
\usepackage{mathrsfs}
\usepackage{array}
\usepackage{pifont}
\usepackage{tikz}

\makeatletter
\newsavebox\ctr@box
\newdimen\ctr@e \newdimen\ctr@d \newdimen\ctr@s
\newlength\ctrgap 
\def\ctr@place{%
  \settowidth{\ctr@e}{\m@th\normalfont(\theequation)}%
  \ctr@s=\z@
  \ifdim\wd\ctr@box>\dimexpr\displaywidth-4\ctr@e\relax
    \ctr@d=\dimexpr(\displaywidth-\wd\ctr@box-\ctr@e)/2-\ctrgap\relax
    \ctr@s=.5\ctr@e
    \ifdim\ctr@s>\ctr@d \ctr@s=\ctr@d \fi
    \ifdim\ctr@s<\z@ \ctr@s=\z@ \fi
  \fi
  \kern\ctr@s\box\ctr@box\kern-\ctr@s}
\let\ctr@equation\equation \let\ctr@endequation\endequation
\renewenvironment{equation}
  {\ctr@equation\setbox\ctr@box\hbox\bgroup\m@th$\displaystyle}
  {$\egroup\ctr@place\ctr@endequation}
\makeatother

\hypersetup{hypertexnames=false}

\theoremstyle{remark}

\DeclareRobustCommand{\BulletAccent}[1]{\accentset{\scalebox{0.8}{$\scriptstyle\bullet$}}{#1}}

\newcommand{\nuv}{\bm{\nu}}

\newcommand{\xv}{\bm{x}}
\newcommand{\kv}{\bm{k}}

\newcommand{\etau}{\mathscr T}
\newcommand{\amp}{\mathscr A}
\newcommand{\Imat}{\mathscr G}
\newcommand{\dd}{\,\mathrm{d}}
\newcommand{\snr}{\mathscr N}

\newcommand{\Null}{\operatorname{Null}}
\newcommand{\Range}{\operatorname{Range}}

\definecolor{yesgreen}{RGB}{31,111,102}
\definecolor{nored}{RGB}{173,91,58}

\DeclareRobustCommand{\yes}{%
  \tikz[baseline=0pt, line width=1.26pt, line cap=round, line join=round]%
    \draw[yesgreen] (0,0.60ex) -- (0.46ex,0.10ex) -- (1.42ex,1.28ex);%
}
\DeclareRobustCommand{\no}{%
  \tikz[baseline=0pt, line width=1.20pt, line cap=round]%
    \draw[nored] (0.08ex,0.17ex) -- (1.12ex,1.21ex) (0.08ex,1.21ex) -- (1.12ex,0.17ex);%
}

\shorttitle{UNDULA: Undersampled Difference Imaging}
\shortauthors{Hu et al.}


\makeatletter
\AtBeginDocument{%
  \@for\und@env:={equation,equation*,gather,gather*,align,align*,multline,%
                  multline*,flalign,flalign*,alignat,alignat*}%
    \do{\expandafter\ifx\csname end\und@env\endcsname\relax\else
          \expandafter\g@addto@macro\csname end\und@env\endcsname{\@ignoretrue}%
        \fi}%
  \g@addto@macro\]{\ignorespaces}%
}
\makeatother

\makeatletter
\newdimen\und@textdepth \und@textdepth=1.94444\p@
\newskip\und@secskip    \und@secskip=11.5\p@\@plus2\p@\@minus5\p@
\let\und@startsection\@startsection
\def\@startsection#1#2#3#4#5#6{%
  \if@noskipsec\else
    \par
    \ifvmode
      \ifdim\prevdepth>\und@textdepth
        \prevdepth\und@textdepth
        \addvspace{\und@secskip}%
      \fi
    \fi
  \fi
  \und@startsection{#1}{#2}{#3}{#4}{#5}{#6}}
\makeatother

\makeatletter
\DeclareRobustCommand{\stampindex}[1]{\mathpalette\stampindexlower{#1}}
\newcommand{\stampindexlower}[2]{%
  \raisebox{-0.20ex}[\height][\depth]{$\m@th#1#2$}}
\makeatother

\DeclareMathAlphabet{\mathdcal}{U}{dutchcal}{m}{n}
\newcommand{\bsc}{\mathdcal b}
\newcommand{\sqm}{\mathord{\rotatebox[origin=c]{45}{\ensuremath{\scriptstyle\diamond}}}}

\newcommand{\act}[1]{\ensuremath{\mathrm{#1}}}
\newcommand{\actheadfirst}[2]{\noalign{\vskip 1pt}\multicolumn{#1}{c}{\textit{#2}}\\ \noalign{\vskip 2pt}\hline\noalign{\vskip 3pt}}
\newcommand{\acthead}[2]{\noalign{\vskip 3pt}\hline\noalign{\vskip 2.5pt}\multicolumn{#1}{c}{\textit{#2}}\\ \noalign{\vskip 2pt}\hline\noalign{\vskip 3pt}}
\newcommand{\actop}[1]{#1}
\newcommand{\actbf}[1]{#1}

%% file: references.bib
@ARTICLE{Abbott2026,
       author = {{Abbott}, T.~M.~C. and {Acevedo}, M. and {Adamow}, M. and {Aguena}, M. and {Alarcon}, A. and {Allam}, S. and {Alves}, O. and {Andrade-Oliveira}, F. and {Annis}, J. and {Armstrong}, P. and others},
        title = "{Dark Energy Survey: Implications for cosmological expansion models from the final DES baryon acoustic oscillation and supernova data}",
      journal = {\prd},
         year = 2026,
        month = mar,
       volume = {113},
       number = {6},
          eid = {063530},
        pages = {063530},
          doi = {10.1103/z2q4-qcdq},
archivePrefix = {arXiv},
       eprint = {2503.06712},
 primaryClass = {astro-ph.CO},
       adsurl = {https://scixplorer.org/abs/2026PhRvD.113f3530A}
}

@article{AlardLupton1998,
  author  = {Alard, C. and Lupton, R. H.},
  year    = {1998},
  title   = {A Method for Optimal Image Subtraction},
  journal = {ApJ},
  volume  = {503},
  pages   = {325--331},
  doi     = {10.1086/305984},
}

@article{Albrow2025,
  author        = {Albrow, M. D.},
  year          = {2025},
  title         = {Dazzle: Oversampled Image Reconstruction and Difference-imaging Photometry for the {Nancy Grace Roman Space Telescope}},
  journal       = {AJ},
  volume        = {169},
  pages         = {297},
  doi           = {10.3847/1538-3881/adc9a1},
  eprint        = {2412.06905},
  archivePrefix = {arXiv},
}

@article{AndersonKing2000,
  author  = {Anderson, J. and King, I. R.},
  year    = {2000},
  title   = {Toward High-Precision Astrometry with {WFPC2}. I. Deriving an Accurate Point-Spread Function},
  journal = {PASP},
  volume  = {112},
  pages   = {1360--1382},
  doi     = {10.1086/316632},
}

@article{Barnett2019,
  author  = {Barnett, A. H. and Magland, J. and af Klinteberg, L.},
  year    = {2019},
  title   = {A Parallel Nonuniform Fast {Fourier} Transform Library Based on an ``Exponential of Semicircle'' Kernel},
  journal = {SIAM J. Sci. Comput.},
  volume  = {41},
  pages   = {C479--C504},
  doi     = {10.1137/18M120885X},
}

@article{Bramich2008,
  author  = {Bramich, D. M.},
  year    = {2008},
  title   = {A New Algorithm for Difference Image Analysis},
  journal = {MNRAS},
  volume  = {386},
  pages   = {L77--L81},
  doi     = {10.1111/j.1745-3933.2008.00464.x},
}

@article{Brout2019,
  author  = {Brout, D. and Sako, M. and Scolnic, D. and others},
  year    = {2019},
  title   = {First Cosmology Results Using Type {Ia} Supernovae from the Dark Energy Survey: Photometric Pipeline and Light-curve Data Release},
  journal = {ApJ},
  volume  = {874},
  pages   = {106},
  doi     = {10.3847/1538-4357/ab06c1},
}

@ARTICLE{Brout2022,
       author = {{Brout}, Dillon and {Scolnic}, Dan and {Popovic}, Brodie and {Riess}, Adam G. and {Carr}, Anthony and {Zuntz}, Joe and {Kessler}, Rick and {Davis}, Tamara M. and {Hinton}, Samuel and {Jones}, David and others},
        title = "{The Pantheon+ Analysis: Cosmological Constraints}",
      journal = {\apj},
         year = 2022,
        month = oct,
       volume = {938},
       number = {2},
          eid = {110},
        pages = {110},
          doi = {10.3847/1538-4357/ac8e04},
archivePrefix = {arXiv},
       eprint = {2202.04077},
 primaryClass = {astro-ph.CO},
       adsurl = {https://scixplorer.org/abs/2022ApJ...938..110B}
}

@ARTICLE{Camilleri2026,
       author = {{Camilleri}, Ryan and {Lee}, Jaemyoung and {Davis}, Tamara and {Rubin}, David and {Shah}, Paul and {Scolnic}, Dan and {Lidman}, Chris and {Popovic}, Brodie and {Grech}, Koby and {Vincenzi}, Maria and others},
        title = "{Supernovae Unite: Combining Pantheon+ and DES-SN5YR}",
      journal = {arXiv e-prints},
         year = 2026,
        month = sep,
          eid = {arXiv:2609.05053},
        pages = {arXiv:2609.05053},
          doi = {10.48550/arXiv.2609.05053},
archivePrefix = {arXiv},
       eprint = {2609.05053},
 primaryClass = {astro-ph.CO},
       adsurl = {https://scixplorer.org/abs/2026arXiv260905053C}
}

@misc{Cao2026a,
  author        = {Cao, K.},
  year          = {2026},
  title         = {Efficient Optimal Image Reconstruction for the {Nancy Grace Roman Space Telescope} and Beyond: I. First Results with {Effortless}},
  eprint        = {2607.06674},
  archivePrefix = {arXiv},
  doi           = {10.48550/arXiv.2607.06674},
}

@misc{Cao2026b,
  author        = {Cao, K.},
  year          = {2026},
  title         = {Efficient Optimal Image Reconstruction for the {Nancy Grace Roman Space Telescope} and Beyond: II. Implementation of {Effortless}},
  eprint        = {2607.09862},
  archivePrefix = {arXiv},
  doi           = {10.48550/arXiv.2607.09862},
}

@article{Chan1988,
  author  = {Chan, T. F.},
  year    = {1988},
  title   = {An Optimal Circulant Preconditioner for {Toeplitz} Systems},
  journal = {SIAM J. Sci. Stat. Comput.},
  volume  = {9},
  pages   = {766--771},
  doi     = {10.1137/0909051},
}

@ARTICLE{Conley2011,
       author = {{Conley}, A. and {Guy}, J. and {Sullivan}, M. and {Regnault}, N. and {Astier}, P. and {Balland}, C. and {Basa}, S. and {Carlberg}, R.~G. and {Fouchez}, D. and {Hardin}, D. and others},
        title = "{Supernova Constraints and Systematic Uncertainties from the First Three Years of the Supernova Legacy Survey}",
      journal = {\apjs},
         year = 2011,
        month = jan,
       volume = {192},
       number = {1},
          eid = {1},
        pages = {1},
          doi = {10.1088/0067-0049/192/1/1},
archivePrefix = {arXiv},
       eprint = {1104.1443},
 primaryClass = {astro-ph.CO},
       adsurl = {https://scixplorer.org/abs/2011ApJS..192....1C}
}

@ARTICLE{DESSN2024,
       author = {{\unskip DES Collaboration} and {Abbott}, T.~M.~C. and {Acevedo}, M. and {Aguena}, M. and {Alarcon}, A. and {Allam}, S. and {Alves}, O. and {Amon}, A. and {Andrade-Oliveira}, F. and {Annis}, J. and others},
        title = "{The Dark Energy Survey: Cosmology Results with {\ensuremath{\sim}}1500 New High-redshift Type Ia Supernovae Using the Full 5 yr Data Set}",
      journal = {\apjl},
         year = 2024,
        month = sep,
       volume = {973},
       number = {1},
          eid = {L14},
        pages = {L14},
          doi = {10.3847/2041-8213/ad6f9f},
archivePrefix = {arXiv},
       eprint = {2401.02929},
 primaryClass = {astro-ph.CO},
       adsurl = {https://scixplorer.org/abs/2024ApJ...973L..14D}
}

@article{DuttRokhlin1993,
  author  = {Dutt, A. and Rokhlin, V.},
  year    = {1993},
  title   = {Fast {Fourier} Transforms for Nonequispaced Data},
  journal = {SIAM J. Sci. Comput.},
  volume  = {14},
  pages   = {1368--1393},
  doi     = {10.1137/0914081},
}

@article{Fessler2005,
  author  = {Fessler, J. A. and Lee, S. and Olafsson, V. T. and Shi, H. R. and Noll, D. C.},
  year    = {2005},
  title   = {{Toeplitz}-Based Iterative Image Reconstruction for {MRI} With Correction for Magnetic Field Inhomogeneity},
  journal = {IEEE Trans. Signal Process.},
  volume  = {53},
  pages   = {3393--3402},
  doi     = {10.1109/TSP.2005.853152},
}

@article{FruchterHook2002,
  author  = {Fruchter, A. S. and Hook, R. N.},
  year    = {2002},
  title   = {Drizzle: A Method for the Linear Reconstruction of Undersampled Images},
  journal = {PASP},
  volume  = {114},
  pages   = {144--152},
  doi     = {10.1086/338393},
}

@article{GreengardLee2004,
  author  = {Greengard, L. and Lee, J.-Y.},
  year    = {2004},
  title   = {Accelerating the Nonuniform Fast {Fourier} Transform},
  journal = {SIAM Rev.},
  volume  = {46},
  pages   = {443--454},
  doi     = {10.1137/S003614450343200X},
}

@article{numpy2020,
  author  = {Harris, C. R. and Millman, K. J. and van der Walt, S. J. and others},
  year    = {2020},
  title   = {Array Programming with {NumPy}},
  journal = {Nature},
  volume  = {585},
  pages   = {357--362},
  doi     = {10.1038/s41586-020-2649-2},
}

@article{Hirata2024,
  author  = {Hirata, C. M. and Yamamoto, M. and Laliotis, K. and others},
  year    = {2024},
  title   = {Simulating Image Coaddition with the {Nancy Grace Roman Space Telescope} -- I. Simulation Methodology and General Results},
  journal = {MNRAS},
  volume  = {528},
  pages   = {2533--2561},
  doi     = {10.1093/mnras/stae182},
}

@article{LiMandelbaum2023,
  author  = {Li, X. and Mandelbaum, R.},
  year    = {2023},
  title   = {Analytical Weak-lensing Shear Responses of Galaxy Properties and Galaxy Detection},
  journal = {MNRAS},
  volume  = {521},
  pages   = {4904--4926},
  doi     = {10.1093/mnras/stad890},
}

@article{Holtzman2008,
  author  = {Holtzman, J. A. and Marriner, J. and Kessler, R. and others},
  year    = {2008},
  title   = {The {Sloan Digital Sky Survey-II}: Photometry and Supernova {Ia} Light Curves from the 2005 Data},
  journal = {AJ},
  volume  = {136},
  pages   = {2306--2320},
  doi     = {10.1088/0004-6256/136/6/2306},
}

@article{Hounsell2018,
  author  = {Hounsell, R. and Scolnic, D. and Foley, R. J. and others},
  year    = {2018},
  title   = {Simulations of the {WFIRST} Supernova Survey and Forecasts of Cosmological Constraints},
  journal = {ApJ},
  volume  = {867},
  pages   = {23},
  doi     = {10.3847/1538-4357/aac08b},
}

@article{Kessler2025,
  author  = {Kessler, R. and Hounsell, R. and Joshi, B. and Rubin, D. and Sako, M. and Chen, R. and Miranda, V. and Rose, B. M.},
  year    = {2025},
  title   = {Cosmology Constraints from Type {Ia} Supernova Simulations of the {Nancy Grace Roman Space Telescope} Strategy Recommended by the {High-Latitude Time Domain Survey Definition Committee}},
  journal = {ApJ},
  volume  = {993},
  pages   = {116},
  doi     = {10.3847/1538-4357/ae07c9},
}

@misc{ROTAC2025,
  author        = {Zasowski, G. and Jha, S. W. and Chomiuk, L. and Fan, X. and Hickox, R. and Huber, D. and Kerins, E. and Kobulnicky, C. and Lauer, T. and Sako, M. and others},
  year          = {2025},
  title         = {{Roman Observations Time Allocation Committee}: Final Report and Recommendations},
  eprint        = {2505.10574},
  archivePrefix = {arXiv},
  doi           = {10.48550/arXiv.2505.10574},
}

@article{Hu2022,
  author  = {Hu, L. and Wang, L. and Chen, X. and Yang, J.},
  year    = {2022},
  title   = {Image Subtraction in Fourier Space},
  journal = {ApJ},
  volume  = {936},
  pages   = {157},
  doi     = {10.3847/1538-4357/ac7394},
}

@article{Hu2024,
  author  = {Hu, L. and Wang, L.},
  year    = {2024},
  title   = {Differencing and Coadding {JWST} Images with Matched Point-spread Function},
  journal = {AJ},
  volume  = {167},
  pages   = {231},
  doi     = {10.3847/1538-3881/ad36cb},
}

@article{matplotlib2007,
  author  = {Hunter, J. D.},
  year    = {2007},
  title   = {{Matplotlib}: A 2D Graphics Environment},
  journal = {CSE},
  volume  = {9},
  pages   = {90--95},
  doi     = {10.1109/MCSE.2007.55},
}

@article{Lauer1999,
  author  = {Lauer, T. R.},
  year    = {1999},
  title   = {Combining Undersampled Dithered Images},
  journal = {PASP},
  volume  = {111},
  pages   = {227--237},
  doi     = {10.1086/316319},
}

@ARTICLE{Lee2026,
       author = {{Lee}, J. and {Camilleri}, R. and {Davis}, T.~M. and {Rubin}, D. and {Bechtol}, K. and {Galbany}, L. and {Sako}, M. and {Sullivan}, M. and {M{\"u}ller-Bravo}, T.~E. and {Scolnic}, D. and others},
        title = "{Supernovae Unite: Host-Galaxy Mass Measurements of Type Ia Supernovae and Their Impact on Cosmology}",
      journal = {arXiv e-prints},
         year = 2026,
        month = sep,
          eid = {arXiv:2609.05321},
        pages = {arXiv:2609.05321},
          doi = {10.48550/arXiv.2609.05321},
archivePrefix = {arXiv},
       eprint = {2609.05321},
 primaryClass = {astro-ph.CO},
       adsurl = {https://scixplorer.org/abs/2026arXiv260905321L}
}

@misc{Rose2021,
  author        = {Rose, B. M. and Baltay, C. and Hounsell, R. and others},
  year          = {2021},
  title         = {A Reference Survey for Supernova Cosmology with the {Nancy Grace Roman Space Telescope}},
  eprint        = {2111.03081},
  archivePrefix = {arXiv},
  doi           = {10.48550/arXiv.2111.03081},
}

@article{Rubin2021,
  author  = {Rubin, D. and Cikota, A. and Aldering, G. and Fruchter, A. and Perlmutter, S. and Sako, M.},
  year    = {2021},
  title   = {Going Forward with the {Nancy Grace Roman Space Telescope} Transient Survey: Validation of Precision Forward-modeling Photometry for Undersampled Imaging},
  journal = {PASP},
  volume  = {133},
  pages   = {064001},
  doi     = {10.1088/1538-3873/abf406},
}

@ARTICLE{Rubin2025,
       author = {{Rubin}, David and {Aldering}, Greg and {Betoule}, Marc and {Fruchter}, Andy and {Huang}, Xiaosheng and {Kim}, Alex G. and {Lidman}, Chris and {Linder}, Eric and {Perlmutter}, Saul and {Ruiz-Lapuente}, Pilar and others},
        title = "{Union through UNITY: Cosmology with 2000 SNe Using a Unified Bayesian Framework}",
      journal = {\apj},
         year = 2025,
        month = jun,
       volume = {986},
       number = {2},
          eid = {231},
        pages = {231},
          doi = {10.3847/1538-4357/adc0a5},
archivePrefix = {arXiv},
       eprint = {2311.12098},
 primaryClass = {astro-ph.CO},
       adsurl = {https://scixplorer.org/abs/2025ApJ...986..231R}
}

@article{RoweIMCOM2011,
  author  = {Rowe, B. and Hirata, C. and Rhodes, J.},
  year    = {2011},
  title   = {Optimal Linear Image Combination},
  journal = {ApJ},
  volume  = {741},
  pages   = {46},
  doi     = {10.1088/0004-637X/741/1/46},
}

@misc{Schlanger2026,
  author        = {Schlanger, M. and Zackay, B.},
  year          = {2026},
  title         = {Co-addition and Subtraction of Undersampled Images},
  eprint        = {2607.18054},
  archivePrefix = {arXiv},
  doi           = {10.48550/arXiv.2607.18054},
}

@article{Strang1986,
  author  = {Strang, G.},
  year    = {1986},
  title   = {A Proposal for {Toeplitz} Matrix Calculations},
  journal = {Stud. Appl. Math.},
  volume  = {74},
  pages   = {171--176},
  doi     = {10.1002/sapm1986742171},
}

@ARTICLE{Vincenzi2024,
       author = {{Vincenzi}, M. and {Brout}, D. and {Armstrong}, P. and {Popovic}, B. and {Taylor}, G. and {Acevedo}, M. and {Camilleri}, R. and {Chen}, R. and {Davis}, T.~M. and {Lee}, J. and others},
        title = "{The Dark Energy Survey Supernova Program: Cosmological Analysis and Systematic Uncertainties}",
      journal = {\apj},
         year = 2024,
        month = nov,
       volume = {975},
       number = {1},
          eid = {86},
        pages = {86},
          doi = {10.3847/1538-4357/ad5e6c},
archivePrefix = {arXiv},
       eprint = {2401.02945},
 primaryClass = {astro-ph.CO},
       adsurl = {https://scixplorer.org/abs/2024ApJ...975...86V}
}

@article{ZOGY2016,
  author  = {Zackay, B. and Ofek, E. O. and Gal-Yam, A.},
  year    = {2016},
  title   = {Proper Image Subtraction---Optimal Transient Detection, Photometry, and Hypothesis Testing},
  journal = {ApJ},
  volume  = {830},
  pages   = {27},
  doi     = {10.3847/0004-637X/830/1/27},
}

@article{Rowe2015,
  author = {Rowe, B. T. P. and Jarvis, M. and Mandelbaum, R. and Bernstein, G. M. and Bosch, J. and Simet, M. and Meyers, J. E. and Kacprzak, T. and Nakajima, R. and Zuntz, J. and Miyatake, H. and Dietrich, J. P. and Armstrong, R. and Melchior, P. and Gill, M. S. S.},
  title = {{GalSim}: The modular galaxy image simulation toolkit},
  journal = {Astronomy and Computing},
  year = {2015},
  volume = {10},
  pages = {121--150},
  doi = {10.1016/j.ascom.2015.02.002}
}

@article{OpenUniverse2024,
  author = {{\unskip OpenUniverse} and {The LSST Dark Energy Science Collaboration} and {The Roman HLIS Project Infrastructure Team} and {The Roman RAPID Project Infrastructure Team} and {The Roman Supernova Cosmology Project Infrastructure Team} and Alarcon, A. and Aldoroty, L. and Beltz-Mohrmann, G. and others},
  title = {{OpenUniverse2024}: A shared, simulated view of the sky for the next generation of cosmological surveys},
  journal = {MNRAS},
  year = {2025},
  volume = {544},
  pages = {3799--3823},
  doi = {10.1093/mnras/staf1833},
  eprint = {2501.05632}
}

@article{Pierel2022,
  author = {Pierel, J. D. R. and Jones, D. O. and Kenworthy, W. D. and Dai, M. and Kessler, R. and Ashall, C. and Do, A. and Peterson, E. R. and Shappee, B. J. and Siebert, M. R. and others},
  title = {{SALT3-NIR}: Taking the Open-Source Type {Ia} Supernova Model to Longer Wavelengths for Next-Generation Cosmological Measurements},
  journal = {ApJ},
  year = {2022},
  volume = {939},
  pages = {11},
  doi = {10.3847/1538-4357/ac93f9},
  eprint = {2209.05594}
}

@article{Eisenstein2025DR2,
  author        = {Eisenstein, D. J. and Johnson, B. D. and Robertson, B. and Tacchella, S. and Hainline, K. and Jakobsen, P. and Maiolino, R. and Bonaventura, N. and Bunker, A. J. and Cameron, A. J. and others},
  year          = {2025},
  title         = {The {JADES} Origins Field: A New {JWST} Deep Field in the {JADES} Second {NIRCam} Data Release},
  journal       = {ApJS},
  volume        = {281},
  pages         = {50},
  doi           = {10.3847/1538-4365/ae1137},
  eprint        = {2310.12340},
  archivePrefix = {arXiv},
}

@article{Rieke2023JADES,
  author        = {Rieke, M. J. and Robertson, B. and Tacchella, S. and Hainline, K. and Johnson, B. D. and Hausen, R. and others},
  year          = {2023},
  title         = {{JADES} Initial Data Release for the {Hubble Ultra Deep Field}: Revealing the Faint Infrared Sky with Deep {JWST} {NIRCam} Imaging},
  journal       = {ApJS},
  volume        = {269},
  pages         = {16},
  doi           = {10.3847/1538-4365/acf44d},
  eprint        = {2306.02466},
  archivePrefix = {arXiv},
}

@techreport{Sunnquist2025,
  author      = {Sunnquist, B. and Boyer, M. and Brooks, B. and Canipe, A. and Hilbert, B. and Rest, A.},
  year        = {2025},
  title       = {Version 4 of the {NIRCam} Wisp Templates: Wisp Characterization, Stability, and Validation Testing},
  institution = {Space Telescope Science Institute},
  type        = {JWST Technical Report},
  number      = {JWST-STScI-009225},
}

@article{Nardiello2022,
  author = {Nardiello, D. and Bedin, L. R. and Burgasser, A. J. and Salaris, M. and Cassisi, S. and Griggio, M. and Scalco, M.},
  title = {Photometry and Astrometry with {JWST}---I. {NIRCam} Point-spread Functions and the First {JWST} Colour--Magnitude Diagrams of a Globular Cluster},
  journal = {MNRAS},
  year = {2022},
  volume = {517},
  pages = {484--497},
  doi = {10.1093/mnras/stac2659}
}

@article{DeCoursey2025,
  author = {DeCoursey, C. and Egami, E. and Pierel, J. D. R. and Sun, F. and Rest, A. and Coulter, D. A. and Engesser, M. and Siebert, M. R. and Hainline, K. N. and Johnson, B. D. and others},
  title = {The {JADES} Transient Survey: Discovery and Classification of Supernovae in the {JADES} Deep Field},
  journal = {ApJ},
  year = {2025},
  volume = {979},
  pages = {250},
  doi = {10.3847/1538-4357/ad8fab}
}

@article{Eisenstein2023,
  author = {Eisenstein, D. J. and Willott, C. and Alberts, S. and Arribas, S. and Bonaventura, N. and Bunker, A. J. and Cameron, A. J. and Carniani, S. and Charlot, S. and Curtis-Lake, E. and others},
  title = {Overview of the {JWST} Advanced Deep Extragalactic Survey ({JADES})},
  journal = {ApJS},
  year = {2026},
  volume = {283},
  pages = {6},
  doi = {10.3847/1538-4365/ae3163}
}

@misc{Bushouse2023,
  author = {Bushouse, H. and Eisenhamer, J. and Dencheva, N. and Davies, J. and Greenfield, P. and Morrison, J. and Hodge, P. and Simon, B. and Grumm, D. and Droettboom, M. and Slavich, E. and Sosey, M. and others},
  title = {{JWST} Calibration Pipeline},
  year = {2025},
  publisher = {Zenodo},
  version = {1.20.2},
  doi = {10.5281/zenodo.17515973}
}

@misc{PerrinSTPSF2025,
  author = {Perrin, Marshall D. and Long, Joseph and Osborne, Shannon and Geda, Robel and Sappington, Bradley and Mel{\'e}ndez, Marcio and Lajoie, Charles-Philippe and Leisenring, Jarron and Zimmerman, Neil and Brooks, Keira and Otor, O. Justin and Kulp, Trey and Chambers, Lauren and Jurling, Alden},
  title = {{STPSF}},
  year = {2025},
  publisher = {Zenodo},
  doi = {10.5281/zenodo.15747363}
}

@inproceedings{Perrin2014,
  author = {Perrin, M. D. and Sivaramakrishnan, A. and Lajoie, C.-P. and Elliott, E. and Pueyo, L. and Ravindranath, S. and Albert, L.},
  title = {Updated point spread function simulations for {JWST} with {WebbPSF}},
  booktitle = {Space Telescopes and Instrumentation 2014: Optical, Infrared, and Millimeter Wave},
  series = {Proc. SPIE},
  volume = {9143},
  pages = {91433X},
  year = {2014},
  doi = {10.1117/12.2056689}
}

@article{Bagley2023,
  author = {Bagley, M. B. and Finkelstein, S. L. and Koekemoer, A. M. and Ferguson, H. C. and Arrabal Haro, P. and Dickinson, M. and Kartaltepe, J. S. and Papovich, C. and P{\'e}rez-Gonz{\'a}lez, P. G. and Pirzkal, N. and others},
  title = {{CEERS} Epoch 1 {NIRCam} Imaging: Reduction Methods and Simulations Enabling Early {JWST} Science Results},
  journal = {ApJL},
  year = {2023},
  volume = {946},
  pages = {L12},
  doi = {10.3847/2041-8213/acbb08}
}

@misc{Becker2015,
  author = {Becker, A.},
  title = {{HOTPANTS}: High Order Transform of {PSF} ANd Template Subtraction},
  year = {2015},
  publisher = {Astrophysics Source Code Library, record ascl:1504.004}
}

@article{Bertin1996,
  author = {Bertin, E. and Arnouts, S.},
  title = {{SExtractor}: Software for source extraction},
  journal = {A\&AS},
  year = {1996},
  volume = {117},
  pages = {393--404},
  doi = {10.1051/aas:1996164}
}

@misc{Sahlmann2019,
  author = {Sahlmann, Johannes and Osborne, Shannon and Cox, Colin and Proffitt, Charles R. and Law, David and Perrin, Marshall and Boyer, Martha and Hunkeler, Joseph},
  title = {{spacetelescope/pysiaf}},
  year = {2019},
  publisher = {Zenodo},
  doi = {10.5281/zenodo.3516963}
}

@misc{JDoxNIRCamPSF,
  author    = {{\unskip JWST User Documentation}},
  title     = {{NIRCam} Point Spread Functions},
  year      = {2025},
  publisher = {Space Telescope Science Institute},
  url       = {https://jwst-docs.stsci.edu/jwst-near-infrared-camera/nircam-performance/nircam-point-spread-functions}
}

@misc{RDoxHLTDS,
  author    = {{\unskip Roman User Documentation}},
  title     = {High-Latitude Time-Domain Survey},
  year      = {2025},
  publisher = {Space Telescope Science Institute},
  url       = {https://roman-docs.stsci.edu/roman-community-defined-surveys/high-latitude-time-domain-survey}
}

@article{Alard2000,
  author  = {Alard, C.},
  year    = {2000},
  title   = {Image subtraction using a space-varying kernel},
  journal = {A\&AS},
  volume  = {144},
  pages   = {363--370},
  doi     = {10.1051/aas:2000214},
}

@article{Miller2008,
  author  = {Miller, J. P. and Pennypacker, C. R. and White, G. L.},
  year    = {2008},
  title   = {Optimal Image Subtraction Method: Summary Derivations, Applications, and Publicly Shared Application Using {IDL}},
  journal = {PASP},
  volume  = {120},
  pages   = {449--464},
  doi     = {10.1086/588258},
}

@article{Bramich2013,
  author  = {Bramich, D. M. and Horne, K. and Albrow, M. D. and Tsapras, Y. and Snodgrass, C. and Street, R. A. and Hundertmark, M. and Kains, N. and Arellano Ferro, A. and Figuera Jaimes, R. and Giridhar, S.},
  year    = {2013},
  title   = {Difference image analysis: extension to a spatially varying photometric scale factor and other considerations},
  journal = {MNRAS},
  volume  = {428},
  pages   = {2275--2289},
  doi     = {10.1093/mnras/sts184},
}

@article{Pierel2024,
  author  = {Pierel, J. D. R. and Engesser, M. and Coulter, D. A. and DeCoursey, C. and Siebert, M. R. and Rest, A. and Egami, E. and Chen, W. and Fox, O. D. and Jones, D. O. and others},
  year    = {2024},
  title   = {Discovery of an Apparent Red, High-velocity Type {Ia} Supernova at $z = 2.9$ with {JWST}},
  journal = {ApJL},
  volume  = {971},
  pages   = {L32},
  doi     = {10.3847/2041-8213/ad6908},
}

@article{Yan2026,
  author        = {Yan, H. and Sun, B. and Ma, Z. and Wang, L. and Willmer, C. N. A. and Chen, W. and Grogin, N. A. and Beacom, J. F. and Willner, S. P. and Cohen, S. H. and others},
  year          = {2026},
  title         = {{PEARLS}: 21 Transients Found in the Three-Epoch {NIRCam} Observations in the Continuous Viewing Zone of the {James Webb Space Telescope}},
  journal       = {ApJ},
  volume        = {998},
  pages         = {115},
  doi           = {10.3847/1538-4357/ae2c5d},
  eprint        = {2506.12175},
  archivePrefix = {arXiv},
}

@misc{Zhuang2026,
  author        = {Zhuang, M.-Y. and Hu, L. and Pierel, J. D. R. and Pan, Z. and Shen, Y. and Burgasser, A. J. and Fan, X. and Ho, L. C. and Li, J. and Shapley, A. E. and Stone, Z. and Wang, F. and Wang, L.},
  year          = {2026},
  title         = {{NEXUS}: Transient Searches and First Results from Year One Observations},
  eprint        = {2609.06985},
  archivePrefix = {arXiv},
  doi           = {10.48550/arXiv.2609.06985},
}

@article{Melchior2018,
  author  = {Melchior, P. and Moolekamp, F. and Jerdee, M. and Armstrong, R. and Sun, A.-L. and Bosch, J. and Lupton, R. H.},
  year    = {2018},
  title   = {{SCARLET}: Source separation in multi-band images by Constrained Matrix Factorization},
  journal = {Astronomy and Computing},
  volume  = {24},
  pages   = {129--142},
  doi     = {10.1016/j.ascom.2018.07.001},
}

@article{HoerlKennard1970,
  author  = {Hoerl, A. E. and Kennard, R. W.},
  year    = {1970},
  title   = {Ridge Regression: Biased Estimation for Nonorthogonal Problems},
  journal = {Technometrics},
  volume  = {12},
  pages   = {55--67},
  doi     = {10.1080/00401706.1970.10488634},
}

@article{HankeGroetsch1998,
  author  = {Hanke, M. and Groetsch, C. W.},
  year    = {1998},
  title   = {Nonstationary Iterated {Tikhonov} Regularization},
  journal = {J. Optim. Theory Appl.},
  volume  = {98},
  pages   = {37--53},
  doi     = {10.1023/A:1022680629327},
}

@inproceedings{Lauer2002,
  author    = {Lauer, T. R.},
  title     = {Deconvolution with a spatially-variant {PSF}},
  booktitle = {Astronomical Data Analysis II},
  series    = {Proc. SPIE},
  volume    = {4847},
  pages     = {167--173},
  year      = {2002},
  doi       = {10.1117/12.461035},
}

@inproceedings{Shih2021,
  author    = {Shih, Y.-h. and Wright, G. and And{\'e}n, J. and Blaschke, J. and Barnett, A. H.},
  title     = {{cuFINUFFT}: a load-balanced {GPU} library for general-purpose nonuniform {FFT}s},
  booktitle = {2021 IEEE International Parallel and Distributed Processing Symposium Workshops (IPDPSW)},
  pages     = {688--697},
  year      = {2021},
  doi       = {10.1109/IPDPSW52791.2021.00105},
}

@article{HestenesStiefel1952,
  author  = {Hestenes, M. R. and Stiefel, E.},
  year    = {1952},
  title   = {Methods of Conjugate Gradients for Solving Linear Systems},
  journal = {J. Res. Natl. Bur. Stand.},
  volume  = {49},
  pages   = {409--436},
  doi     = {10.6028/jres.049.044},
}

@article{Pruessmann2001,
  author  = {Pruessmann, K. P. and Weiger, M. and B{\"o}rnert, P. and Boesiger, P.},
  year    = {2001},
  title   = {Advances in sensitivity encoding with arbitrary $k$-space trajectories},
  journal = {Magn. Reson. Med.},
  volume  = {46},
  pages   = {638--651},
  doi     = {10.1002/mrm.1241},
}

@article{Girard1989,
  author  = {Girard, D. A.},
  year    = {1989},
  title   = {A fast ``{Monte-Carlo} cross-validation'' procedure for large least squares problems with noisy data},
  journal = {Numer. Math.},
  volume  = {56},
  pages   = {1--23},
  doi     = {10.1007/BF01395775},
}

@article{Hutchinson1990,
  author  = {Hutchinson, M. F.},
  year    = {1990},
  title   = {A stochastic estimator of the trace of the influence matrix for {Laplacian} smoothing splines},
  journal = {Commun. Stat. Simul. Comput.},
  volume  = {19},
  pages   = {433--450},
  doi     = {10.1080/03610919008812866},
}

@article{Virtanen2020,
  author  = {Virtanen, P. and Gommers, R. and Oliphant, T. E. and Haberland, M. and Reddy, T. and Cournapeau, D. and Burovski, E. and Peterson, P. and Weckesser, W. and Bright, J. and others},
  year    = {2020},
  title   = {{SciPy} 1.0: fundamental algorithms for scientific computing in {Python}},
  journal = {Nature Methods},
  volume  = {17},
  pages   = {261--272},
  doi     = {10.1038/s41592-019-0686-2},
}

@article{Astropy2013,
  author  = {{\unskip Astropy Collaboration} and Robitaille, T. P. and Tollerud, E. J. and Greenfield, P. and Droettboom, M. and Bray, E. and Aldcroft, T. and Davis, M. and Ginsburg, A. and Price-Whelan, A. M. and others},
  year    = {2013},
  title   = {Astropy: A community {Python} package for astronomy},
  journal = {A\&A},
  volume  = {558},
  pages   = {A33},
  doi     = {10.1051/0004-6361/201322068},
}

@article{Astropy2018,
  author  = {{\unskip Astropy Collaboration} and Price-Whelan, A. M. and Sip{\H{o}}cz, B. M. and G{\"u}nther, H. M. and Lim, P. L. and Crawford, S. M. and Conseil, S. and Shupe, D. L. and Craig, M. W. and Dencheva, N. and others},
  year    = {2018},
  title   = {The {Astropy} Project: Building an Open-science Project and Status of the v2.0 Core Package},
  journal = {AJ},
  volume  = {156},
  pages   = {123},
  doi     = {10.3847/1538-3881/aabc4f},
}

@article{Astropy2022,
  author  = {{\unskip Astropy Collaboration} and Price-Whelan, A. M. and Lim, P. L. and Earl, N. and Starkman, N. and Bradley, L. and Shupe, D. L. and Patil, A. A. and Corrales, L. and Brasseur, C. E. and others},
  year    = {2022},
  title   = {The {Astropy} Project: Sustaining and Growing a Community-oriented Open-source Project and the Latest Major Release (v5.0) of the Core Package},
  journal = {ApJ},
  volume  = {935},
  pages   = {167},
  doi     = {10.3847/1538-4357/ac7c74},
}

@inproceedings{Okuta2017,
  author    = {Okuta, R. and Unno, Y. and Nishino, D. and Hido, S. and Loomis, C.},
  title     = {{CuPy}: A {NumPy}-Compatible Library for {NVIDIA} {GPU} Calculations},
  booktitle = {Proceedings of Workshop on Machine Learning Systems (LearningSys) in The Thirty-first Annual Conference on Neural Information Processing Systems (NIPS)},
  year      = {2017},
}

@misc{Bradley2026,
  author    = {Bradley, L. and Sip{\H{o}}cz, B. M. and Robitaille, T. P. and Tollerud, E. J. and Vin{\'i}cius, Z. and Deil, C. and Barbary, K. and Wilson, T. J. and Busko, I. and Donath, A. and others},
  title     = {astropy/photutils: 3.0.0},
  year      = {2026},
  publisher = {Zenodo},
  doi       = {10.5281/zenodo.19636730},
}

@misc{Barbary2016,
  author    = {Barbary, K. and Barclay, T. and Biswas, R. and Craig, M. and Feindt, U. and Friesen, B. and Goldstein, D. and Jha, S. W. and Rodney, S. and Sofiatti, C. and others},
  title     = {{SNCosmo}: {Python} library for supernova cosmology},
  year      = {2016},
  publisher = {Astrophysics Source Code Library, record ascl:1611.017},
  doi       = {10.5281/zenodo.592747},
}
